\documentclass[11pt]{article}

\usepackage[margin=1in]{geometry}
\usepackage[round]{natbib}
\usepackage{authblk}

\usepackage[utf8]{inputenc}
\usepackage[T1]{fontenc}
\usepackage{hyperref}
\usepackage{url}
\usepackage{booktabs}
\usepackage{longtable}
\usepackage{multirow}
\usepackage{amsfonts}
\usepackage{nicefrac}
\usepackage{microtype}
\usepackage{xcolor}
\usepackage{graphicx}
\usepackage{placeins}
\graphicspath{{figures/}}
\usepackage{amsmath,amssymb,amsthm}
\usepackage{algorithm}
\usepackage{algpseudocode}
\algrenewcommand{\algorithmicrequire}{\textbf{Input:}}
\algrenewcommand{\algorithmicensure}{\textbf{Output:}}
\hypersetup{colorlinks=true,linkcolor=blue,citecolor=blue}
\usepackage[figure]{hypcap}
\usepackage{subcaption}
\usepackage{cleveref}
\usepackage{mathrsfs}

\newtheorem{Lem}{Lemma}
\newtheorem{Th}{Theorem}

\newtheorem{Pro}{Proposition}
\newtheoremstyle{condstyle}{\topsep}{\topsep}{\normalfont}{}{\bfseries}{.}{.5em}{(C\thmnumber{#2})\thmnote{ \normalfont (#3)}}
\theoremstyle{condstyle}

\theoremstyle{definition}
\newtheorem{assumption}{Assumption}

\newtheorem{Rem}{Remark}
\newtheorem{example}{Example}

\Crefformat{condition}{(#2C#1#3)}
\crefformat{condition}{(#2C#1#3)}
\Crefmultiformat{condition}{(#2C#1#3)}{ and (#2C#1#3)}{, (#2C#1#3)}{, and (#2C#1#3)}
\crefmultiformat{condition}{(#2C#1#3)}{ and (#2C#1#3)}{, (#2C#1#3)}{, and (#2C#1#3)}
\Crefrangeformat{condition}{(#3C#1#4)--(#5C#2#6)}
\crefrangeformat{condition}{(#3C#1#4)--(#5C#2#6)}
\Crefrangemultiformat{condition}{(#3C#1#4)--(#5C#2#6)}{ and (#3C#1#4)--(#5C#2#6)}{, (#3C#1#4)--(#5C#2#6)}{, and (#3C#1#4)--(#5C#2#6)}
\crefrangemultiformat{condition}{(#3C#1#4)--(#5C#2#6)}{ and (#3C#1#4)--(#5C#2#6)}{, (#3C#1#4)--(#5C#2#6)}{, and (#3C#1#4)--(#5C#2#6)}

\crefname{assumption}{Assumption}{Assumptions}
\Crefname{assumption}{Assumption}{Assumptions}
\crefname{Th}{Theorem}{Theorems}
\Crefname{Th}{Theorem}{Theorems}
\crefname{Cor}{Corollary}{Corollaries}
\Crefname{Cor}{Corollary}{Corollaries}
\crefname{Pro}{Proposition}{Propositions}
\Crefname{Pro}{Proposition}{Propositions}
\crefname{Def}{Definition}{Definitions}
\Crefname{Def}{Definition}{Definitions}
\crefname{Lem}{Lemma}{Lemmas}
\Crefname{Lem}{Lemma}{Lemmas}
\crefname{Rem}{Remark}{Remarks}
\Crefname{Rem}{Remark}{Remarks}
\crefname{example}{Example}{Examples}
\Crefname{example}{Example}{Examples}

\def\A{{\bf A}}
\let\aaccent\a
\protected\def\a{\ifmmode{\bf a}\else\expandafter\aaccent\fi}
\def\B{{\bf B}}
\let\baccent\b
\protected\def\b{\ifmmode{\bf b}\else\expandafter\baccent\fi}
\def\C{{\bf C}}
\let\caccent\c
\protected\def\c{\ifmmode{\bf c}\else\expandafter\caccent\fi}

\def\e{{\bf e}}
\def\G{{\bf G}}
\def\h{{\bf h}}
\def\I{{\bf I}}
\def\R{{\bf R}}
\def\M{{\bf M}}
\def\U{{\bf U}}
\def\V{{\bf V}}
\let\vaccent\v
\protected\def\v{\ifmmode{\bf v}\else\expandafter\vaccent\fi}
\def\T{{\bf T}}
\let\taccent\t
\protected\def\t{\ifmmode{\bf t}\else\expandafter\taccent\fi}
\def\X{{\bf X}}
\def\x{{\bf x}}
\def\Y{{Y}}
\def\y{{y}}
\def\W{{\bf W}}
\def\D{{\bf D}}
\let\daccent\d
\protected\def\d{\ifmmode{\bf d}\else\expandafter\daccent\fi}
\let\uaccent\u
\protected\def\u{\ifmmode{\bf u}\else\expandafter\uaccent\fi}
\def\z{{\bf z}}
\def\E{{\mathbb{E}}}
\def\mP{{\mathbb{P}}}
\def\mQ{{\mathbb{Q}}}

\let\Oslashed\O
\protected\def\O{\ifmmode{\mathcal{O}}\else\expandafter\Oslashed\fi}

\def\calB{{\cal B}}
\def\calX{{\cal X}}
\def\calY{{\cal Y}}
\def\calS{{\cal S}}
\def\calT{{\cal T}}
\def\calE{{\cal E}}
\def\calM{{\cal M}}
\def\calN{{\cal N}}
\def\calF{{\cal F}}
\def\calL{{\cal L}}
\def\calV{{\cal V}}
\def\calI{{\cal I}}
\def\calJ{{\cal J}}
\def\calG{{\cal G}}
\def\mR{\mathbb{R}}
\def\rec{\mathscr{Z}}

\def\bs{\boldsymbol}
\def\bb{{\boldsymbol\beta}}
\def\bt{{\boldsymbol\theta}}
\def\bphi{\boldsymbol\phi}
\def\bmu{\boldsymbol\mu}
\def\bxi{\boldsymbol\xi}
\def\bpsi{\boldsymbol\psi}
\def\bvarphi{\boldsymbol\varphi}

\def\bOmega{{\boldsymbol\Omega}}
\def\bSigma{{\boldsymbol\Sigma}}
\def\bH{{\bf H}}
\def\bLambda{{\boldsymbol\Lambda}}

\def\0{{\bf 0}}
\def\trans{^{\rm T}}
\def\rd{{\rm d}}
\DeclareMathOperator{\pr}{pr}
\def\wh{\widehat}
\def\wt{\widetilde}
\def\var{\mathrm{var}}
\def\cov{\mathrm{cov}}
\def\nv{{\rm nv}}
\def\opt{{\rm opt}}
\def\diag{\mbox{diag}}
\def\tr{\operatorname{tr}}
\def\dfrac#1#2{{\displaystyle{#1\over#2}}}
\def\log{{\rm log}}

\newcommand{\convd}{\xrightarrow{d}}
\newcommand{\convp}{\xrightarrow{p}}

\def\ind{{\bf 1}}

\newcommand{\cv}{{\rm cv}}
\newcommand{\RF}{{\rm RF}}

\title{
Which Observations Should AI Label? Optimal Query Strategy for Optimal Statistical Inference
}

\author[1]{Jiawei Shan}
\author[2]{Chi-Shian Dai}
\author[1]{Jiwei Zhao\thanks{Email: jiwei.zhao@wisc.edu}}
\affil[1]{University of Wisconsin--Madison}
\affil[2]{National Cheng-Kung University}

\date{\today}

\begin{document}

\maketitle

\begin{abstract}
\noindent
Synthetic labels generated by AI models are increasingly used to enhance statistical inference when gold-standard labels are scarce. However, obtaining synthetic labels at scale can be prohibitively expensive or time-consuming, especially when the unlabeled pool is massive and the label generation involves processing unstructured data such as images or texts. How to make the best use of a limited query budget, namely which units to query and how to use the resulting synthetic labels, remains largely unexplored. In this paper, we propose a principled framework that answers both questions. For any prespecified query strategy, we first derive the optimal way to augment the gold-standard labels with the queried synthetic ones, and show that it achieves the semiparametric efficiency bound. We then derive the optimal query strategy, which takes the form of a water-filling rule that prioritizes units whose synthetic labels are most informative. We construct the resulting estimator and show that it indeed attains the optimal semiparametric efficiency bound. We also characterize the tradeoff between efficiency gain and the budget. Interestingly, our analyses show that, querying only a small fraction of the unlabeled data usually can recover most of the efficiency gain from querying all of them, so exhaustive querying is largely unnecessary. Finally, we conduct simulation studies and an application to remote sensing data to demonstrate the advantages of the proposed framework.
\end{abstract}


\clearpage
\newpage
\section{Introduction}\label{sec:intro}

\subsection{Motivation: the cost of generating synthetic labels at scale}\label{sec:motivation}
Advances in generative AI have greatly expanded the availability and use of synthetic data in scientific research \citep{Abdel-AzimWangLin2026}. When gold-standard measurements are available for only a small sample, AI-generated labels can provide additional information from much larger unlabeled datasets.
This has motivated increasing interest in methods that combine synthetic labels with observed measurements to support valid and reliable downstream statistical analyses; see the seminal work on prediction-powered inference (PPI) by \citet{AngelopoulosBatesFannjiangJordanEtAl2023a} and the extensive literature that has since emerged.

In practice, however, generating synthetic labels at scale can incur substantial computational and financial costs.
One example is phenotyping from electronic health records (EHRs) in population health research. EHRs contain structured information, such as demographics, diagnosis codes, and laboratory results, alongside more detailed unstructured clinical notes. Many phenotypes of scientific interest, such as disease status or severity, are not reliably captured by structured fields.
Obtaining verified labels for these phenotypes often requires expensive and time-consuming expert review of clinical notes, limiting such labels to a small subset of patients \citep{ZhangCaiYuChoEtAl2019,AlsentzerRasmussenFontouraCullEtAl2023}. Instead, large language models (LLMs) can extract imperfect but informative synthetic phenotypes from the same notes. For example, \citet{AlsentzerRasmussenFontouraCullEtAl2023} used Flan-T5 to identify postpartum hemorrhage and its subtypes from discharge notes.
Each patient, however, accumulates many notes over repeated encounters, and a large health system may hold hundreds of millions of notes across millions of patients \citep{YangChenPourNejatianShinEtAl2022}. Processing this volume of text can incur substantial computational and API costs, which increase further when reliable extraction requires multiple model calls or must be repeated for new phenotypes, prompts, or models \citep{KlangApakamaAbbottVaidEtAl2024,GallifantChenShinKelloggEtAl2026}.

For massive and complex inputs, such as gigapixel pathology slides and long-form surgical or endoscopic videos, generating even a single synthetic label can require substantial computation.
In digital pathology, for example, multiplex immunofluorescence (mIF) measures protein expression and activation in tissue but is costly and has limited throughput, whereas conventional hematoxylin and eosin (H\&E) slides are routinely prepared in cancer care. \citet{ValanarasuXuUsuyamaKimEtAl2026} developed GigaTIME to generate virtual mIF images from H\&E slides and used the resulting protein measurements to study associations with clinical characteristics. Generating these measurements involves processing many overlapping image patches and assembling the outputs into a whole-slide image, taking between 20 minutes and two hours per slide on a single GPU. The study required about 5,000 GPU-hours in total, which prevented them from using a larger model that would have significantly increased computation time. Pipelines that combine several pathology foundation models compound this burden by requiring separate feature extraction for each model \citep{LuoWangEwejeZhangEtAl2026}.

Moreover, the input to AI models can itself be costly to acquire. For example, \citet{MengLiuNeiswangerSongEtAl2022} used high-resolution satellite imagery to count objects such as buildings and estimated that acquiring such imagery for the Democratic Republic of Congo would cost about \$38 million per year. Access to hosted models can also be limited by usage quotas. The AlphaGenome API, for instance, is intended for analyses requiring thousands rather than millions of predictions\footnote{See the AlphaGenome API documentation at \url{https://www.alphagenomedocs.com/} (accessed November 2026).}.

Taken together, these practical constraints raise two fundamental questions: which observations should be queried under a limited budget, and how can the resulting AI-generated synthetic labels be leveraged to achieve valid and optimal statistical inference?

\subsection{Problem formulation}\label{sec:formulation}

Suppose that we have a labeled sample of $n$ units and a much larger unlabeled \emph{pool} of $N$ units from the population $\mP$.
Throughout, we consider the realistic case that $N$ is much larger than $n$; i.e., $N\gg n$.
To perform statistical inference, the parameter of interest, $\bb_0$, is usually defined as the minimizer of a loss function that involves both outcome $Y\in\calY\subseteq\mR$, available only in the labeled sample, and covariates $\X\in\calX$, available for every unit; that is,
\begin{align*}
  \bb_0=\operatorname*{arg\,min}_{\bb\in\calB}\E_\mP\{\ell_{\bb}(\X,Y)\},
\end{align*}
where $\calB\subset\mR^p$ is the parameter space and $\ell_{\bb}$ is a prespecified loss function. This formulation is general, including means, regression coefficients, and likelihood-based parameters as special cases.

In practice, each unit is usually associated with a record $\rec$, that is the input to AI models to generate the synthetic label $\wt\Y\in\wt\calY$.
These records, such as documents, images, or videos, are often highly unstructured and much richer than the covariates $\X$, and can be costly to acquire or process.
In the motivating examples introduced in Section~\ref{sec:motivation}, $\rec$ consists of the clinical notes of a patient while $\X$ contains routinely available structured EHR fields \citep{AlsentzerRasmussenFontouraCullEtAl2023};
$\rec$ is an H\&E pathology whole-slide image while $\X$ contains clinical characteristics such as tumor stage \citep{ValanarasuXuUsuyamaKimEtAl2026};
$\rec$ is a high-resolution satellite image while $\X$ contains publicly available coarse covariates such as night-time lights and population density \citep{MengLiuNeiswangerSongEtAl2022}.

Thus, it is natural to consider, given a limited query budget, selectively querying units from both the labeled and unlabeled samples. In the main text, we adopt an intuitive allocation strategy whereby all $n$ labeled units are queried, together with at most $b n$ units selected from the unlabeled pool, where $b>0$ denotes the \emph{pool query budget per labeled unit}. The total query budget is thus $(1+b)n$. In \Cref{sec:ext-joint}, we extend the framework so that the same total query budget can be allocated between labeled and unlabeled units. Interestingly, we show that, whenever the total query budget exceeds twice the labeled sample size; i.e., $b\ge1$, the optimal query strategy prioritizes querying all labeled units before allocating the remaining budget to the pool, thereby providing a theoretical justification for the allocation strategy adopted in the main text.

\begin{figure}[!htbp]
\centering\includegraphics[width=.95\linewidth]{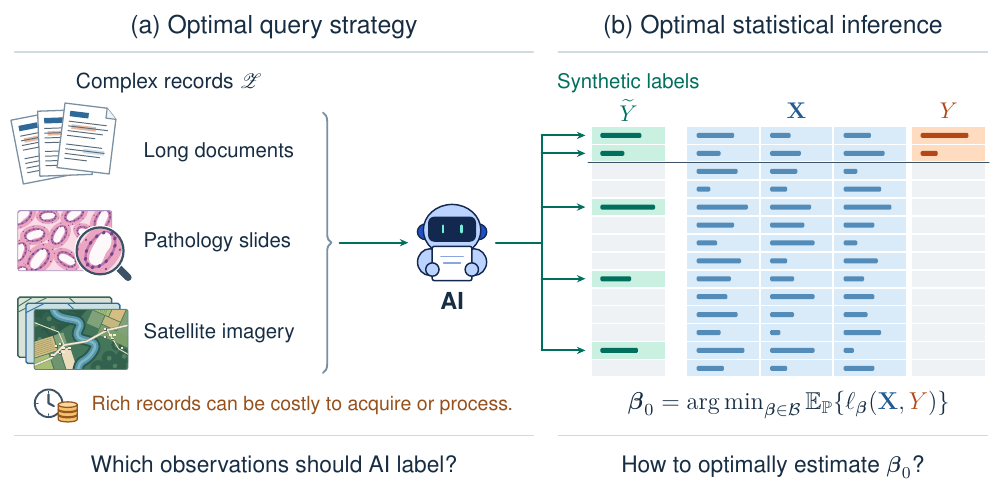}
\caption{Overview of the proposed framework.}
  \label{fig:protocol}
\end{figure}

Figure~\ref{fig:protocol} below provides a schematic overview of our proposed framework, which jointly addresses the two fundamental questions raised in the end of Section~\ref{sec:motivation}: optimal query allocation and optimal statistical inference. Specifically, given a limited query budget, we derive the optimal query strategy that determines which observations from the unlabeled pool should be selected for AI labeling. We further establish how the resulting synthetic labels can be optimally combined with the observed data to construct an efficient estimator of the parameter of interest $\bb_0$. An appealing feature of our framework is that it also allows us to explicitly characterize the tradeoff between query budget and statistical efficiency. In particular, we quantify the budget required to retain most of the efficiency gains attainable by querying the entire pool, thereby providing practical guidance on how much to invest in synthetic label acquisition.

\subsection{Literature review and our novel contributions}\label{sec:related-work}
The seminal work of PPI \citep{AngelopoulosBatesFannjiangJordanEtAl2023a} leveraged AI-generated labels while also ensuring valid statistical inference even when these labels are systematically biased. The traditional literature on semi-supervised learning and inference  \citep{ChakraborttyCai2018,ZhangBrownCai2019,SongLinZhou2024,DengNingZhaoZhang2024,XuWittenShojaie2026,YingDengNingZhaoEtAl2026} also concentrated on the data structure with the scarcity of gold-standard labels, coupled with the abundance of unlabeled data. Subsequent work of PPI has further improved statistical efficiency by adapting to prediction quality or aggregating multiple predictions \citep{MiaoMiaoWuZhaoEtAl2025,AngelopoulosDuchiZrnic2026,JiLeiZrnic2026,ShanChenDongWangEtAl2026}.  These methods, however, typically assume that AI-generated labels are already available for the entire sample.

Under a limited budget for gold-standard labels, active statistical inference uses model predictions to identify which units would be most informative to label \citep{ZrnicCandes2024a,GligoricZrnicLeeCandesEtAl2025,LiZrnicCandes2025}. Given fixed labeled and unlabeled sample sizes, \citet{FischMaynezHoferDhingraEtAl2024} studied how to allocate both samples across strata.
Recent work also accounted for prediction costs by allocating a common budget between automated and expert ratings \citep{AngelopoulosEisensteinBerantAgarwalEtAl2025a} or across combinations of model predictions and gold-standard labels \citep{Cowen-BreenAgarwalBatesCohenEtAl2026,BrawandLeclercNgoPetersonEtAl2026}.

Despite these advances, how to make the best use of a limited query budget remains largely unexplored.
In particular, it is unclear which units should be queried, how the queried synthetic labels should be incorporated for optimal statistical inference, and how large a budget is usually needed.
In this paper, we propose a principled framework to address these questions. Our main contributions are as follows.

First, for any prespecified query strategy, we propose a flexible and dependable augmentation approach to estimating $\bb_0$ that makes efficient use of the labeled data, the covariates observed for the entire pool, and the synthetic labels obtained from the selectively queried subset.
The proposed estimator yields valid inference and is no less efficient than the labeled-only estimator, regardless of the AI model, the query strategy and the choice of augmentation functions.
More importantly, we establish the semiparametric efficiency bound for $\bb_0$ and derive the optimal augmentation functions under which the proposed estimator attains this bound.
The bound also reveals how the query strategy and the query budget jointly determine the attainable statistical efficiency.

Second, we derive the optimal query strategy based on the efficiency bound and develop a practical procedure that achieves the optimal efficiency.
The optimal strategy takes an explicit and interpretable water-filling form, under which units whose synthetic labels are more informative about $\bb_0$ are queried with a higher probability.
Importantly, the optimal strategy can be learned from the labeled data before any pool unit is queried.
Hence, only the records of the selected units, typically a small portion of the pool, need to be acquired and processed to generate synthetic labels, which substantially reduces the cost.
We further develop a cross-fitting procedure that integrates learning the query strategy, querying the selected units, and estimating $\bb_0$.
We show that the resulting estimator is as efficient as if the optimal strategy and augmentation functions were known.
Even when the nuisance models are misspecified, the proposed procedure still yields valid inference and retains its efficiency dominance compared to the labeled-only estimator.

Third, we characterize the tradeoff between the query budget and the statistical efficiency, and answer an important practical question: how large a budget is needed? Specifically, we derive an explicit expression for the fraction of the full-pool efficiency gain, that is, the gain from querying the entire pool, that can be recovered under a limited budget, and show that this fraction increases with the budget at a diminishing rate.
Interestingly, we demonstrate, both theoretically and numerically, that querying only a small fraction of the pool, typically comparable in size to the labeled sample, recovers most of the efficiency gain that synthetic labels can contribute, with little additional benefit from further queries.
This suggests that querying the entire pool is largely unnecessary even when computational and financial resources permit it.
We further develop a practical procedure for determining in advance the budget required to recover a desired fraction of the attainable efficiency gain.

\subsection{Paper organization}
The rest of the paper is organized as follows.
Section~\ref{sec:setup} introduces the notation and the query strategy for a given budget.
Section~\ref{sec:estimation} develops an optimal estimator for a prespecified query strategy.
Section~\ref{sec:optimal-sampling} derives the optimal query strategy, provides a practical implementation, and establishes the asymptotic properties.
Section~\ref{sec:comparison} studies the tradeoff between efficiency gain and the query budget, and provides practical guidance on choosing the budget.
Sections~\ref{sec:simulation} and~\ref{sec:application} present simulation studies and an application to remote sensing data, respectively.
The paper is concluded with some discussions in Section~\ref{sec:discussion}.
The appendix summarizes the notation and provides all proofs.

\section{Preliminary}\label{sec:setup}

Following the brief introduction in Section~\ref{sec:formulation}, we consider the setting in which every labeled unit is queried, so the labeled data consist of $(\x_i,y_i,\wt\y_i)$, $i=1,\ldots,n$, drawn i.i.d.\ from $\mP$.
Here, with a slight abuse of notation, we still use $\mP$ to denote the joint distribution of $(\X,Y,\wt\Y)$.
The pool covariates $\x_j$, $j=1,\ldots,N$, are drawn i.i.d.\ from $\mP_\X$ independently of the labeled data. Let $r_j\in\{0,1\}$ indicate whether pool unit $j$ is queried, and let $\calS=\{j:r_j=1\}$ denote the queried set, with size $m=|\calS|=\sum_{j=1}^Nr_j$. Queried pool units contribute $(\x_j,\wt\y_j)$, $j\in\calS$, and the remaining $N-m$ pool units contribute $\x_j$ only.

We consider the budget constraint as $\E(m)\le bn$, so that $b$ is the pool query budget per labeled unit. Including the $n$ labeled queries, the expected total number of queries is at most $(1+b)n$. Throughout, $b\in(0,\infty)$ is fixed, and we consider the regime $n/N\to0$ as $n\to\infty$.

The query strategy is based on the covariate $\x$ only.
Specifically, let $\lambda:\calX\to[0,1]$ denote the query probability function, such that $r_j\mid\x_j\sim\text{Bernoulli}\{\lambda(\x_j)\}$, $j=1,\ldots,N$. The budget constraint then becomes $\E_\mP\{\lambda(\X)\}\le bn/N$. Since additional queries can only enlarge the available information, without loss of generality, we restrict attention to choices of $\lambda$ that exhaust the budget, namely $\E_\mP\{\lambda(\X)\}=bn/N$.

Let $\mQ$ denote the distribution of $(\X,\wt\Y)$ among the queried pool units and $\mQ_\X$ its covariate marginal. Given $m$, the queried pairs $(\x_j,\wt\y_j)$ are i.i.d.\ from $\mQ$. Since the query probability depends only on $\X$, the conditional distribution of $\wt\Y$ given $\X$ is the same under either $\mP$ or $\mQ$. Using Bayes' rule, we have
\begin{align*}
  \rho(\x):=\frac{\rd \mQ_{\X}}{\rd \mP_\X}(\x)=\frac{\lambda(\x)}{\E_\mP\{\lambda(\X)\}}\ge0
  ~~\mbox{and}~~ \E_\mP\{\rho(\X)\}=1.
\end{align*}
Throughout, we call $\rho(\cdot)$ the \emph{query strategy}, for convenience. For a given budget, specifying $\lambda$ is equivalent to specifying $\rho$. Values $\rho(\x)>1$ indicate that units with covariate $\x$ are queried more frequently than their prevalence in the population, whereas $\rho(\x)=0$ indicates that they are never queried. Thus, the budget $b$ determines the overall query rate, while $\rho(\cdot)$ determines how queries are allocated across the covariate space.

\section{Efficient Estimation under a Prespecified Query Strategy}\label{sec:estimation}

We first study the efficient estimation of $\bb_0$ when the query strategy $\rho(\x)$ has been prespecified.
Let $L_n(\bb)=n^{-1}\sum_{i=1}^n\ell_{\bb}(\x_i,y_i)$ denote the empirical loss based on the labeled sample. A naive, labeled-only estimator is $\wh\bb_\nv=\arg\min_{\bb\in\calB}L_n(\bb)$.

To exploit information from the full pool covariates and the queried synthetic labels, we propose an estimation approach that incorporates flexible, user-specified augmentation functions. Let $\bphi:\calX\to\mR^{d_\phi}$ and $\bpsi:\calX\times\wt\calY\to\mR^{d_\psi}$ denote arbitrary measurable functions of $\x$ and $(\x,\wt\y)$, respectively, and define
\begin{align}
  \D_\phi
  &=\frac1n\sum_{i=1}^n\bphi(\x_i) - \frac1N\sum_{j=1}^N\bphi(\x_j),
  \label{eq:Dphi}\\
  \D_\psi
  &=\frac1n\sum_{i=1}^n \rho(\x_i)\bpsi(\x_i,\wt\y_i) - \frac1m\sum_{j\in\calS}\bpsi(\x_j,\wt\y_j) .
  \label{eq:Dpsi}
\end{align}
These two statistics exploit information from different sources.
$\D_\phi$ in \eqref{eq:Dphi} compares covariate moments in the labeled sample with those in the entire pool, using covariate information available for all $N$ units at no additional query cost, whereas $\D_\psi$ in \eqref{eq:Dpsi} compares moments involving the synthetic labels in the labeled sample with those in the queried pool units, weighting the labeled sample by $\rho$ to adjust for the selection, so that
\begin{align*}\E\bigg\{\frac1m\sum_{j\in\calS}\bpsi(\x_j,\wt\y_j)\mid m\bigg\}
  =\E_\mQ\{\bpsi(\X,\wt\Y)\}
  =\E_\mP\{\rho(\X)\bpsi(\X,\wt\Y)\},
\end{align*}
where the last equality follows from $\rd\mQ/\rd\mP=\rho$. Hence $\E(\D_\phi)=\E(\D_\psi)=\0$ for any $(\bphi,\bpsi)$. The functions $\bphi$ and $\bpsi$ determine the features of the covariates and synthetic labels used in these comparisons, and
we now study their optimal choices.

First, we estimate $\bb_0$ by combining the gradient $\nabla L_n(\bb)$ with $\D=(\D_\phi\trans,\D_\psi\trans)\trans$ through an efficiency-preserving augmentation.
Let $\wh\bLambda=\wh\cov\{\nabla L_n(\wh\bb_\nv),\D\}\wh\var(\D)^{-1}$ be the estimated coefficient of the linear projection of $\nabla L_n(\bb_0)$ on $\D$, where
$\wh\cov$ and $\wh\var$ denote estimates of the corresponding covariance and variance matrices, as detailed in \Cref{sec:implementation}.
The augmented estimator $\wh\bb(\rho;\bphi,\bpsi)$, simplified as $\wh\bb$ when no confusion arises, is given by
\begin{align}
  \wh\bb
  &=\operatorname*{arg\,min}_{\bb\in\calB}\big\{L_n(\bb)-\bb\trans\wh\bLambda\D\big\},
  \label{eq:estimator}
\end{align}
or equivalently, $\wh\bb$ solves $\nabla L_n(\bb)-\wh\bLambda\D=\0$.

We next study the asymptotic properties of $\wh\bb$ and the optimal choice of $(\bphi,\bpsi)$. For clarity of presentation, we adopt the simplified notation summarized in \Cref{tab:notclt}, where $\bSigma_\D$ is the asymptotic variance of $\sqrt n\D$, and $\B_\D$ is the asymptotic covariance between $\sqrt n\nabla L_n(\bb_0)$ and $\sqrt n\D$. Thus, the projection coefficient $\wh\bLambda$ in \eqref{eq:estimator} is an estimate of $\bLambda=\B_\D\bSigma_\D^{-1}$. We impose the following regularity conditions.

\begin{table}[!htbp]
\centering
\caption{Key notation for \Cref{thm:clt}.}
\label{tab:notclt}
\small
\renewcommand{\arraystretch}{1.25}
\begin{tabular}{ll}
\toprule
$\bH$, $\bSigma$ & $\E_\mP\{\nabla^2\ell_{\bb_0}(\X,Y)\}$ and $\var_\mP\{\nabla\ell_{\bb_0}(\X,Y)\}$\\
$\B_\D$ & $\{\cov_\mP(\nabla\ell_{\bb_0},\bphi),\cov_\mP(\nabla\ell_{\bb_0},\rho\bpsi)\}$\\[3pt]
$\bSigma_\D$ & $\begin{pmatrix}\var_\mP(\bphi)&\cov_\mP(\bphi,\rho\bpsi)\\ \cov_\mP(\rho\bpsi,\bphi)&\var_\mP(\rho\bpsi)+b^{-1}\var_\mQ(\bpsi)\end{pmatrix}$\\[9pt]
$\bmu(\x)$, $\wt\bmu(\x,\wt\y)$, $\bOmega(\x)$ & $\E_\mP(\nabla\ell_{\bb_0}\mid\x)$, $\E_\mP(\nabla\ell_{\bb_0}\mid\x,\wt\y)$ and $\var_\mP(\wt\bmu\mid\x)$\\
\bottomrule
\end{tabular}
\end{table}

\begin{assumption}\label{as:main}
We assume that: (i) $b\in(0,\infty)$ and $n/N\to0$ as $n\to\infty$; (ii) $\E_\mP\|\nabla\ell_{\bb_0}(\X,Y)\|^2<\infty$, $\E_\mP[\{1+\rho(\X)\}^{2}\|\bpsi(\X,\wt\Y)\|^{2}]<\infty$, and $\E_\mP\|\bphi(\X)\|^{2}<\infty$; (iii) $\calB$ is open and convex, $\bb\mapsto\ell_{\bb}(\X,Y)$ is almost surely convex and differentiable on $\calB$, $\E_\mP|\ell_{\bb_0}(\X,Y)|<\infty$, and $\bb_0$ is the unique minimizer of $\E_\mP\{\ell_{\bb}(\X,Y)\}$ over $\calB$; (iv) on an open neighborhood $\calN$ of $\bb_0$, $\bb\mapsto\ell_{\bb}(\X,Y)$ is almost surely twice continuously differentiable, with $\sup_{\bb\in\calN}\|\nabla^2\ell_{\bb}(\X,Y)\|\le C(\X,Y)$ for some $C$ satisfying $\E_\mP\{C(\X,Y)^2\}<\infty$, and $\bH$ is positive definite; and (v) $\bSigma_\D$ is positive definite.
\end{assumption}

\Cref{as:main}(i) specifies the asymptotic regime, and (ii)--(iv) are standard moment and regularity conditions for M-estimation with a convex loss \citep{NeweyMcFadden1994}. Condition (v) rules out linearly redundant augmentation functions and ensures that the projection coefficient is consistently estimated.

Let $\calM_\rho$ denote the semiparametric model for the observed data under a prespecified $\rho$, in which $\mP_\X$ is known and the conditional distribution of $(Y,\wt\Y)$ given $\X$ is unrestricted.
The following theorem establishes the asymptotic properties of $\wh\bb$ and the semiparametric efficiency.

\begin{Th}\label{thm:clt}
Suppose \Cref{as:main} holds. We have that:
\begin{enumerate}
\item[(i)] $\sqrt n(\wh\bb-\bb_0)\convd N\{\0, \V(\rho;\bphi,\bpsi)\}$, where $\V(\rho;\bphi,\bpsi)=\bH^{-1}\left(\bSigma-\B_\D \bSigma_\D^{-1}\B_\D\trans\right)\bH^{-1}$.
\item[(ii)] $\V_\opt(\rho) \preceq \V(\rho;\bphi,\bpsi)$ in the positive semidefinite order for any pair $(\bphi,\bpsi)$, where
\begin{align*}
  \V_\opt(\rho)=\bH^{-1}\left[
  \E_\mP\{\var_\mP(\nabla\ell_{\bb_0}\mid\X,\wt\Y)\}
  +\E_\mP\left\{\frac{\bOmega(\X)}{1+b\rho(\X)}\right\}
  \right]\bH^{-1}.
\end{align*}
Moreover, $\V_\opt(\rho)$ is the semiparametric efficiency bound for $\bb_0$ under $\calM_\rho$.
\item[(iii)] $\V_\opt(\rho)$ is attained by choosing
\begin{align*}
  \bphi^*(\x)=\bmu(\x),
  ~~\mbox{and}~~
  \bpsi^*(\x,\wt\y)=\frac{\wt\bmu(\x,\wt\y)-\bmu(\x)}{1+b\rho(\x)},
\end{align*}
that is, $\V(\rho;\bphi^*,\bpsi^*)=\V_\opt(\rho)$.
\end{enumerate}
\end{Th}

The proof is given in \Cref{app:proof-clt}.
Let $\V_\nv=\bH^{-1}\bSigma\bH^{-1}$ denote the asymptotic variance of $\wh\bb_\nv$. \Cref{thm:clt}(i) implies that $\V_\nv-\V(\rho;\bphi,\bpsi)=\bH^{-1}\B_\D\bSigma_\D^{-1}\B_\D\trans\bH^{-1}\succeq\0$, so that the augmented estimator $\wh\bb$ is asymptotically no less efficient than the labeled-only estimator, regardless of the AI model, the query strategy, or the choice of augmentation functions.
\Cref{thm:clt}(ii) further gives a lower bound on $\V(\rho;\bphi,\bpsi)$ over all feasible $(\bphi,\bpsi)$. This bound is also the semiparametric efficiency bound under $\calM_\rho$, a suitable data generating process under the
$n/N\to0$ scenario \citep{ChakraborttyCai2018}.
\Cref{thm:clt}(iii) gives an explicit choice $(\bphi^*,\bpsi^*)$ that attains the bound. They involve unknown nuisance functions that can be estimated in practice as described in \Cref{sec:implementation}.

\section{Optimal Query Strategy and Optimal Estimation}\label{sec:optimal-sampling}

\subsection{Loewner optimality is infeasible}\label{sec:infeasible}

In light of \Cref{thm:clt}, the efficiency bound $\V_\opt(\rho)$ depends on the query strategy, and an optimal strategy $\rho^*(\x)$ would ideally satisfy
\begin{align*}
    \V_\opt(\rho^*)\preceq \V_\opt(\rho),
\end{align*}
for all feasible $\rho$.
This is a strong property, as it ensures that the same strategy minimizes every scalar criterion that is nondecreasing in this order, including total variance, generalized variance, and the largest eigenvalue of the covariance matrix, corresponding to the classical A-, D-, and E-optimality criteria \citep{Kiefer1959,Kiefer1974}.
In the literature, it is known as Loewner optimality \citep{Pukelsheim2006}.

However, as long as the parameter of interest is not a scalar, i.e., as long as $p\ge 2$, a Loewner-optimal strategy may not exist \citep[Section~4.7]{Pukelsheim2006}, because allocating more queries to improve precision for one linear combination of the target parameter can reduce precision for another.
The following example illustrates this conflict.
\begin{example}\label{ex:subgroup-design}
Suppose $X\in\{0,1\}$ with $\Pr(X=0)=\Pr(X=1)=1/2$, and $Y=\beta_{0,X}+\wt Y+\varepsilon$, where $\wt Y$ and $\varepsilon$ are independent standard normal variables and are independent of $X$. The parameters of interest are the two subgroup means $\beta_{0,k}=\E(Y\mid X=k)$, which minimize the expected squared loss $\ell_{\bb}(X,Y)=(Y-\beta_X)^2/2$. Then $\bH=\I_2/2$, $\bOmega(0)=\operatorname{diag}(1,0)$, and $\bOmega(1)=\operatorname{diag}(0,1)$. Since the query strategy satisfies $\rho(0)+\rho(1)=2$, write $\rho(0)=t$ and $\rho(1)=2-t$, with $0\le t\le2$. The variance bound in \Cref{thm:clt} is
\begin{align*}
  \V_\opt(\rho)=2\I_2+2\begin{pmatrix}
    (1+bt)^{-1}&0\\
    0&\{1+b(2-t)\}^{-1}
  \end{pmatrix}.
\end{align*}
Increasing $t$ allocates more queries to the subgroup $X=0$, thereby improving precision for $\beta_{0,0}$ while reducing precision for $\beta_{0,1}$. Hence, no single strategy minimizes both marginal variances simultaneously.
\end{example}

\subsection{Seeking optimal query strategy: the water-filling rule}\label{sec:optimal-rule}

Therefore, we have to switch the gear to find some alternative, hopefully simpler, criterion, to be minimized.
In this paper, we study $\calV(\rho)=\tr\{\M \V_\opt(\rho)\}$ for a user-specified $\M\succeq0$, where $\tr(\cdot)$ denotes the matrix trace, and our goal is to identify the optimal query strategy $\rho^*(\x)$ such that
\begin{align*}
    \calV(\rho^*) \le \calV(\rho),
\end{align*}
over all feasible $\rho$'s uniformly.
Choices $\M=\I_p$ and $\M=\c\c\trans$ give A-optimality (total variance) and $c$-optimality (variance of $\c\trans\bb$), respectively.

Define the \emph{signal} function
\begin{align*}
    s(\x)=\sqrt{\tr\{\M\bH^{-1}\bOmega(\x)\bH^{-1}\}},
\end{align*}
which measures how much the synthetic label contributes to variance reduction for units with covariate $\x$.
By \Cref{thm:clt}, we have
\begin{align*}
  \calV(\rho)=\tr\left[\M\bH^{-1}\E_\mP\{\var_\mP(\nabla\ell_{\bb_0}\mid\X,\wt\Y)\}\bH^{-1}\right]
  +\E_\mP\left\{\frac{s(\X)^2}{1+b\rho(\X)}\right\},
\end{align*}
where the first term does not depend on $\rho$. Thus, minimizing $\calV(\rho)$ is equivalent to solving
\begin{align}\label{eq:objective}
  \min_{\rho}\;\E_\mP\left\{\frac{s(\X)^2}{1+b\rho(\X)}\right\}
  \quad\text{subject to}\quad
  \rho\ge0,\quad\E_\mP\{\rho(\X)\}=1.
\end{align}

Further, let $\rho_j=\rho(\x_j)$ denote the strategy value at unit $j$. Let $\wh s(\x)\ge0$ be an estimator of $s(\x)$ based on the labeled sample, as constructed in \Cref{sec:implementation}, and denote $s_j=s(\x_j)$ and $\wh s_j=\wh s(\x_j)$. We assume that $\E_\mP\{s(\X)^2\}>0$ and $\sum_{j=1}^N\wh s_j^2>0$ to exclude the trivial case where the synthetic label carries no information beyond the covariates. The empirical counterpart of \eqref{eq:objective} then becomes
\begin{align}\label{eq:empirical-objective}
  \min_{\rho_1,\ldots,\rho_N} \frac1N\sum_{j=1}^N
  \frac{\wh s_j^2}{1+b\rho_j}
  \quad\text{subject to}\quad
  \rho_j\ge0,\quad\frac1N\sum_{j=1}^N\rho_j=1.
\end{align}
This is a convex problem with linear constraints, and its minimizer is characterized by the Karush--Kuhn--Tucker (KKT) condition \citep{BoydVandenberghe2004}, which admits a unique closed-form analytical solution.
We summarize the result below.

\begin{Th}[Water-filling rule]\label{thm:empirical-design}
The unique minimizer of \eqref{eq:empirical-objective} is
\begin{align}\label{eq:empirical-waterfill}
  \wh\rho_j=\frac{\max\left({0,\wh s_j}/{\wh\tau}-1\right)}{b},
  ~~ j=1,\ldots,N,
\end{align}
where $\wh\tau>0$ is the unique solution of the budget equation $\sum_{j=1}^{N} \wh\rho_j=N$, namely,
\begin{align}\label{eq:empirical-tau}
  \frac1N\sum_{j=1}^N\max\left(0,{\wh s_j}/{\wh\tau}-1\right)=b.
\end{align}
\end{Th}

\begin{figure}[!htbp]
  \centering
  \includegraphics[width=\textwidth]{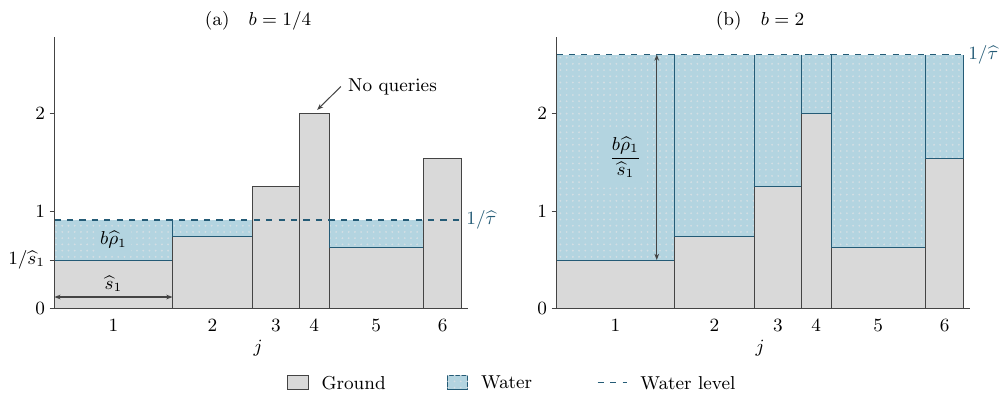}
  \caption{Illustration of the water-filling rule. Column $j$ has width $\wh s_j$ and ground height $1/\wh s_j$. The budget determines the water level $1/\wh\tau$, and the blue area above column $j$ represents the allocated water volume $b\wh\rho_j$.
  }
  \label{fig:water-filling}
\end{figure}

The proof is given in \Cref{app:proof-empirical-design}.
We call this the \emph{water-filling rule}. A unit receives a positive allocation if and only if its estimated signal $\wh s_j$ exceeds the threshold $\wh\tau$.
The term \emph{water-filling} comes from a geometric interpretation of the solution \eqref{eq:empirical-waterfill}, with related examples in \citet[Example~5.2]{BoydVandenberghe2004} and \citet[Section~9.4]{CoverThomas2006}.
Since $\rho=\rd\mQ/\rd\mP$ and the expected number of pool queries is $bn$, $b\rho_j$ is the expected number of queried pool units per labeled unit near $\x_j$. We represent the labeled-sample contribution by a ground area of one and the additional query allocation by a water area of $b\rho_j$.
The total water area is therefore $Nb$.
For each unit with $\wh s_j>0$, draw a column of width $\wh s_j$ and ground height $1/\wh s_j$, as in \Cref{fig:water-filling}. Adding water of area $b\rho_j$ raises the surface to $h_j=(1+b\rho_j)/\wh s_j$. Differentiating the objective in \eqref{eq:empirical-objective} shows that the marginal gain per expected query is proportional to $h_j^{-2}$. Hence, queries should be allocated to columns with the lowest current surface.
At the optimum, all wet columns are filled to a common water level $1/\wh\tau$. The water area in column $j$ is therefore $\max(0,\wh s_j/\wh\tau-1)=b\wh\rho_j$, which implies \eqref{eq:empirical-waterfill}. The budget fixes the total water area at $Nb$, yielding \eqref{eq:empirical-tau}, which determines the common water level.

\Cref{fig:water-filling} provides illustrative examples of the allocations under different budgets. When the budget is small, as in panel (a), the water covers only the columns with the lowest ground, so only the units with the largest signals are queried. Columns whose ground height is above the water level $1/\wh\tau$ remain dry and receive no queries. As the budget increases, as in panel (b), the water level rises and brings the dry columns into use, while the columns with larger signals still hold more water and are queried with higher probability. Intuitively, a larger signal means that the synthetic label explains more of the variation in the loss gradient, thus giving the unit higher priority for querying.

Finally, define the estimated optimal strategy
$\wh\rho(\x)=b^{-1}\max\{0,\wh s(\x)/\wh\tau-1\}$, so that $\wh\rho(\x_j)=\wh\rho_j$ in \eqref{eq:empirical-waterfill}. We show in \Cref{app:proof-design} that the optimal query strategy $\rho^*$, that is, the solution to \eqref{eq:objective}, is $\rho^*(\x)=b^{-1}\max\{0,s(\x)/\tau-1\}$, where $\tau>0$ uniquely solves $\E_\mP[\max\{0,s(\X)/\tau-1\}]=b$.  Let $\|f\|_{L^q(\mP)}=(\int\|f\|^q\,\rd\mP)^{1/q}$ for $q\ge1$. The following theorem establishes the consistency of $\wh\rho$ in terms of the criterion $\calV$, with proof given in \Cref{app:proof-design-consistency}.

\begin{Th}[Query strategy consistency]\label{thm:design-consistency}
Suppose $\|\wh s-s\|_{L^2(\mP_\X)}\convp0$, then $\calV(\wh\rho)\convp\calV(\rho^*)$.
\end{Th}

\begin{Rem}[Efficiency gain over uniform sampling]\label{rem:comp-uniform}
With the same budget $b$, a practically simpler strategy is uniform sampling, corresponding to $\rho\equiv1$, that queries each pool unit with the same probability $bn/N$. We show in \Cref{app:proof-uniform-general} that
\begin{align}\label{eq:comp_unif}
  \calV(1)-\calV(\rho^*)
  =\frac{\E_\mP\{s(\X)^2\}}{1+b}-\E_\mP[s(\X)\min\{s(\X),\tau\}]
  \ge 0,
\end{align}
which equals zero if and only if $s(\X)$ is almost surely constant, that is, when the synthetic label is equally informative across units. When the budget is sufficient so that every pool unit can be queried with a positive probability, as in panel (b) of \Cref{fig:water-filling}, \eqref{eq:comp_unif} reduces to $\var_\mP\{s(\X)\}/(1+b)$. Thus, the optimal strategy strictly improves on uniform sampling whenever the signal is heterogeneous, and the improvement increases with the heterogeneity.
\end{Rem}

\subsection{Implementing the optimal estimator $\wh\bb_\opt$}\label{sec:implementation}

Now, we are ready to implement the optimal estimator $\wh\bb_\opt$, with the synthetic labels queried according to the optimal strategy presented in Section~\ref{sec:optimal-rule}.
This implementation is not trivial since, in practice, one has to implement the query strategy and estimate the nuisance components simultaneously.
To this end, we adopt the cross-fitting technique \citep{ChernozhukovChetverikovDemirerDufloEtAl2018DML}.

Let $K\ge2$ be a fixed integer. We randomly partition the labeled sample into $K$ approximately equal folds $\calI_1,\ldots,\calI_K$ and the pool into folds $\calJ_1,\ldots,\calJ_K$, of sizes $n_k$ and $N_k$, respectively. For each $k$, we estimate the conditional means $\bmu(\x)$ and $\wt\bmu(\x,\wt\y)$ and the signal function $s(\x)$ using the labeled observations in $\calI_{-k}=\bigcup_{l\ne k}\calI_l$.
Specifically, we further partition $\calI_{-k}$ into $\calI_{-k}^{(1)}$ and $\calI_{-k}^{(2)}$. Based on $\calI_{-k}^{(1)}$, we compute the labeled-only estimator $\wh\bb_k$ and the empirical Hessian $\wh\bH_k$ at $\wh\bb_k$. We then regress $\nabla\ell_{\wh\bb_k}(\x_i,y_i)$ on $\x_i$ and on $(\x_i,\wt\y_i)$, respectively, to obtain $\wh\bmu_k$ and $\wh{\wt\bmu}_k$.
We next estimate $s$ using $\calI_{-k}^{(2)}$. Specifically, for $i\in\calI_{-k}^{(2)}$, we regress
\begin{align}\label{eq:crossfit-signal}
  \{\wh{\wt\bmu}_k(\x_i,\wt\y_i)-\wh\bmu_k(\x_i)\}\trans
  \wh\bH_k^{-1}\M\wh\bH_k^{-1}
  \{\wh{\wt\bmu}_k(\x_i,\wt\y_i)-\wh\bmu_k(\x_i)\}
\end{align}
on $\x_i$ to obtain $\wh v_k$, and set $\wh s_k(\x)=\sqrt{\max\{0,\wh v_k(\x)\}}$. Here, we split $\calI_{-k}$ so that $\wh\bmu_k$ and $\wh{\wt\bmu}_k$ are estimated independently of the observations used to estimate $\wh v_k$, thereby avoiding overfitting bias in $\wh v_k$ and hence in $\wh s_k$ \citep{Kennedy2023a}.

We then estimate the query strategy on $\calJ_k$ by the water-filling rule in \Cref{thm:empirical-design} and query the pool units accordingly. To ensure valid finite-sample query probabilities, i.e., $\wh\lambda_j=(bn_k/N_k)\wh\rho_k(\x_j)\le1$, we slightly modify \eqref{eq:empirical-waterfill}--\eqref{eq:empirical-tau} and obtain $\wh\tau_k$, and then $\wh\rho_k(\x)$, from
\begin{align}\label{eq:empirical_tau_constraint}
  \frac1{N_k}\sum_{j\in \calJ_k}\wh\rho_k(\x_j)=1,
  ~~\mbox{with}~~
  \wh\rho_k(\x)
  =\min\left[\frac{N_k}{bn_k},
      \frac{\max\{0,\wh s_k(\x)/\wh\tau_k-1\}}{b}\right],
\end{align}
where $\wh\tau_k$ can be computed by bisection.
Let $r_j\sim\operatorname{Bernoulli}(\wh\lambda_j)$ for $j\in\calJ_k$. The selected subset for querying is $\calS_k=\{j\in\calJ_k:r_j=1\}$ with size $m_k=|\calS_k|$, so that $\calS=\bigcup_k\calS_k$ and $m=\sum_km_k$. By \eqref{eq:empirical_tau_constraint}, the expected number of pool queries is $\sum_k\sum_{j\in\calJ_k}\wh\lambda_j=bn$.
We then acquire the records $\rec_j$ for units $j\in\calS_k$ and query the AI model to obtain $\wt\y_j$.

Finally, we estimate $\bb_0$ following \Cref{sec:estimation}. For each $k$, we estimate the optimal augmentation functions $(\bphi^*,\bpsi^*)$ in \Cref{thm:clt} by
\begin{align}\label{eq:crossfit-aug}
  \wh\bphi_k(\x)=\wh\bmu_k(\x),
  ~~\mbox{and}~~
  \wh\bpsi_k(\x,\wt\y)
  =\frac{\wh{\wt\bmu}_k(\x,\wt\y)-\wh\bmu_k(\x)}
         {1+b\wh\rho_k(\x)}.
\end{align}
Then, we compute
\begin{align}\label{eq:crossfit-contrast}
\begin{aligned}
  \D_{\phi,k}
  &=\frac1{n_k}\sum_{i\in\calI_k}\wh\bphi_k(\x_i)
  -\frac1N\sum_{j=1}^N\wh\bphi_k(\x_j),\\
  \D_{\psi,k}
  &=\frac1{n_k}\sum_{i\in\calI_k}\wh\rho_k(\x_i)\wh\bpsi_k(\x_i,\wt\y_i)
  -\frac1{m_k}\sum_{j\in\calS_k}\wh\bpsi_k(\x_j,\wt\y_j),
\end{aligned}
\end{align}
and aggregate them to obtain $\D=\sum_k(n_k/n)(\D_{\phi,k}\trans,\D_{\psi,k}\trans)\trans$. Next, we estimate the projection coefficient by $\wh\bLambda=\wh\B_\D\wh\bSigma_\D^{-1}$, where
\begin{align}\label{eq:crossfit-coef}
\begin{aligned}
  \wh\B_\D &=\frac1n\sum_{i=1}^n\nabla\ell_{\wh\bb_\nv}(\x_i,y_i)\,\wh\d_i\trans,\\
  \wh\bSigma_\D &=\frac1n\sum_{i=1}^n(\wh\d_i-\bar\d)(\wh\d_i-\bar\d)\trans
  +\frac n{m^2}\sum_{j\in\calS}(\wh\z_j-\bar\z)(\wh\z_j-\bar\z)\trans,
\end{aligned}
\end{align}
with $\wh\d_i=\{\wh\bphi_k(\x_i)\trans,\wh\rho_k(\x_i)\wh\bpsi_k(\x_i,\wt\y_i)\trans\}\trans$ for $i\in\calI_k$, $\wh\z_j=\{\0\trans,\wh\bpsi_k(\x_j,\wt\y_j)\trans\}\trans$ for $j\in\calS_k$, $\bar\d=n^{-1}\sum_{i=1}^n\wh\d_i$, and $\bar\z=m^{-1}\sum_{j\in\calS}\wh\z_j$.
We obtain the cross-fitted estimator $\wh\bb_\opt$ by solving \eqref{eq:estimator} with the resulting $\D$ and $\wh\bLambda$.

For inference, we estimate the asymptotic covariance of $\wh\bb_\opt$ by
\begin{align}\label{eq:crossfit-variance}
  \wh\V=\wh\bH^{-1}\left(\wh\bSigma
      -\wh\B_\D\wh\bSigma_\D^{-1}\wh\B_\D\trans
      \right)\wh\bH^{-1},
\end{align}
with $\wh\bH=n^{-1}\sum_{i=1}^n\nabla^2\ell_{\wh\bb_\nv}(\x_i,y_i)$ and $\wh\bSigma=n^{-1}\sum_{i=1}^n\nabla\ell_{\wh\bb_\nv}(\x_i,y_i)\nabla\ell_{\wh\bb_\nv}(\x_i,y_i)\trans$.
Algorithm~\ref{alg:crossfit} summarizes the whole procedure.

\begin{algorithm}[!htbp]
\caption{Computing the optimal query strategy, and the resulting optimal estimator.}\label{alg:crossfit}
\begin{algorithmic}[1]
\Require Labeled sample $\{(\x_i,y_i)\}_{i=1}^n$, pool sample $\{\x_j\}_{j=1}^N$, budget $b$, matrix $\M$, and number of folds $K$.
\State Query all labeled units to obtain $\{\wt\y_i\}_{i=1}^n$.
\State Randomly partition the labeled data and the pool into $(\calI_k,\calJ_k)_{k=1}^K$.
\For{$k=1,\ldots,K$}
  \State Split $\calI_{-k}$ into $\calI_{-k}^{(1)}$ and $\calI_{-k}^{(2)}$.
  \State Compute $\wh\bb_k=\arg\min_{\bb\in\calB}\sum_{i\in\calI_{-k}^{(1)}}\ell_\bb(\x_i,y_i)$ and $\wh\bH_k=|\calI_{-k}^{(1)}|^{-1}\sum_{i\in\calI_{-k}^{(1)}}\nabla^2\ell_{\wh\bb_k}(\x_i,y_i)$.
  \State Using $\calI_{-k}^{(1)}$, obtain $(\wh\bmu_k,\wh{\wt\bmu}_k)$ by regressing $\nabla\ell_{\wh\bb_k}(\x_i,y_i)$ on $\x_i$ and on $(\x_i,\wt\y_i)$.
  \State Using $\calI_{-k}^{(2)}$, obtain $\wh v_k$ by regressing \eqref{eq:crossfit-signal} on $\x_i$, and set $\wh s_k=\sqrt{\max(0,\wh v_k)}$.\label{alg:line-signal}
  \State Using $\calJ_k$, obtain $\wh\tau_k$ and $\wh\rho_k$ from \eqref{eq:empirical_tau_constraint}, draw $r_j\sim\operatorname{Bernoulli}\{(bn_k/N_k)\wh\rho_k(\x_j)\}$, and query the units with $r_j=1$ to obtain $\wt\y_j$.\label{alg:line-query}
  \State Compute $(\wh\bphi_k,\wh\bpsi_k)$ by \eqref{eq:crossfit-aug} and $(\D_{\phi,k},\D_{\psi,k})$ by \eqref{eq:crossfit-contrast}.
\EndFor
\State Set $\D=\sum_k(n_k/n)(\D_{\phi,k}\trans,\D_{\psi,k}\trans)\trans$ and compute $\wh\bLambda=\wh\B_\D\wh\bSigma_\D^{-1}$ by \eqref{eq:crossfit-coef}.
\State Solve \eqref{eq:estimator} with $\D$ and $\wh\bLambda$ to obtain $\wh\bb_\opt$, and compute $\wh\V$ by \eqref{eq:crossfit-variance}.
\Ensure Estimated optimal query strategy $\wh\rho_j$, $j=1,\ldots,N$, and the optimal estimator $\wh\bb_\opt$ with its variance estimator $\wh\V$.
\end{algorithmic}
\end{algorithm}

\subsection{Understanding the theoretical properties of the optimal estimator $\wh\bb_\opt$}\label{sec:theory}

We now rigorously study the theoretical properties of the optimal estimator $\wh\bb_\opt$, implemented in Section~\ref{sec:implementation}.
We first impose the following conditions.

\begin{assumption}\label{as:crossfit}
We assume that: (i) $\E_\mP\|\nabla\ell_{\bb_0}(\X,Y)\|^{2+\delta}<\infty$ for some $\delta>0$; (ii) for each $k$, $\|\wh\bmu_k-\bmu\|_{L^2(\mP)}$, $\|\wh{\wt\bmu}_k-\wt\bmu\|_{L^2(\mP)}$ and $\|\wh s_k-s\|_{L^2(\mP_\X)}$ are $o_p(1)$, and $\|\wh\bmu_k\|_{L^{2+\delta}(\mP)}$ and $\|\wh{\wt\bmu}_k\|_{L^{2+\delta}(\mP)}$ are $O_p(1)$;
(iii) $s,\wh s_k\le S$ for a fixed $S<\infty$ and $\E_\mP(s^2)>0$; and (iv) $\bSigma_\D$, evaluated at $(\rho^*;\bphi^*,\bpsi^*)$, is positive definite.
\end{assumption}

\Cref{as:crossfit}(i) strengthens the moment condition in \Cref{as:main}(ii), while \Cref{as:crossfit}(ii) requires the nuisance estimators to be consistent with bounded $L^{2+\delta}$ norms. The consistency requirement is weaker than the $o_p(n^{-1/4})$ convergence rate commonly imposed in double machine learning \citep{ChernozhukovChetverikovDemirerDufloEtAl2018DML}.

\begin{Th}\label{thm:crossfit}
Suppose Assumptions \ref{as:main}(i)--(iv) and \ref{as:crossfit} hold. We have
\begin{align*}
  \sqrt n(\wh\bb_\opt-\bb_0)
  \convd N\{\0,\V_\opt(\rho^*)\},
  ~~\mbox{and}~~
  \wh\V\convp\V_\opt(\rho^*).
\end{align*}
\end{Th}

The proof is given in \Cref{app:proof-validity}.
\Cref{thm:crossfit} shows that $\wh\bb_\opt$ achieves the same asymptotic variance as if the optimal query strategy $\rho^*$ and augmentation functions $(\bphi^*,\bpsi^*)$ were known. By \Cref{thm:clt}, this variance is the semiparametric efficiency bound under $\calM_{\rho^*}$, the model in which $\rho^*$ is prespecified.

We next study the theoretical properties of $\wh\bb_\opt$ when the nuisance models are misspecified.
Let $(\wh\bmu_k,\wh{\wt\bmu}_k,\wh s_k)$ converge to limits $(\bar\bmu,\bar{\wt\bmu},\bar s)$ that may differ from $(\bmu,\wt\bmu,s)$.
The estimated query strategy and augmentation functions then converge to suboptimal limits $(\bar\rho;\bar\bphi,\bar\bpsi)$, the counterparts of $(\rho^*;\bphi^*,\bpsi^*)$ computed from $(\bar\bmu,\bar{\wt\bmu},\bar s)$.

\begin{Pro}[Efficiency dominance under model misspecification]\label{prop:cf-robust}
Suppose Assumptions \ref{as:main}(i)--(iv) and \ref{as:crossfit} hold, with $(\bmu,\wt\bmu,s)$ and $(\rho^*;\bphi^*,\bpsi^*)$ in the latter replaced by $(\bar\bmu,\bar{\wt\bmu},\bar s)$ and $(\bar\rho;\bar\bphi,\bar\bpsi)$, respectively. We have
\begin{align*}
  \sqrt n(\wh\bb_\opt-\bb_0)
   \convd N\{\0,\V(\bar\rho;\bar\bphi,\bar\bpsi)\},
   ~~\mbox{and}~~
  \wh\V \convp\V(\bar\rho;\bar\bphi,\bar\bpsi)\preceq\V_\nv.
\end{align*}
\end{Pro}

The proof is given in \Cref{app:proof-robust}. \Cref{prop:cf-robust} shows that, under arbitrary model misspecification, $\wh\bb_\opt$ remains consistent and asymptotically normal with valid inference and is no less efficient than the labeled-only estimator.

\section{Tradeoff between Efficiency Gain and Budget}\label{sec:comparison}

It is of great interest to understand the relation between the efficiency gain brought by the synthetic labels and the budget.
To move forward, simplify the notation $\calV(\rho^*)$ at budget $b$ as $\calV_b$.
Clearly, $\calV_0=\tr[\M\bH^{-1}\E_\mP\{\var_\mP(\nabla\ell_{\bb_0}\mid\X)\}\bH^{-1}]$ corresponds to the situation without querying any pool units, and
$\calV_\infty=\tr[\M\bH^{-1}\E_\mP\{\var_\mP(\nabla\ell_{\bb_0}\mid\X,\wt\Y)\}\bH^{-1}]$ the situation querying all pool units as if there were no budget constraint.
Thus, $\calV_0-\calV_\infty=\E_\mP\{s(\X)^2\}$ quantifies the total efficiency gain from querying the entire pool.
To quantify the efficiency at budget $b$, we define the \emph{recovered fraction} as
\begin{align*}
  \RF(b)=\frac{\calV_0-\calV_b}{\calV_0-\calV_\infty},
\end{align*}
which measures how much of the total efficiency gain from querying the entire pool is recovered with budget $b$.

Recall that $\tau$ solves $\E_\mP[\max\{0,s(\X)/\tau-1\}]=b$, and is monotone decreasing in $b$.
The following proposition characterizes the recovered fraction and how it changes with the budget.

\begin{Pro}\label{prop:tradeoff}
For any $b>0$,
\begin{align*}
  \RF(b)=1-\frac{\E_\mP[s(\X)\min\{s(\X),\tau\}]}{\E_\mP\{s(\X)^2\}},
  \quad\mbox{and}\quad
  \frac{\rd}{\rd b}\RF(b)=\frac{\tau^2}{\E_\mP\{s(\X)^2\}}.
\end{align*}
Consequently, $\RF(b)$ is strictly increasing and concave in $b$, and it tends to zero as $b\to0$ and to one as $b\to\infty$.
\end{Pro}

The proof is given in \Cref{app:proof-tradeoff}. When the budget is sufficient so that every pool unit can be queried with a positive probability, as in panel (b) of \Cref{fig:water-filling}, we also show in \Cref{app:proof-tradeoff} that the recovered fraction reduces to $\RF(b)=1-1/\{(1+b)(1+\cv^2)\}$, where
\begin{align*}
    \cv=\sqrt{\var_\mP\{s(\X)\}}/\E_\mP\{s(\X)\}
\end{align*}
is the coefficient of variation of the signal.

\begin{figure}[!htbp]
\centering
\includegraphics[width=.5\linewidth]{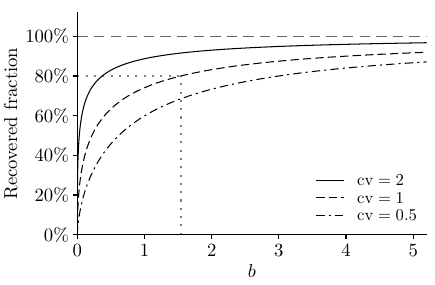}
\caption{Tradeoff between efficiency gain and budget in terms of the recovered fraction.}
\label{fig:budget}
\end{figure}

By \Cref{prop:tradeoff}, the marginal gain from an additional unit of budget is proportional to $\tau^2$, which decreases as the budget increases. Therefore, a larger budget always improves efficiency but with diminishing returns.
\Cref{fig:budget} illustrates this tradeoff under different values of $\cv$.
The recovered fraction improves quickly at small budgets and then levels off. For example, when $\cv=1$, a budget of $b\approx1.5$ suffices to recover $80\%$ of the gain from querying the entire pool.

\Cref{prop:tradeoff} also allows us to determine the required budget with a prespecified recovered fraction.
This is feasible because $\RF(b)$ can be estimated from the labeled sample and the pool covariates before any pool unit is queried. Algorithm~\ref{alg:budget} describes a procedure for selecting the budget from a set of candidates.

\begin{algorithm}[!htbp]
\caption{Determining the required budget with a prespecified recovered fraction.}\label{alg:budget}
\begin{algorithmic}[1]
\setlength{\abovedisplayskip}{3pt}\setlength{\belowdisplayskip}{3pt}
\Require Candidate budgets $b_1<\cdots<b_L$ and a target recovered fraction $\eta\in(0,1)$.
\State Obtain $\wh s_k$ from Lines 1--\ref*{alg:line-signal} of Algorithm~\ref{alg:crossfit}, and set $\wh s_j=\wh s_k(\x_j)$ for $j\in\calJ_k$ and $k=1,\ldots,K$.
\For{$l=1,\ldots,L$}
  \State Obtain $\wh\tau$ by solving \eqref{eq:empirical-tau} with $b=b_l$.
  \State Compute
  \begin{align*}
    \wh\RF(b_l)=1-\frac{\sum_{j=1}^N\wh s_j\min(\wh s_j,\wh\tau)}{\sum_{j=1}^N\wh s_j^2}.
  \end{align*}
\EndFor
\State Select the smallest $b_l$ such that $\wh\RF(b_l)\ge\eta$.
\Ensure Budget $b_l$.
\end{algorithmic}
\end{algorithm}

\section{Simulation Studies}\label{sec:simulation}
In this section, we conduct simulation studies to evaluate the finite-sample performance of the proposed estimator. Let $X\sim N(0,1)$ and $\varepsilon\sim N(0,1)$, and let $U\in\{-1,1\}$ with equal probability. The complete record is $\rec=(X,U)\trans$. We generate $Y=1+X+X^2+X^2U+\varepsilon$ and obtain the synthetic label from the misspecified model $\wt Y=1+2X+X^2U$. We consider least-squares regression with loss $\ell_\bb(x,y)=(y-\beta_1-\beta_2x)^2/2$, for which the true parameter is $\bb_0=(2,1)\trans$. Suppose our primary interest is the slope $\beta_2$, and thus, we set $\M=\operatorname{diag}(0,1)$ when constructing the criterion $\calV(\rho)$. Correspondingly, the signal function is $s(x)=|x|^3$, indicating that synthetic labels in the tails of the covariate distribution are more informative for slope estimation.

We compare the labeled-only estimator with the proposed augmented estimator under two query strategies, uniform sampling with $\rho\equiv1$ and the estimated optimal strategy $\wh\rho$. For reference, we also apply the proposed estimator at the two extreme budgets. The first is $b=0$, in which no pool unit is queried and $\D_\psi=\0$ in \eqref{eq:Dpsi}. The estimator then exploits the pool covariates only, and is asymptotically equivalent to the optimal estimator of \citet{SongLinZhou2024} and, for linear regression, to the efficient estimator of \citet{ChakraborttyCai2018}. The second is an unlimited budget, in which the entire pool is queried. In all cases, we use the optimal augmentation functions $(\bphi^*,\bpsi^*)$ in \Cref{thm:clt}, estimated as in \Cref{sec:implementation}.
We use $n=1{,}000$ labeled observations and a pool of size $N=100{,}000$, with budgets $b$ ranging from 0.25 to 9. Results are based on 1,000 Monte Carlo replications.

We estimate nuisance functions using penalized generalized additive models (GAM), with cubic regression splines for functions of $X$, tensor-product splines for functions of $(X,\wt Y)$, and smoothing parameters selected by restricted maximum likelihood \citep{Wood2011}. All methods are implemented using five-fold cross-fitting as described in \Cref{sec:implementation}.
We also deliberately consider misspecified OLS nuisance estimation, in which functions of $X$ are fitted by least squares on $(1,X)$ and functions of $(X,\wt Y)$ on $(1,X,\wt Y)$.

\begin{table}[!htbp]
\centering
\caption{
\underline{Simulation}: Comparison of different methods (labeled-only, proposed augmentation with different choices of $\rho$ and $b$) for slope estimation over 1,000 replications.}
\label{tab:simulation-slope}
\small
\begin{tabular}{@{}ccccccccc@{}}
\toprule
Method & Strategy & $b$ & Query (\%) & Bias & SD & $\widehat{\mathrm{SD}}$ & RE & CP \\
\midrule
Labeled-only & -- & -- & 0.0 & -0.004 & 0.155 & 0.158 & 1.00 & 0.958 \\
\midrule
\multirow{5}{*}{Proposed} & -- & 0 & 0.0 & -0.006 & 0.133 & 0.129 & 0.86 & 0.933 \\
\cmidrule(l){2-9}
 & $\rho\equiv 1$ & 1 & 1.0 & 0.001 & 0.102 & 0.094 & 0.66 & 0.921 \\
\cmidrule(l){2-9}
 & \multirow{2}{*}{optimal $\wh\rho$} & 1 & 1.0 & 0.001 & 0.057 & 0.056 & 0.37 & 0.949 \\
 &  & 9 & 9.0 & 0.001 & 0.045 & 0.042 & 0.29 & 0.936 \\
\cmidrule(l){2-9}
 & -- & $\infty$ & 100.0 & 0.001 & 0.041 & 0.038 & 0.26 & 0.936 \\
\bottomrule
\end{tabular}
\end{table}

\Cref{tab:simulation-slope} reports the bias, standard deviation (SD), average estimated standard error ($\widehat{\mathrm{SD}}$), relative efficiency (RE), defined as the SD relative to that of the labeled-only estimator, and coverage probability (CP) of the $95\%$ confidence interval. The comparison across the strategies shows how the efficiency gains arise. Using the pool covariates alone reduces the SD by $14\%$ relative to the labeled-only estimator. At $b=1$, corresponding to querying $1\%$ of the pool, uniform sampling increases this reduction to $34\%$, while the optimal strategy further increases it to $63\%$. With the optimal strategy, querying $9\%$ of the pool yields nearly the same efficiency as querying the entire pool.

We also evaluate the proposed estimator under misspecified OLS models. At $b=1$, its bias is $0.001$, with an SD of $0.127$, a relative efficiency of $0.81$, and a coverage probability of $0.938$. Despite model misspecification, coverage remains close to the nominal level, and the proposed estimator retains the efficiency dominance over the labeled-only estimator, consistent with \Cref{prop:cf-robust}.

\begin{figure}[!htbp]
\centering
\begin{subfigure}[t]{0.354\textwidth}
\centering
\includegraphics[width=.97\linewidth]{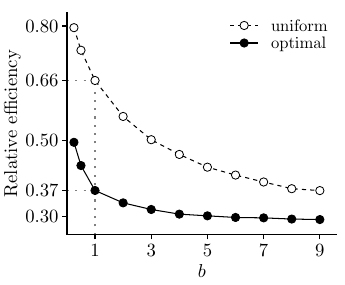}
\caption{}
\end{subfigure}\hfill
\begin{subfigure}[t]{0.354\textwidth}
\centering
\includegraphics[width=.97\linewidth]{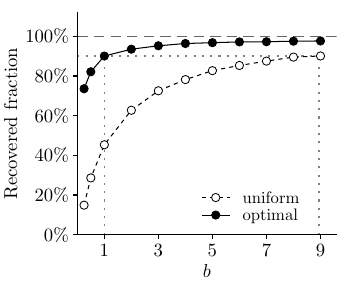}
\caption{}
\end{subfigure}\hfill
\begin{subfigure}[t]{0.269\textwidth}
\centering
\includegraphics[width=.97\linewidth]{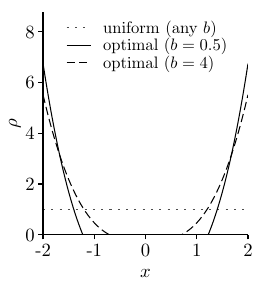}
\caption{}
\end{subfigure}
\caption{
\underline{Simulation}:
Comparison of the optimal query strategy with uniform sampling across a range of query budgets:
(a) relative efficiency with respect to the labeled-only estimator, (b) recovered fraction, with the long-dashed grey line the limit when the entire pool is queried, and
(c) illustration between the two at different budgets.
}
\label{fig:simulation-slope}
\end{figure}

\Cref{fig:simulation-slope} provides further illustration across a range of query budgets. Panel (a) plots the relative efficiency with respect to the labeled-only estimator, while panel (b) plots the recovered fraction, as defined in \Cref{sec:comparison}, under uniform and the optimal strategy. In panel (a), the vertical gap between the two curves quantifies the additional efficiency gain from the optimal strategy at the same budget, as discussed in \Cref{rem:comp-uniform}. For example, at $b=1$, the optimal strategy improves the relative efficiency from $0.66$ under uniform sampling to $0.37$. In panel (b), the horizontal gap quantifies the budget savings at a given efficiency. The dotted lines show that recovering $90\%$ of the gain from querying the entire pool requires about $9$ times as many pool queries under uniform sampling as under the optimal strategy. It also shows that the recovered fraction increases with the budget at a decreasing rate, in agreement with the diminishing returns in \Cref{prop:tradeoff}. Panel (c) illustrates the two strategies at two budgets. Under the optimal strategy, queries are concentrated in the tails, where $s(\x)$ is large, while the less informative central region remains unqueried. As the budget increases, this unqueried central region contracts and the allocation gradually extends toward the center.

\section{Application to Remote Sensing Data}\label{sec:application}
\begin{figure}[!htbp]
\centering
\begin{subfigure}[t]{0.49\textwidth}
\centering
\includegraphics[width=.9\linewidth]{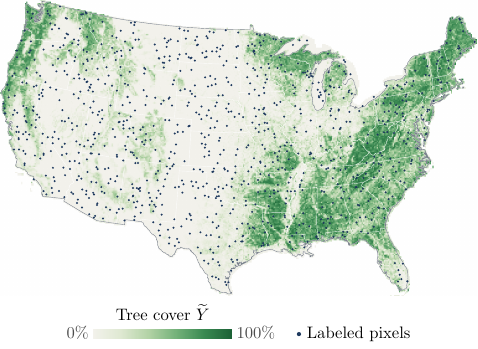}
\caption{}
\end{subfigure}\hfill
\begin{subfigure}[t]{0.49\textwidth}
\centering
\includegraphics[width=.9\linewidth]{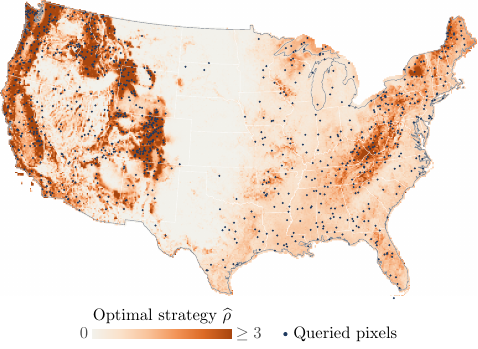}
\caption{}
\end{subfigure}
\caption{
\underline{Application}:
(a) The tree cover percentage $\wt\Y$ from the map product, and the $n=983$ labeled pixels where $Y$ is observed. (b) Estimated optimal strategy $\wh\rho$ and the realized query set of $m=961$ out of $N=983{,}238$ pool pixels under the budget $b=1$.}
\label{fig:application}
\end{figure}

We apply the proposed framework to study how tree cover in the contiguous United States in 2021 is associated with the aridity index, elevation, and slope, using the data compiled by \citet{LuKlugerBatesWang2025}. Each data point is a pixel with 30\,m resolution. The outcome $Y$ is the percentage of the pixel covered by tree canopy, which was obtained for a simple random sample of $n=983$ pixels by manually labeling a high-resolution satellite image of each pixel. The pool consists of $N=983{,}238$ pixels drawn by simple random sampling from the same region. The covariates $\X$ are extracted from public global maps of climate and terrain and are available for every pixel at negligible cost, and a larger aridity index indicates a more humid climate. The synthetic label $\wt\Y$ is the tree cover percentage reported by the USFS Tree Canopy Cover product \citep{USDAForestService2023}, which is predicted from Landsat and Sentinel-2 imagery, cropland data, and terrain data using machine learning models trained on human-labeled images. In this dataset, the map product has already been generated for the entire country and is publicly available. For the purpose of illustration, we treat $\wt\Y$ for each pool pixel as unobserved until that pixel is queried,
which allows us to compare the proposed method under different budgets with the case of an unlimited budget, in which every pool pixel is queried.
\Cref{fig:application}(a) displays the synthetic label $\wt\Y$ from the map product together with the locations of the labeled pixels.

The parameter of interest $\bb_0$ is the vector of least-squares coefficients of $Y$ on $\X$, and we focus on the three slopes. The covariates are standardized to put the slopes on a comparable scale, and we set $\M=\operatorname{diag}(0,1,1,1)$, so that the criterion $\calV(\rho)$ is the total asymptotic variance of the three slope estimators. We implement the proposed method using \Cref{alg:crossfit} with five folds and XGBoost \citep{ChenGuestrin2016} for nuisance estimation, at budgets $b=1$, $5$, and $20$, which correspond to querying $0.1\%$, $0.5\%$, and $2\%$ of the pool.

\begin{table}[!htbp]
\centering
\caption{
\underline{Application}:
Point estimates (Est.), standard errors (SE), and $95\%$ confidence intervals (CI) of the three coefficients in their original units.}
\label{tab:application}
\small
\setlength{\tabcolsep}{3pt}
\begin{tabular}{@{}cccccccccccc@{}}
\toprule
 &  &  & \multicolumn{3}{c}{Aridity index} & \multicolumn{3}{c}{Elevation (km)} & \multicolumn{3}{c}{Slope (degree)} \\
\cmidrule(lr){4-6}\cmidrule(lr){7-9}\cmidrule(l){10-12}
Method & $b$ & Query (\%) & Est. & SE & $95\%$ CI & Est. & SE & $95\%$ CI & Est. & SE & $95\%$ CI \\
\midrule
Labeled-only & -- & 0.0 & $43.08$ & $4.52$ & [$34.23$, $51.93$] & $-0.20$ & $2.00$ & [$-4.12$, $3.71$] & $1.05$ & $0.19$ & [$0.67$, $1.43$] \\
\midrule
\multirow{4}{*}{Proposed} & 1 & 0.1 & $44.77$ & $2.07$ & [$40.72$, $48.82$] & $0.54$ & $1.32$ & [$-2.05$, $3.13$] & $1.00$ & $0.14$ & [$0.74$, $1.27$] \\
 & 5 & 0.5 & $44.36$ & $1.89$ & [$40.67$, $48.06$] & $0.45$ & $1.21$ & [$-1.93$, $2.82$] & $1.08$ & $0.12$ & [$0.84$, $1.32$] \\
 & 20 & 2.0 & $44.65$ & $1.82$ & [$41.08$, $48.22$] & $0.16$ & $1.17$ & [$-2.12$, $2.45$] & $1.06$ & $0.12$ & [$0.83$, $1.29$] \\
 & $\infty$ & 100.0 & $44.42$ & $1.80$ & [$40.89$, $47.94$] & $0.10$ & $1.15$ & [$-2.16$, $2.35$] & $1.05$ & $0.12$ & [$0.82$, $1.28$] \\
\bottomrule
\end{tabular}
\end{table}

\Cref{fig:application}(b) illustrates the estimated optimal strategy $\wh\rho$ at $b=1$ across the contiguous United States, together with the locations of the queried pool pixels. The strategy is clearly far from uniform and concentrates the queries in mountainous or humid regions where the estimated signal $\wh s$ is large, such as the Pacific coast ranges, the Rocky Mountains, and the Appalachians, while assigning almost none to the Great Plains.
\Cref{tab:application} reports the point estimates, standard errors, and $95\%$ confidence intervals of the three coefficients for the labeled-only estimator and for the proposed method at budgets $b=1$, $5$, and $20$ and with an unlimited budget. For the aridity index, querying only $0.1\%$ of the pool ($b=1$) reduces the standard error from $4.52$ to $2.07$, close to the $1.80$ achieved by querying every pool pixel. The same pattern holds for elevation and slope. Once $2\%$ of the pool is queried ($b=20$), querying the remaining pixels yields little further reduction in the standard errors of all three coefficients. All methods indicate that tree cover is higher in more humid climates and on steeper terrain, with no significant association with elevation.

\section{Discussion}\label{sec:discussion}

Generative AI has become a powerful tool for scientific research across a broad spectrum of disciplines.
However, the substantial computational and financial costs associated with generating synthetic labels at scale naturally raise the question of whether it is necessary to query AI models for every single observation.
In this paper, we propose a principled framework to answer this question completely.
Given a limited query budget, we have developed an optimal query strategy and a corresponding efficient estimator for the parameter of interest.
Our results also provide practical guidance on how large a query budget is needed to retain most of the efficiency gain attainable by generating synthetic labels for the entire unlabeled pool.

We hope that our work will stimulate further research in several related directions.
First, in applications, the labeled sample and the unlabeled pool may arise from different populations.
In the presence of such a distribution shift, particular care must be taken in defining the parameter of interest.
It would be of interest to investigate how the choice of the target population affects both the identification of the parameter and the optimal query strategy.
Second, researchers may have access to multiple AI models that differ in both predictive performance and query cost. Moreover, their relative predictive performance may vary across observations, so that an AI model that performs better for one subpopulation may be less desirable for another.
A natural extension of our framework would be to jointly determine which observations to query and which AI model to use for each selected observation.

\section*{Acknowledgement}
This research is supported in part by the US National Science Foundation (DMS 2310942, 2610561).

\section*{Data Availability}
The code and data for reproducing the simulation studies and the application are available at \url{https://github.com/jw-shan/optimal-AI-query}.

\section*{Disclosure of AI Use}
The authors used Claude Opus 5.5 and Fable 5.2 (Anthropic) and ChatGPT 6.3 Astra (OpenAI) to assist with coding, exploring and checking parts of the technical derivations, preparing figures, and language editing. All results were verified by the authors, who take full responsibility for the content of this paper.

\bibliographystyle{apalike}
\bibliography{reference}

\clearpage
\appendix
\crefalias{section}{appendix}
\crefalias{subsection}{subappendix}
\allowdisplaybreaks%

\newcommand{\appendixnumbering}[1]{%
  \counterwithin*{#1}{section}%
  \expandafter\renewcommand\csname the#1\endcsname{\thesection.\arabic{#1}}%
  \expandafter\def\csname theH#1\endcsname{appendix.\thesection.\arabic{#1}}%
}
\appendixnumbering{equation}
\appendixnumbering{Th}
\appendixnumbering{Lem}
\appendixnumbering{Pro}
\appendixnumbering{Cor}
\appendixnumbering{assumption}
\appendixnumbering{Def}
\appendixnumbering{Rem}
\appendixnumbering{example}
\appendixnumbering{figure}
\appendixnumbering{table}

\section*{Appendix}
The appendix is organized as follows.
\Cref{app:notation} summarizes the notation used in the main text.
\Cref{app:proofs} contains the proofs of the main results.
\Cref{app:lemmas} collects auxiliary lemmas and their proofs.
\Cref{sec:ext-joint} considers querying only a fraction of the labeled units.

\section{Notation}\label{app:notation}
\Cref{tab:notsetup,tab:notdesign} summarize the notation used in the main text, and \Cref{tab:notrobust} summarizes the notation used in the appendix.

{\small\renewcommand{\arraystretch}{1.15}\captionsetup{font=normalsize}
\begin{longtable}{lp{0.68\textwidth}}
\caption{Notation for the data, query strategy and augmented estimator.}\label{tab:notsetup}\\
\toprule
\endfirsthead
\multicolumn{2}{@{}l}{\normalsize\tablename~\thetable\ (continued)}\\
\toprule
\endhead
\bottomrule
\endfoot
\bottomrule
\endlastfoot
$\X$, $Y$, $\rec$, $\wt\Y$ & Covariates, outcome, record, and synthetic label; see \Cref{sec:formulation}\\
$\mP$, $\mP_\X$ & Distributions of $(\X,Y,\wt\Y)$ and of $\X$ in the study population; see \Cref{sec:setup}\\
$\mQ_\X$ & Distribution of $\X$ for the queried pool units; see \Cref{sec:setup}\\
$\rho(\x)$ & $\rd\mQ_\X/\rd\mP_\X=\lambda/\E_\mP(\lambda)$, also referred to as the query strategy; see \Cref{sec:setup}\\
$r_j$, $\calS$, $m$ & Query indicator, $\{j:r_j=1\}$ and $|\calS|$; see \Cref{sec:setup}\\
$\lambda(\x)$ & Query probability given $\x$; see \Cref{sec:setup}\\
$b$ & Pool query budget per labeled unit; see \Cref{sec:setup}\\
$\ell_\bb(\x,y)$, $\bb_0$ & Loss function and $\arg\min_{\bb\in\calB}\E_\mP\{\ell_\bb(\X,Y)\}$; see \Cref{sec:formulation}\\
$L_n(\bb)$, $\wh\bb_\nv$ & $n^{-1}\sum_{i=1}^n\ell_\bb(\x_i,y_i)$ and its minimizer; see \Cref{sec:estimation}\\
$\bH$, $\bSigma$, $\V_\nv$ & $\E_\mP(\nabla^2\ell_{\bb_0})$, $\var_\mP(\nabla\ell_{\bb_0})$ and $\bH^{-1}\bSigma\bH^{-1}$; see \Cref{sec:estimation}\\
$\bphi(\x)$, $\bpsi(\x,\wt\y)$ & Augmentation functions; see Eqs.~\eqref{eq:Dphi} and \eqref{eq:Dpsi}\\
$\D_\phi$, $\D_\psi$, $\D$ & Contrasts and $(\D_\phi\trans,\D_\psi\trans)\trans$; see Eqs.~\eqref{eq:Dphi} and \eqref{eq:Dpsi}\\
$\B_\D$ & $\{\cov_\mP(\nabla\ell_{\bb_0},\bphi),\cov_\mP(\nabla\ell_{\bb_0},\rho\bpsi)\}$; see \Cref{sec:estimation}\\
$\bSigma_\D$ & Matrix with blocks $\var_\mP(\bphi)$, $\cov_\mP(\bphi,\rho\bpsi)$ and $\var_\mP(\rho\bpsi)+b^{-1}\var_\mQ(\bpsi)$; see \Cref{sec:estimation}\\
$\bLambda$, $\wh\bLambda$ & $\B_\D\bSigma_\D^{-1}$ and its estimator; see \Cref{sec:estimation}\\
$\wh\bb(\rho;\bphi,\bpsi)$ & Augmented estimator; see Eq.~\eqref{eq:estimator}\\
$\V(\rho;\bphi,\bpsi)$ & $\bH^{-1}(\bSigma-\B_\D\bSigma_\D^{-1}\B_\D\trans)\bH^{-1}$; see \Cref{thm:clt}\\
$\bmu(\x)$, $\wt\bmu(\x,\wt\y)$, $\bOmega(\x)$ & $\E_\mP(\nabla\ell_{\bb_0}\mid\x)$, $\E_\mP(\nabla\ell_{\bb_0}\mid\x,\wt\y)$ and $\var_\mP(\wt\bmu\mid\x)$; see \Cref{sec:estimation}\\
$\bphi^*(\x)$, $\bpsi^*(\x,\wt\y)$ & $\bmu(\x)$ and $\{\wt\bmu(\x,\wt\y)-\bmu(\x)\}/\{1+b\rho(\x)\}$\\
$\calM_\rho$ & Model for the observed data under the query strategy $\rho$, in which $\mP_\X$ is known and the conditional distribution of $(Y,\wt\Y)$ given $\X$ is unrestricted\\
$\V_\opt(\rho)$ & Semiparametric efficiency bound for $\bb_0$ under $\calM_\rho$; see \Cref{thm:clt}\\
\end{longtable}
}

{\small\renewcommand{\arraystretch}{1.15}\captionsetup{font=normalsize}
\begin{longtable}{lp{0.68\textwidth}}
\caption{Notation for the optimal query strategy and implementation.}\label{tab:notdesign}\\
\toprule
\endfirsthead
\multicolumn{2}{@{}l}{\normalsize\tablename~\thetable\ (continued)}\\
\toprule
\endhead
\bottomrule
\endfoot
\bottomrule
\endlastfoot
$\M$, $\calV(\rho)$ & Weight matrix and $\tr\{\M\V_\opt(\rho)\}$; see \Cref{sec:optimal-rule}\\
$s(\x)$ & Signal $[\tr\{\M\bH^{-1}\bOmega(\x)\bH^{-1}\}]^{1/2}$; see \Cref{sec:optimal-rule}\\
$\rho^*$ & Optimal query strategy; see Eq.~\eqref{eq:objective}\\
$\tau$ & Water-filling threshold for $\rho^*$; see \Cref{sec:optimal-rule}\\
$\rho_j$, $s_j$, $\wh s_j$ & $\rho(\x_j)$, $s(\x_j)$ and $\wh s(\x_j)$, where $\wh s$ is an estimator of $s$; see \Cref{sec:optimal-rule}\\
$\wh\rho_j$, $\wh\tau$ & Empirical water-filling rule and its threshold; see Eqs.~\eqref{eq:empirical-waterfill} and \eqref{eq:empirical-tau}\\
$\wh\rho(\x)$ & $b^{-1}\max\{0,\wh s(\x)/\wh\tau-1\}$; see \Cref{sec:optimal-rule}\\
$K$, $\calI_k$, $\calJ_k$, $n_k$, $N_k$ & Number of folds, folds of the labeled sample and of the pool, and their sizes; see \Cref{sec:implementation}\\
$\calI_{-k}$, $\calI_{-k}^{(1)}$, $\calI_{-k}^{(2)}$ & $\bigcup_{l\ne k}\calI_l$ and its two parts; see \Cref{sec:implementation}\\
$\wh\tau_k$, $\wh\rho_k$ & Fitted threshold and query strategy on $\calJ_k$; see Eq.~\eqref{eq:empirical_tau_constraint}\\
$\wh\lambda_j$, $\calS_k$, $m_k$ & $(bn_k/N_k)\wh\rho_k(\x_j)$, queried units in $\calJ_k$ and their number; see \Cref{sec:implementation}\\
$\D_{\phi,k}$, $\D_{\psi,k}$ & Contrasts computed on fold $k$; see \Cref{sec:implementation}\\
$\wh\bb_\opt$ & Cross-fitted estimator; see Algorithm~\ref{alg:crossfit}\\
$\wh\V$ & Estimator of the asymptotic variance of $\wh\bb_\opt$; see Eq.~\eqref{eq:crossfit-variance}\\
$\calV_0$ & $\tr[\M\bH^{-1}\E_\mP\{\var_\mP(\nabla\ell_{\bb_0}\mid\X)\}\bH^{-1}]$; see \Cref{sec:comparison}\\
$\calV_\infty$ & $\tr[\M\bH^{-1}\E_\mP\{\var_\mP(\nabla\ell_{\bb_0}\mid\X,\wt\Y)\}\bH^{-1}]$; see \Cref{sec:comparison}\\
$\calV_b$ & $\calV(\rho^*)$ at budget $b$; see \Cref{sec:comparison}\\
$\RF(b)$ & Recovered fraction $(\calV_0-\calV_b)/(\calV_0-\calV_\infty)$; see \Cref{sec:comparison}\\
$\cv$ & $[\var_\mP\{s(\X)\}]^{1/2}/\E_\mP\{s(\X)\}$; see \Cref{sec:comparison}\\
\end{longtable}
}

{\small\renewcommand{\arraystretch}{1.15}\captionsetup{font=normalsize}
\begin{longtable}{lp{0.6\textwidth}}
\caption{Notation used in the appendix.}\label{tab:notrobust}\\
\toprule
\endfirsthead
\multicolumn{2}{@{}l}{\normalsize\tablename~\thetable\ (continued)}\\
\toprule
\endhead
\bottomrule
\endfoot
\bottomrule
\endlastfoot
$Pf$, $\|f\|_2$ & $\E_\mP\{f(\X,Y,\wt\Y)\}$ for a function $f$ of $(\x,y,\wt\y)$, with any fitted function in $f$ held fixed, and $(P\|f\|^2)^{1/2}=\|f\|_{L^2(\mP)}$\\
$\E(f\mid\X)$ & The function $\x\mapsto\int f(\x,\wt\y)\,\mP_{\wt\Y\mid\X}(\rd\wt\y\mid\x)$, for $f=f(\x,\wt\y)$\\
$\v^{\otimes2}$ & $\v\v\trans$, for a vector $\v$\\
$P_n$, $P_{\calI_k}$ & Averages over the labeled sample and over the labeled fold $\calI_k$\\
$P_N$, $P_{\calJ_k}$ & Averages over the pool and over the pool fold $\calJ_k$\\
$w_k$ & $n_k/n$, so that $P_n=\sum_{k=1}^Kw_kP_{\calI_k}$\\
$Q_k$ & $Q_kf=m_k^{-1}\sum_{j\in\calS_k}f(\x_j,\wt\y_j)$\\
$\calT_k$ & $\sigma$-field generated by the labeled observations in $\calI_{-k}$, which is independent of the labeled observations in $\calI_k$ and of the pool covariates and synthetic labels\\
$\calF_k$ & $\sigma$-field generated by $\calT_k$ and all pool covariates\\
$\calG$ & $\sigma$-field generated by all labeled observations and all pool covariates\\
$\wh\e_k$, $\bar\e$ & $\wh{\wt\bmu}_k-\wh\bmu_k$ and $\bar{\wt\bmu}-\bar\bmu$; see \Cref{sec:implementation,sec:theory}\\
$\bar\tau$ & Solution of \eqref{eq:tau} with $s$ replaced by $\bar s$, so that $\bar\rho=b^{-1}\max(0,\bar s/\bar\tau-1)$\\
$\wh\rho_{k,t}$, $\wh\bpsi_{k,t}$ & $b^{-1}\max\{0,\wh s_k/\max(t,\bar\tau/2)-1\}$ and $\wh\e_k/(1+b\wh\rho_{k,t})$, for a threshold $t\ge0$; see \Cref{lem:nuisance}\\
$\wh\tau_k$, $\tau_k^\dagger$ & Solutions in $[0,\infty)$ of $P_{\calJ_k}\max(0,\wh s_k-t)=bt$ and $P\max(0,\wh s_k-t)=bt$; see \Cref{lem:nuisance}\\
$\bar\B_\phi$, $\bar\B_\psi$, $\bar\bSigma_\phi$, $\bar\bSigma_{\phi\psi}$ & $\cov_\mP(\nabla\ell_{\bb_0},\bar\bphi)$, $\cov_\mP(\nabla\ell_{\bb_0},\bar\rho\,\bar\bpsi)$, $\var_\mP(\bar\bphi)$ and $\cov_\mP(\bar\bphi,\bar\rho\,\bar\bpsi)$\\
$\bar\bt$ & $P(\bar\rho\,\bar\bpsi)$\\
$\bar\C$, $\bar{\wt\C}$ & $\var_\mP(\bar\rho\,\bar\bpsi)$ and $P(\bar\rho\,\bar\bpsi\bar\bpsi\trans)-\bar\bt\bar\bt\trans$, the two parts of the lower right block of $\bSigma_\D$ evaluated at $(\bar\rho,\bar\bpsi)$; see \Cref{tab:notclt}\\
$\bar\bSigma_\psi$, $\bar\B_\D$, $\bar\bSigma_\D$ & $\bar\C+b^{-1}\bar{\wt\C}$, $(\bar\B_\phi,\bar\B_\psi)$, and the matrix with blocks $\bar\bSigma_\phi$, $\bar\bSigma_{\phi\psi}$, $\bar\bSigma_\psi$; see \Cref{tab:notclt}\\
$\bar\bLambda$, $\bar\V$ & $\bar\B_\D\bar\bSigma_\D^{-1}$ and $\V(\bar\rho;\bar\bphi,\bar\bpsi)$; see \Cref{prop:cf-robust}\\
$\bar\h$ & $(\nabla\ell_{\bb_0}\trans,\bar\bphi\trans,\bar\rho\,\bar\bpsi\trans)\trans$; see \Cref{lem:cf-limits}\\
$q$, $\eta$ & $2+\delta$ and $\delta/2$, with $\delta$ in \Cref{as:crossfit}(i)--(ii)\\
\end{longtable}
}
\FloatBarrier

\section{Proofs}\label{app:proofs}

\subsection{Proof of \texorpdfstring{\Cref{thm:clt}}{Theorem \ref{thm:clt}}}\label{app:proof-clt}
\begin{proof}
\textbf{Part (i).} We first prove the consistency of $\wh\bb$.
By \Cref{lem:blocks}(ii) and \ref{lem:plugin}, we have $\wh\bLambda\convp\bLambda$ and $\sqrt n\,\D=O_p(1)$, so that $\wh\bLambda\D\convp\0$.
Since $L_n(\bb)-\bb\trans\wh\bLambda\D$ is convex in $\bb$ and converges in probability to $\E_\mP(\ell_\bb)$ for each $\bb$ in a neighborhood of $\bb_0$, where $\E_\mP(\ell_\bb)$ is uniquely minimized at $\bb_0$ by \Cref{as:main}(iii), Theorem~2.7 of \citet{NeweyMcFadden1994} gives $\wh\bb\convp\bb_0$.

We next derive the asymptotic distribution of $\wh\bb$. Since $\nabla^2L_n(\bb)$ converges in probability to $\E_\mP(\nabla^2\ell_\bb)$ uniformly in a neighborhood of $\bb_0$ by \Cref{as:main}(iv), a Taylor expansion of \eqref{eq:estimator}, as in \citet[Theorem~3.1]{NeweyMcFadden1994}, implies that
\begin{align}\label{eq:app_cltexpansion}
\sqrt n(\wh\bb-\bb_0)=-\bH^{-1}\sqrt n\{\nabla L_n(\bb_0)-\wh\bLambda\D\}+o_p(1).
\end{align}
Moreover,
\begin{align}\label{eq:app_cltplugin}
 \sqrt n\{\nabla L_n(\bb_0)-\wh\bLambda\D\} &=\sqrt n\{\nabla L_n(\bb_0)-\bLambda\D\}+(\bLambda-\wh\bLambda)\sqrt{n}\,\D \nonumber\\
 &=\sqrt n\{\nabla L_n(\bb_0)-\bLambda\D\}+o_p(1),
\end{align}
where the last equality follows from $\sqrt{n}\D=O_p(1)$ and $\wh\bLambda\convp\bLambda$ by \Cref{lem:blocks}(ii) and \ref{lem:plugin}.
Then, \Cref{lem:blocks}(ii) implies that
\begin{align}
\sqrt n\{\nabla L_n(\bb_0)-\bLambda\D\}
&\convd N\left\{\0,
\begin{pmatrix}
    \I_p\\ -\bLambda\trans
\end{pmatrix}\trans\begin{pmatrix}\bSigma&\B_\D\\ \B_\D\trans&\bSigma_\D\end{pmatrix}\begin{pmatrix}
    \I_p\\ -\bLambda\trans
\end{pmatrix}\right\}\notag\\*
&=N\left\{\0,\bSigma-\B_\D \bSigma_\D^{-1}\B_\D\trans \right\}.\label{eq:app_cltlimit}
\end{align}
Combining \eqref{eq:app_cltexpansion}--\eqref{eq:app_cltlimit} and Slutsky's theorem yields that
\begin{align*}
\sqrt n(\wh\bb-\bb_0)\convd N\bigl\{\0,\bH^{-1}\left(\bSigma-\B_\D \bSigma_\D^{-1}\B_\D\trans\right)\bH^{-1} \bigr\}
= N\bigl\{\0,\V(\rho;\bphi,\bpsi)\bigr\}.
\end{align*}

\medskip\noindent\textbf{Part (ii).} We first show that $\V(\rho;\bphi,\bpsi)\succeq\V_\opt(\rho)$ for any $(\bphi,\bpsi)$, where
\begin{align*}
\V_\opt(\rho)=\bH^{-1}\left[
\E_\mP\{\var_\mP(\nabla\ell_{\bb_0}\mid\X,\wt\Y)\}
+\E_\mP\left\{\frac{\bOmega(\X)}{1+b\rho(\X)}\right\}
\right]\bH^{-1}.
\end{align*}
Let $\D_{\phi^*}$ and $\D_{\psi^*}$ denote \eqref{eq:Dphi} and \eqref{eq:Dpsi} with $(\bphi,\bpsi)$ replaced by $(\bphi^*,\bpsi^*)$. Under \Cref{as:main}(i)--(iv), \Cref{lem:blocks} applied to the stacked functions $(\bphi\trans,\bphi^{*\trans})\trans$ and $(\bpsi\trans,\bpsi^{*\trans})\trans$ gives
\begin{align*}
\sqrt n\,(\nabla L_n(\bb_0)\trans,\D_\phi\trans,\D_\psi\trans,\D_{\phi^*}\trans,\D_{\psi^*}\trans)\trans
\convd(\G_0\trans,\G_\phi\trans,\G_\psi\trans,\G_{\phi^*}\trans,\G_{\psi^*}\trans)\trans,
\end{align*}
where the limit is a mean-zero normal vector with $\var(\G_0)=\bSigma$ and
\begin{align}\label{eq:app_optblocks}
\cov\left\{\begin{pmatrix}\G_0\\ \G_{\phi^*}\\ \G_{\psi^*}\end{pmatrix},
\begin{pmatrix}\G_\phi\\ \G_\psi\end{pmatrix}\right\}
=\begin{pmatrix}
\cov_\mP(\nabla\ell_{\bb_0},\bphi)&\cov_\mP(\nabla\ell_{\bb_0},\rho\bpsi)\\
\cov_\mP(\bphi^*,\bphi)&\cov_\mP(\bphi^*,\rho\bpsi)\\
\cov_\mP(\rho\bpsi^*,\bphi)&\cov_\mP(\rho\bpsi^*,\rho\bpsi)+b^{-1}\cov_\mQ(\bpsi^*,\bpsi)
\end{pmatrix}.
\end{align}
The lemma applies because
\begin{align*}
  &\E_\mP\|\bphi^*\|^2=\E_\mP\|\bmu\|^2\le\E_\mP\|\nabla\ell_{\bb_0}\|^2<\infty,\\
  \mbox{and}\quad
  &\E_\mP\{(1+\rho)^2\|\bpsi^*\|^2\}\le\max(1,b^{-2})\,\E_\mP\|\wt\bmu-\bmu\|^2<\infty.
\end{align*}
Let $\G_\D=(\G_\phi\trans,\G_\psi\trans)\trans$ and $\bxi^*=\G_0-\G_{\phi^*}-b\G_{\psi^*}$. By \eqref{eq:app_cltlimit}, we have
\begin{align}
\bH\V(\rho;\bphi,\bpsi)\bH
&=\var(\G_0-\bLambda\G_\D)
=\var\{\bxi^*+(\G_{\phi^*}+b\G_{\psi^*}-\bLambda\G_\D)\}\notag\\*
&=\var(\bxi^*)+\var(\G_{\phi^*}+b\G_{\psi^*}-\bLambda\G_\D)\notag\\*
&\quad+\cov(\bxi^*,\G_{\phi^*}+b\G_{\psi^*}-\bLambda\G_\D)
+\cov(\G_{\phi^*}+b\G_{\psi^*}-\bLambda\G_\D,\bxi^*).\label{eq:app_optgap}
\end{align}
Then, it suffices to show that, for any $(\bphi,\bpsi)$ satisfying
\Cref{as:main}(ii),
\begin{subequations}\label{eq:app_opttargets}
\begin{align}
      &\cov(\bxi^*,\G_\phi)=\0,\label{eq:app_opttargets_phi}\\
      &\cov(\bxi^*,\G_\psi)=\0,\label{eq:app_opttargets_psi}\\
      &\bH^{-1}\var(\bxi^*)\bH^{-1}=\V_\opt(\rho).\label{eq:app_opttargets_var}
\end{align}
\end{subequations}
Then, combining \eqref{eq:app_optgap} and \eqref{eq:app_opttargets} yields that
\begin{align}\label{eq:app_optdecomp}
\V(\rho;\bphi,\bpsi)
&=\V_\opt(\rho)
 +\bH^{-1}\var(\G_{\phi^*}+b\G_{\psi^*}
                    -\bLambda\G_\D)\bH^{-1}\succeq \V_\opt(\rho).
\end{align}

We now prove \eqref{eq:app_opttargets}. For \eqref{eq:app_opttargets_phi}, by \eqref{eq:app_optblocks} and $\bphi^*=\bmu$, we have
\begin{align*}
\cov(\bxi^*,\G_\phi)
=\cov_\mP(\nabla\ell_{\bb_0}-\bmu,\bphi)-b\cov_\mP(\rho\bpsi^*,\bphi)
=\0,
\end{align*}
where the last equality uses $\bmu(\x)=\E_\mP(\nabla\ell_{\bb_0}\mid\x)$, $\E_\mP(\bpsi^*\mid\x)=\0$, and the fact that $\bphi$ and $\rho$ are functions of $\X$.
For \eqref{eq:app_opttargets_psi}, by \eqref{eq:app_optblocks} and $\bphi^*=\bmu$, we have
\begin{align*}
\cov(\bxi^*,\G_\psi)
&=\cov_\mP(\nabla\ell_{\bb_0},\rho\bpsi)-\cov_\mP(\bmu,\rho\bpsi)
-b\cov_\mP(\rho\bpsi^*,\rho\bpsi)-\cov_\mQ(\bpsi^*,\bpsi)\\
&=\E_\mP(\rho\wt\bmu\bpsi\trans)-\E_\mP(\rho\bmu\bpsi\trans)
-b\E_\mP(\rho^2\bpsi^*\bpsi\trans)-\E_\mP(\rho\bpsi^*\bpsi\trans)\\
&=\E_\mP\bigl[\rho\{\wt\bmu-\bmu-(1+b\rho)\bpsi^*\}\bpsi\trans\bigr]
=\0,
\end{align*}
where the second equality uses $\wt\bmu(\x,\wt\y)=\E_\mP(\nabla\ell_{\bb_0}\mid\x,\wt\y)$, $\E_\mP(\nabla\ell_{\bb_0})=\E_\mP(\bmu)=\0$, $\E_\mP(\rho\bpsi^*)=\E_\mQ(\bpsi^*)=\0$ and $\rd\mQ/\rd\mP=\rho$, and the last uses the definition of $\bpsi^*$.
For \eqref{eq:app_opttargets_var},
by \eqref{eq:app_opttargets_phi} and \eqref{eq:app_opttargets_psi} with $(\bphi,\bpsi)=(\bphi^*,\bpsi^*)$, $\bxi^*$ is uncorrelated with both $\G_{\phi^*}$ and
$\G_{\psi^*}$, and thus $\var(\bxi^*)=\cov(\bxi^*,\G_0)$. Then,
\begin{align*}
\var(\bxi^*)
&=\bSigma-\cov_\mP(\bmu,\nabla\ell_{\bb_0})-b\cov_\mP(\rho\bpsi^*,\nabla\ell_{\bb_0})\\*
&=\bSigma-\var_\mP(\bmu)-b\,\E_\mP\{\rho\bpsi^*(\wt\bmu-\bmu)\trans\}\\*
&=\E_\mP\{\var_\mP(\nabla\ell_{\bb_0}\mid\X,\wt\Y)\}+\E_\mP\{\bOmega(\X)\}
-\E_\mP\biggl\{\frac{b\rho(\X)\bOmega(\X)}{1+b\rho(\X)}\biggr\}\\*
&=\E_\mP\{\var_\mP(\nabla\ell_{\bb_0}\mid\X,\wt\Y)\}
+\E_\mP\biggl\{\frac{\bOmega(\X)}{1+b\rho(\X)}\biggr\},
\end{align*}
where the first equality uses \eqref{eq:app_optblocks} with $(\bphi,\bpsi)=(\bphi^*,\bpsi^*)$, the second uses $\bmu(\x)=\E_\mP(\nabla\ell_{\bb_0}\mid\x)$, $\wt\bmu(\x,\wt\y)=\E_\mP(\nabla\ell_{\bb_0}\mid\x,\wt\y)$ and $\E_\mP(\bpsi^*\mid\x)=\0$, and the third uses the law of total variance, $\bpsi^*(\x,\wt\y)=\{\wt\bmu(\x,\wt\y)-\bmu(\x)\}/\{1+b\rho(\x)\}$ and $\bOmega(\x)=\var_\mP(\wt\bmu\mid\x)$.
Multiplying on both sides by $\bH^{-1}$ gives
$\bH^{-1}\var(\bxi^*)\bH^{-1}=\V_\opt(\rho)$, which is \eqref{eq:app_opttargets_var}. This proves \eqref{eq:app_optdecomp}.

We next show that $\V_\opt(\rho)$ is the semiparametric efficiency bound for $\bb_0$ under $\calM_\rho$. The likelihoods of a labeled unit and of a queried pool unit are
\begin{align}\label{eq:app-proof-clt-likelihood}
f(\x)f(\wt\y\mid\x)f(y\mid\x,\wt\y)
~~\mbox{and}~~
\rho(\x)f(\x)f(\wt\y\mid\x),
\end{align}
respectively, where $f(\x)$, $f(\wt\y\mid\x)$ and $f(y\mid\x,\wt\y)$ are the density of $\X$, the conditional density of $\wt\Y$ given $\x$, and the conditional density of $Y$ given $(\x,\wt\y)$ under $\mP$, and $\rho(\x)f(\x)$ is the density of $\X$ under $\mQ_\X$. Under $\calM_\rho$, $f(\x)$ and $\rho(\x)$ are known, and $f(\wt\y\mid\x)$ and $f(y\mid\x,\wt\y)$ are unrestricted. The pool units that are not queried carry no information about $\bb_0$, since the joint distribution of $(\x_j,r_j)$ is known.

Consider a regular parametric submodel indexed by $\alpha$ as
\begin{align}\label{eq:app_submodel}
f(\x)f(\wt\y\mid\x;\alpha)f(y\mid\x,\wt\y;\alpha)
~~\mbox{and}~~
\rho(\x)f(\x)f(\wt\y\mid\x;\alpha),
\end{align}
which equal \eqref{eq:app-proof-clt-likelihood} at $\alpha=0$. Then, the score functions are
\begin{align*}
S_1(\x,y,\wt\y)=u_1(\wt\y\mid\x)+u_2(y\mid\x,\wt\y)
~~\mbox{and}~~
S_0(\x,\wt\y)=u_1(\wt\y\mid\x),
\end{align*}
respectively, where $u_1(\wt\y\mid\x)=\partial\log\{f(\wt\y\mid\x;\alpha)\}/\partial\alpha|_{\alpha=0}$ and $u_2(y\mid\x,\wt\y)=\partial\log\{f(y\mid\x,\wt\y;\alpha)\}/\partial\alpha|_{\alpha=0}$.
Thus, the tangent space is
\begin{align}\label{eq:app_tangent}
\calT=\bigl\{\bigl(u_1(\wt\y\mid\x)+u_2(y\mid\x,\wt\y),\,u_1(\wt\y\mid\x)\bigr)\bigr\},
\end{align}
where $u_1(\wt\y\mid\x)$ satisfies $\E_\mP\{u_1(\wt\Y\mid\x)\mid\x\}=0$, and $u_2(y\mid\x,\wt\y)$ satisfies $\E_\mP\{u_2(Y\mid\x,\wt\y)\mid\x,\wt\y\}=0$.

Under the parametric submodel \eqref{eq:app_submodel}, the parameter of interest $\bb(\alpha)$ is the solution to
\begin{align}\label{eq:app_estimand}
\int\nabla\ell_{\bb(\alpha)}(\x,y)f(y\mid\x,\wt\y;\alpha)f(\wt\y\mid\x;\alpha)f(\x)\rd y\,\rd\wt\y\,\rd\x=\0.
\end{align}
Differentiating \eqref{eq:app_estimand} at $\alpha=0$ gives
\begin{align}
\frac{\partial\bb(\alpha)}{\partial\alpha}\Big|_{\alpha=0}
&=-\bH^{-1}\int\nabla\ell_{\bb_0}(\x,y)\{u_1(\wt\y\mid\x)+u_2(y\mid\x,\wt\y)\}f(y\mid\x,\wt\y)f(\wt\y\mid\x)f(\x)\rd y\,\rd\wt\y\,\rd\x\notag\\
&=-\bH^{-1}\bigl\{\E_\mP(\wt\bmu u_1)+\E_\mP(\nabla\ell_{\bb_0}u_2)\bigr\},\label{eq:app_pathderiv}
\end{align}
by $\bH=\E_\mP(\nabla^2\ell_{\bb_0})$ and $\wt\bmu(\x,\wt\y)=\E_\mP(\nabla\ell_{\bb_0}\mid\x,\wt\y)$.
Let
\begin{align}
\bvarphi_1(\x,y,\wt\y)=-\bH^{-1}\bigl\{\nabla\ell_{\bb_0}(\x,y)-\wt\bmu(\x,\wt\y)+\bpsi^*(\x,\wt\y)\bigr\},~\mbox{and}~
\bvarphi_0(\x,\wt\y)=-\bH^{-1}\bpsi^*(\x,\wt\y).\label{eq:app_eif}
\end{align}
It is easy to check that $\E_\mP\{\nabla\ell_{\bb_0}(\x,Y)-\wt\bmu(\x,\wt\y)\mid\x,\wt\y\}=\0$ and $\E_\mP\{\bpsi^*(\x,\wt\Y)\mid\x\}=\0$, which implies that $(\bvarphi_1,\bvarphi_0)\in\calT$.
Since $m/n\convp b$ by \Cref{lem:blocks}(i), it suffices to prove
\begin{align}\label{eq:app_pathwise}
\frac{\partial\bb(\alpha)}{\partial\alpha}\Big|_{\alpha=0}=\E_\mP(\bvarphi_1S_1)+b\,\E_\mQ(\bvarphi_0S_0).
\end{align}
Then, Theorem~3.11.2 of \citet{Vaart_ep_1996} implies that
the semiparametric efficiency bound for $\bb_0$ under $\calM_\rho$ is
\begin{align*}
&\E_\mP(\bvarphi_1\bvarphi_1\trans)+b\,\E_\mQ(\bvarphi_0\bvarphi_0\trans)\\*
&\quad=\bH^{-1}\bigl[\E_\mP\{(\nabla\ell_{\bb_0}-\wt\bmu)(\nabla\ell_{\bb_0}-\wt\bmu)\trans\}+\E_\mP(\bpsi^*\bpsi^{*\trans})+b\,\E_\mQ(\bpsi^*\bpsi^{*\trans})\bigr]\bH^{-1}\\
&\quad=\bH^{-1}\bigl[\E_\mP\{\var_\mP(\nabla\ell_{\bb_0}\mid\X,\wt\Y)\}+\E_\mP\{(1+b\rho)\bpsi^*\bpsi^{*\trans}\}\bigr]\bH^{-1}\\
&\quad=\bH^{-1}\biggl[\E_\mP\{\var_\mP(\nabla\ell_{\bb_0}\mid\X,\wt\Y)\}+\E_\mP\biggl\{\frac{\bOmega(\X)}{1+b\rho(\X)}\biggr\}\biggr]\bH^{-1}
=\V_\opt(\rho),
\end{align*}
where the second equality uses $\rd\mQ/\rd\mP=\rho$, and the third uses $\bpsi^*(\x,\wt\y)=\{\wt\bmu(\x,\wt\y)-\bmu(\x)\}/\{1+b\rho(\x)\}$ and $\bOmega(\x)=\var_\mP(\wt\bmu\mid\x)$.

Now we prove \eqref{eq:app_pathwise}. By \eqref{eq:app_eif},
\begin{align*}
\E_\mP(\bvarphi_1S_1)+b\,\E_\mQ(\bvarphi_0S_0)=-\bH^{-1}(\A_1+\A_2),
\end{align*}
where $\A_1=\E_\mP\{(\nabla\ell_{\bb_0}-\wt\bmu)S_1\}$ and $\A_2=\E_\mP(\bpsi^*S_1)+b\,\E_\mQ(\bpsi^*S_0)$. For $\A_1$, we have
\begin{align*}
\A_1
=\E_\mP\{(\nabla\ell_{\bb_0}-\wt\bmu)(u_1+u_2)\}
=\E_\mP(\nabla\ell_{\bb_0}u_2),
\end{align*}
where the last equality uses $\wt\bmu(\x,\wt\y)=\E_\mP(\nabla\ell_{\bb_0}\mid\x,\wt\y)$ and $\E_\mP\{u_2(Y\mid\x,\wt\y)\mid\x,\wt\y\}=0$. For $\A_2$, we have
\begin{align*}
\A_2
&=\E_\mP\{\bpsi^*(u_1+u_2)\}+b\,\E_\mQ(\bpsi^*u_1)\\
&=\E_\mP\{(1+b\rho)\bpsi^*u_1\}
=\E_\mP\{(\wt\bmu-\bmu)u_1\}
=\E_\mP(\wt\bmu u_1),
\end{align*}
where the second equality uses $\E_\mP\{u_2(Y\mid\x,\wt\y)\mid\x,\wt\y\}=0$ and $\rd\mQ/\rd\mP=\rho$, the third uses the definition of $\bpsi^*$, and the last uses $\E_\mP\{u_1(\wt\Y\mid\x)\mid\x\}=0$. Therefore,
\begin{align*}
\E_\mP(\bvarphi_1S_1)+b\,\E_\mQ(\bvarphi_0S_0)
=-\bH^{-1}\bigl\{\E_\mP(\wt\bmu u_1)+\E_\mP(\nabla\ell_{\bb_0}u_2)\bigr\},
\end{align*}
which is the right-hand side of \eqref{eq:app_pathderiv}. Thus, equation \eqref{eq:app_pathwise} holds and concludes part (ii).

\medskip\noindent\textbf{Part (iii).} We show that the bound is attained when $(\bphi,\bpsi)=(\bphi^*,\bpsi^*)$. In this case, we have $\G_\D=(\G_{\phi^*}\trans,\G_{\psi^*}\trans)\trans$ and $\G_{\phi^*}+b\G_{\psi^*}=(\I_p,b\I_p)\G_\D$. Then,
\begin{align*}
\B_\D=\cov(\G_0,\G_\D)=\cov(\bxi^*,\G_\D)+(\I_p,b\I_p)\var(\G_\D)=(\I_p,b\I_p)\bSigma_\D,
\end{align*}
where the second equality follows from $\G_0=\bxi^*+(\I_p,b\I_p)\G_\D$ and the last from $\cov(\bxi^*,\G_\D)=\0$ by \eqref{eq:app_opttargets_phi} and \eqref{eq:app_opttargets_psi}. Since $\bSigma_\D$ is positive definite by \Cref{as:main}(v), we have $\bLambda=\B_\D\bSigma_\D^{-1}=(\I_p,b\I_p)$ and $\G_{\phi^*}+b\G_{\psi^*}-\bLambda\G_\D=\0$. Hence $\V(\rho;\bphi^*,\bpsi^*)=\V_\opt(\rho)$ by \eqref{eq:app_optdecomp}.
This completes the proof.

\end{proof}

\subsection{Proof of \texorpdfstring{\Cref{thm:empirical-design}}{Theorem \ref{thm:empirical-design}}}\label{app:proof-empirical-design}
\begin{proof}
The objective in \eqref{eq:empirical-objective} is convex, and $\rho_j=1$ for all $j$ is strictly feasible. Thus, Slater's condition holds, and a feasible allocation is optimal if and only if there exist Lagrange multipliers satisfying the Karush--Kuhn--Tucker (KKT) conditions \citep[Section~5.5]{BoydVandenberghe2004}. Multiplying the objective and the budget constraint by $N$, we write the Lagrangian as
\begin{align*}
\sum_{j=1}^N\frac{\wh s_j^2}{1+b\rho_j}
+\omega\left(\sum_{j=1}^N\rho_j-N\right)
-\sum_{j=1}^N\eta_j\rho_j,
\end{align*}
where $\omega\in\mR$ and $\eta_j\ge0$ are the multipliers. The KKT conditions for an allocation $(\wh\rho_1,\ldots,\wh\rho_N)$ with multipliers $\wh\omega$ and $\wh\eta_j$ are, for $j=1,\ldots,N$,
\begin{itemize}
    \item Primal feasibility: $\wh\rho_j\ge0,\quad \sum_{j=1}^N\wh\rho_j=N$;
    \item Dual feasibility: $\wh\eta_j\ge0$;
    \item Complementary slackness: $\wh\eta_j\wh\rho_j=0$;
    \item Stationarity: $\wh\omega=\wh\eta_j+\dfrac{b\wh s_j^2}{(1+b\wh\rho_j)^2}$.
\end{itemize}

Since $\wh s_j>0$ for at least one $j$, the stationarity condition gives $\wh\omega>0$, and we let $\wh\tau=(\wh\omega/b)^{1/2}$.
If $\wh\rho_j>0$, then the complementary slackness condition gives $\wh\eta_j=0$. Then, the stationarity condition gives
\begin{align*}
b\wh\rho_j=\wh s_j/\wh\tau-1,
\end{align*}
which requires $\wh s_j>\wh\tau$ to ensure $\wh\rho_j>0$.
If $\wh\rho_j=0$, then the stationarity condition gives $\wh\eta_j=b(\wh\tau^2-\wh s_j^2)\ge0$,
and the dual feasibility condition requires $\wh s_j\le\wh\tau$.
 Thus, the KKT conditions hold if and only if
\begin{align*}
\wh\rho_j=\frac{\max(0,\wh s_j/\wh\tau-1)}{b},\quad j=1,\ldots,N,
~~\mbox{and}~~
\frac1N\sum_{j=1}^N\max(0,\wh s_j/\wh\tau-1)=b,
\end{align*}
which are \eqref{eq:empirical-waterfill} and \eqref{eq:empirical-tau}. The left-hand side of \eqref{eq:empirical-tau} is continuous and strictly decreasing in $\wh\tau\in(0,\max_j\wh s_j)$ with range $(0,\infty)$, and it is zero for $\wh\tau\ge\max_j\wh s_j$. Since $b>0$, \eqref{eq:empirical-tau} has a unique solution $\wh\tau>0$, so that \eqref{eq:empirical-waterfill} is the unique minimizer of \eqref{eq:empirical-objective}. This completes the proof.
\end{proof}

\subsection{Population-level water-filling rule}\label{app:proof-design}
The following proposition gives the solution $\rho^*$ to \eqref{eq:objective}, the population counterpart of \Cref{thm:empirical-design}.
\begin{Pro}\label{prop:design}
Suppose that $b\in(0,\infty)$ and $0<\E_\mP\{s(\X)^2\}<\infty$. Then the unique minimizer of \eqref{eq:objective}, up to
$\mP_\X$-null sets, is
\begin{align}\label{eq:waterfill}
\rho^*(\x)=\frac{\max\{0,s(\x)/\tau-1\}}{b},
\end{align}
where $\tau>0$ is the unique solution of
\begin{align}\label{eq:tau}
\E_\mP[\max\{0,s(\X)/\tau-1\}]=b,
\end{align}
and
\begin{align*}
  \calV(\rho^*)=\calV_\infty+\E_\mP[s(\X)\min\{s(\X),\tau\}],
\end{align*}
where
$\calV_\infty=\tr[\M\bH^{-1}\E_\mP\{\var_\mP(\nabla\ell_{\bb_0}\mid\X,\wt\Y)\}\bH^{-1}]$, as defined in \Cref{sec:comparison}.
\end{Pro}

\begin{proof}
We first show that $\tau$ is unique and well-defined.
Let $s=s(\X)$ and $\rho=\rho(\X)$ for simplicity. The function $t\mapsto\E_\mP\{\max(0,s-t)\}-bt$ is continuous and strictly decreasing on $[0,\infty)$, equals $\E_\mP(s)>0$ at $t=0$, and tends to $-\infty$ as $t\to\infty$. Hence \eqref{eq:tau}, which is equivalent to $\E_\mP\{\max(0,s-\tau)\}=b\tau$, has a unique solution $\tau>0$. Furthermore, $\rho^*$ is feasible since it is nonnegative and
\begin{align*}
\E_\mP\{\rho^*(\X)\}=\frac{\E_\mP[\max\{0,s(\X)-\tau\}]}{b\tau}=1.
\end{align*}

 By \Cref{thm:clt} and $s^2=\tr(\M\bH^{-1}\bOmega\bH^{-1})$, for every $\rho\ge0$,
\begin{align}\label{eq:V-formula}
\calV(\rho)=\calV_\infty+\E_\mP\left(\frac{s^2}{1+b\rho}\right).
\end{align}
For any feasible $\rho$, we have
\begin{align}
\calV(\rho)-\calV(\rho^*)
&=\E_\mP\left(\frac{s^2}{1+b\rho}-\frac{s^2}{1+b\rho^*}\right)\notag\\
&\ge-\E_\mP\left\{\frac{bs^2}{(1+b\rho^*)^2}(\rho-\rho^*)\right\}\notag\\
&\ge-b\tau^2\,\E_\mP(\rho-\rho^*)
=0,\notag
\end{align}
where the first inequality follows from the convexity of $t\mapsto s^2/(1+bt)$ on $[0,\infty)$, the second from $1+b\rho^*=s/\tau$ on $\{s>\tau\}$, and from $\rho^*=0$, $\rho\ge0$ and $s^2\le\tau^2$ on $\{s\le\tau\}$, and the last equality from $\E_\mP(\rho)=\E_\mP(\rho^*)=1$. And hence, $\rho^*$ is a minimizer of \eqref{eq:objective}.
Moreover, by \eqref{eq:V-formula} and \eqref{eq:waterfill},
\begin{align*}
\calV(\rho^*)-\calV_\infty
=\E_\mP\left(\frac{s^2}{1+b\rho^*}\right)
=\E_\mP\bigl[s\tau\ind(s>\tau)+s^2\ind(s\le\tau)\bigr]
=\E_\mP\{s\min(s,\tau)\}.
\end{align*}

Finally, we show the uniqueness of $\rho^*$. Let $\rho$ be any minimizer of \eqref{eq:objective},
so that $\calV(\rho)=\calV(\rho^*)$. The midpoint
$(\rho+\rho^*)/2$ is feasible because both $\rho$ and $\rho^*$
are nonnegative and have mean one. By convexity of
$t\mapsto 1/(1+bt)$,
\begin{align*}
\frac{s^2}{1+b(\rho+\rho^*)/2}
\le
\frac12\left(
\frac{s^2}{1+b\rho}
+\frac{s^2}{1+b\rho^*}
\right),
\end{align*}
with strict inequality on $\{s>0,\ \rho\ne\rho^*\}$ by strict
convexity. If this set had positive $\mP_\X$-measure, taking
expectations and using \eqref{eq:V-formula} would give
\begin{align*}
\calV\left(\frac{\rho+\rho^*}{2}\right)
<
\frac{\calV(\rho)+\calV(\rho^*)}{2}
=\calV(\rho^*),
\end{align*}
contradicting optimality. Hence $\rho=\rho^*$ almost surely
on $\{s>0\}$.
By \eqref{eq:waterfill}, $\rho^*=0$ on $\{s=0\}$. Therefore,
\begin{align*}
\E_\mP\{\rho\ind(s=0)\}
=\E_\mP(\rho)-\E_\mP\{\rho\ind(s>0)\}
=\E_\mP(\rho)-\E_\mP(\rho^*)
=0,
\end{align*}
where the second equality uses $\rho=\rho^*$ on $\{s>0\}$.
Since $\rho\ge0$, it follows that $\rho=\rho^*=0$ almost surely
on $\{s=0\}$. Thus, $\rho=\rho^*$ almost surely.
This completes the proof.

\end{proof}

\subsection{Proof of \texorpdfstring{\Cref{thm:design-consistency}}{Theorem \ref{thm:design-consistency}}}\label{app:proof-design-consistency}
\begin{proof}
Let $s=s(\X)$, and let $\calL=\{(\x_i,y_i,\wt\y_i)\}_{i=1}^n$ denote the labeled sample. We first show that
\begin{align}\label{eq:app_poolmse}
\frac1N\sum_{j=1}^N(\wh s_j-s_j)^2=o_p(1).
\end{align}
Since $\wh s$ is based on $\calL$, which is independent of the pool covariates $\x_1,\ldots,\x_N$ i.i.d.\ from $\mP_\X$, we have
\begin{align*}
\E\bigg\{\frac1N\sum_{j=1}^N(\wh s_j-s_j)^2\mid\calL\bigg\}
=\|\wh s-s\|_{L^2(\mP_\X)}^2
=o_p(1),
\end{align*}
and \eqref{eq:app_poolmse} follows from \Cref{lem:cond}(i).

We next show that $\wh\tau\convp\tau$.
For $t\ge0$, let
\begin{align*}
  \zeta_N(t)=\frac1N\sum_{j=1}^N\max(0,\wh s_j-t)-bt.
\end{align*}
Observe that, for all $t_2\ge t_1$, we have
\begin{align*}
\zeta_N(t_1)-\zeta_N(t_2)
&=\frac1N\sum_{j=1}^N
  \bigl\{\max(0,\wh s_j-t_1)-\max(0,\wh s_j-t_2)\bigr\}
  +b(t_2-t_1)\\
&\ge b(t_2-t_1).
\end{align*}
As a result, we have
\begin{align}
b|\wh\tau-\tau|
&\le|\zeta_N(\wh\tau)-\zeta_N(\tau)|
=|\zeta_N(\tau)|\notag
\end{align}
where the equality comes from $\zeta_N(\wh\tau)=0$ by \eqref{eq:empirical-tau}. From \eqref{eq:tau},
$\E_\mP[\max\{0,s-\tau\}]=\tau b$, we have
\begin{align*}
|\zeta_N(\tau)|
&=\left|
  \frac1N\sum_{j=1}^N\max\{0,\wh s_j-\tau\}
  -\E_\mP[\max\{0,s-\tau\}]
  \right|\\
&\le \frac1N\sum_{j=1}^N|\wh s_j-s_j|
  +\left|
    \frac1N\sum_{j=1}^N\max\{0,s_j-\tau\}
    -\E_\mP[\max\{0,s-\tau\}]
   \right|\\
&\le \left\{\frac1N\sum_{j=1}^N(\wh s_j-s_j)^2\right\}^{1/2}
  +o_p(1)
=o_p(1),
\end{align*}
where the first inequality uses
$|\max\{0,u\}-\max\{0,v\}|\le |u-v|$, the second follows
from Cauchy--Schwarz and the law of large numbers, and the
last equality follows from \eqref{eq:app_poolmse}.
The law of large numbers applies because
$0\le\max\{0,s-\tau\}\le s$ and
$\E_\mP\{s^2\}<\infty$. Therefore,
\begin{align*}
|\wh\tau-\tau|
\le b^{-1}|\zeta_N(\tau)|
=o_p(1),
\end{align*}
which proves $\wh\tau\convp\tau$.

We then show that $\|\wh\rho-\rho^*\|_{L^2(\mP_\X)}\convp0$. By the definition of $\wh\rho$ \eqref{eq:empirical-waterfill} and $\rho^*$ \eqref{eq:waterfill}, we have
\begin{align*}
\|\wh\rho-\rho^*\|_{L^2(\mP_\X)}
&\le\frac1{b}\left\|\frac{\wh s}{\wh\tau}-\frac{s}{\tau}\right\|_{L^2(\mP_\X)}\notag\\
&\le\frac{\|\wh s-s\|_{L^2(\mP_\X)}}{b\,\wh\tau}
+\frac{|\wh\tau-\tau|}{b\,\wh\tau\,\tau}\,\|s\|_{L^2(\mP_\X)}
=o_p(1),
\end{align*}
where the equality follows from $\|\wh s-s\|_{L^2(\mP_\X)}\convp0$, $\wh\tau\convp\tau$, and $\tau>0$ by \Cref{prop:design}.

Finally, we show the convergence of $\calV(\wh\rho)\convp\calV(\rho^*)$. By \eqref{eq:V-formula}, for every $A>0$,
\begin{align*}
|\calV(\wh\rho)-\calV(\rho^*)|
&\le \E_\mP\left[
s^2\left|
\frac{1}{1+b\wh\rho(\X)}
-\frac{1}{1+b\rho^*(\X)}
\right|\right]\\
&\le bA\,\E_\mP\{|\wh\rho(\X)-\rho^*(\X)|\}
+\E_\mP\bigl[s^2\ind\{s^2>A\}\bigr]\\
&\le bA\,\|\wh\rho-\rho^*\|_{L^2(\mP_\X)}
+\E_\mP\bigl[s^2\ind\{s^2>A\}\bigr],
\end{align*}
where the expectations are taken over $\X$ with $\wh\rho$ is
fixed. The second inequality uses the $b$-Lipschitz
property of $t\mapsto(1+bt)^{-1}$ on $\{s^2\le A\}$
and the fact that its values lie in $(0,1]$ on $\{s^2>A\}$.
The last inequality follows from Cauchy--Schwarz.
For each $A$, the first term is $o_p(1)$ by $\|\wh\rho-\rho^*\|_{L^2(\mP_\X)}=o_p(1)$, and the second term tends to zero as $A\to\infty$ by $\E_\mP\{s^2\}<\infty$. Hence $\calV(\wh\rho)\convp\calV(\rho^*)$. This completes the proof.
\end{proof}

\subsection{Proof of \texorpdfstring{\Cref{rem:comp-uniform}}{Remark \ref{rem:comp-uniform}}}\label{app:proof-uniform-general}

\begin{proof}
For notational simplicity, let $s=s(\X)$ and $\rho^*=\rho^*(\X)$. By \eqref{eq:V-formula} with $\rho\equiv1$ and \Cref{prop:design}, we have
\begin{align}\label{eq:app_uniformgap}
  \calV(1)-\calV(\rho^*)
  =\frac{\E_\mP(s^2)}{1+b}-\E_\mP\{s\min(s,\tau)\}.
\end{align}

We next show that \eqref{eq:app_uniformgap} is nonnegative, and that it equals zero if and only if $s$ is almost surely constant. The strategy $\rho\equiv1$ is feasible for \eqref{eq:objective}, and $\rho^*$ is the unique minimizer of \eqref{eq:objective} by \Cref{prop:design}. By \eqref{eq:V-formula}, we then have
\begin{align*}
  \calV(1)-\calV(\rho^*)\ge0,
\end{align*}
with equality if and only if $\rho^*=1$ almost surely, that is, $s$ is almost surely constant with value $(1+b)\tau$  by \eqref{eq:waterfill}.

Finally, suppose that every pool unit is queried with positive probability, that is, $\rho^*>0$ almost surely. By \eqref{eq:waterfill}, we then have $s>\tau$ almost surely, so that \eqref{eq:tau} reduces to $\E_\mP(s)-\tau=b\tau$. Hence \eqref{eq:app_uniformgap} gives
\begin{align*}
  \calV(1)-\calV(\rho^*)
  =\frac{\E_\mP(s^2)}{1+b}-\tau\,\E_\mP(s)
  =\frac{\E_\mP(s^2)}{1+b}-\frac{\{\E_\mP(s)\}^2}{1+b}
  =\frac{\var_\mP(s)}{1+b},
\end{align*}
where the first equality follows from $\min(s,\tau)=\tau$ almost surely, and the second follows from ${\E_\mP(s)=(1+b)\tau}$. This completes the proof.
\end{proof}

\subsection{Proof of \texorpdfstring{\Cref{thm:crossfit}}{Theorem \ref{thm:crossfit}}}\label{app:proof-validity}

\begin{proof}
The conditions of \Cref{thm:crossfit} imply the conditions of \Cref{lem:cf-limits} with $(\bar\bmu,\bar{\wt\bmu},\bar s)=(\bmu,\wt\bmu,s)$.
With this choice, $\bar\tau=\tau$ and $\bar\rho=\rho^*$ by \Cref{prop:design}, and $(\bar\bphi,\bar\bpsi)=(\bphi^*,\bpsi^*)$ is the optimal pair of \Cref{thm:clt} under strategy $\rho^*$, so that conditions (i)--(iii) of \Cref{lem:cf-limits} are \Cref{as:crossfit}(i)--(iii).
Moreover, $\bar\B_\D$ and $\bar\bSigma_\D$ are then $\B_\D$ and $\bSigma_\D$ of \Cref{tab:notclt} evaluated at $(\rho^*;\bphi^*,\bpsi^*)$.
Hence \Cref{lem:cf-limits} gives
\begin{align}\label{eq:pf-cf-joint}
  \sqrt n
  \begin{pmatrix}\nabla L_n(\bb_0)\\\D\end{pmatrix}
  \convd N\left\{\0,
  \begin{pmatrix}\bSigma&\B_\D\\
                 \B_\D\trans&\bSigma_\D\end{pmatrix}\right\},
\end{align}
and
\begin{align}\label{eq:pf-cf-cov}
  \wh\bH\convp\bH,
  \quad
  \wh\bSigma\convp\bSigma,
  \quad
  \wh\B_\D\convp\B_\D,
  \quad
  \wh\bSigma_\D\convp\bSigma_\D,
\end{align}
where, here and in the rest of the proof, $\B_\D$ and $\bSigma_\D$ are evaluated at $(\rho^*;\bphi^*,\bpsi^*)$.

We first show that $\sqrt n(\wh\bb_\opt-\bb_0)\convd N\{\0,\V_\opt(\rho^*)\}$. Let $\bLambda=\B_\D\bSigma_\D^{-1}$, where $\bSigma_\D\succ0$ by \Cref{as:crossfit}(iv). By \eqref{eq:pf-cf-cov} and the continuous mapping theorem, we have
\begin{align*}
  \wh\bLambda=\wh\B_\D\wh\bSigma_\D^{-1}\convp\B_\D\bSigma_\D^{-1}=\bLambda.
\end{align*}
The estimator $\wh\bb_\opt$ solves \eqref{eq:estimator} as $\wh\bb$ does, and the only difference is that $\D$ and $\wh\bLambda$ are computed by cross-fitting. The proof of \Cref{thm:clt}(i) uses $\D$ and $\wh\bLambda$ only through $\sqrt n\,\D=O_p(1)$ and $\wh\bLambda\convp\bLambda$, which hold here by \eqref{eq:pf-cf-joint} and the limit above. Hence, by the same argument, $\wh\bb_\opt$ is consistent and \eqref{eq:app_cltexpansion} holds for $\wh\bb_\opt$. We have
\begin{align*}
  \sqrt n(\wh\bb_\opt-\bb_0)
  &=-\bH^{-1}\sqrt n\{\nabla L_n(\bb_0)-\wh\bLambda\D\}+o_p(1)
  =-\bH^{-1}(\I_p,-\bLambda)\,\sqrt n
  \begin{pmatrix}\nabla L_n(\bb_0)\\\D\end{pmatrix}+o_p(1)\\
  &\convd N\{\0,\bH^{-1}(\bSigma-\B_\D\bSigma_\D^{-1}\B_\D\trans)\bH^{-1}\}
  =N\{\0,\V(\rho^*;\bphi^*,\bpsi^*)\}
  =N\{\0,\V_\opt(\rho^*)\},
\end{align*}
where the first equality is \eqref{eq:app_cltexpansion} for $\wh\bb_\opt$ with the same argument, the second equality follows from $(\wh\bLambda-\bLambda)\sqrt n\,\D=o_p(1)$, the convergence follows from \eqref{eq:pf-cf-joint} and $\bLambda=\B_\D\bSigma_\D^{-1}$, the third equality is the definition of $\V(\rho;\bphi,\bpsi)$ in \Cref{thm:clt}(i), and the last equality follows from \Cref{thm:clt}(iii) with $\rho=\rho^*$. This proves the first limit in \Cref{thm:crossfit}.

We next show that $\wh\V\convp\V_\opt(\rho^*)$. We have
\begin{align*}
  \wh\V
  =\wh\bH^{-1}(\wh\bSigma-\wh\B_\D\wh\bSigma_\D^{-1}\wh\B_\D\trans)\wh\bH^{-1}
  \convp\bH^{-1}(\bSigma-\B_\D\bSigma_\D^{-1}\B_\D\trans)\bH^{-1}
  =\V_\opt(\rho^*),
\end{align*}
where the convergence follows from \eqref{eq:pf-cf-cov}, $\wh\bLambda\convp\bLambda$ and the continuous mapping theorem, and the last equality follows from \Cref{thm:clt}(i) and (iii) with $\rho=\rho^*$. This completes the proof.
\end{proof}

\subsection{Proof of \texorpdfstring{\Cref{prop:cf-robust}}{Proposition \ref{prop:cf-robust}}}\label{app:proof-robust}

\begin{proof}
The proof differs from that of \Cref{thm:crossfit} only in the use of \Cref{lem:cf-limits}. The conditions of \Cref{prop:cf-robust} imply the conditions of \Cref{lem:cf-limits} for general $(\bar\bmu,\bar{\wt\bmu},\bar s)$, so that \eqref{eq:pf-cf-joint} and \eqref{eq:pf-cf-cov} hold with $(\B_\D,\bSigma_\D)$ replaced by $(\bar\B_\D,\bar\bSigma_\D)$, where $\bar\bSigma_\D\succ0$ by \Cref{as:crossfit}(iv) with $(\rho^*;\bphi^*,\bpsi^*)$ replaced by $(\bar\rho;\bar\bphi,\bar\bpsi)$. The rest of the argument follows the proof of \Cref{thm:crossfit}, and gives
\begin{align*}
  \sqrt n(\wh\bb_\opt-\bb_0)\convd N(\0,\bar\V),
  \quad\mbox{and}\quad
  \wh\V\convp\bar\V,
\end{align*}
where $\bar\V=\bH^{-1}(\bSigma-\bar\B_\D\bar\bSigma_\D^{-1}\bar\B_\D\trans)\bH^{-1}=\V(\bar\rho;\bar\bphi,\bar\bpsi)$. Finally,
\begin{align*}
  \V_\nv-\bar\V
  =\bH^{-1}\bar\B_\D\bar\bSigma_\D^{-1}\bar\B_\D\trans\bH^{-1}
  \succeq\0,
\end{align*}
where the equality follows from $\V_\nv=\bH^{-1}\bSigma\bH^{-1}$, and the inequality follows from $\bar\bSigma_\D\succ0$. This completes the proof.
\end{proof}

\subsection{Proof of \texorpdfstring{\Cref{prop:tradeoff}}{Proposition \ref{prop:tradeoff}}}\label{app:proof-tradeoff}

\begin{proof}
For notational simplicity, let $s=s(\X)$ and $\rho^*=\rho^*(\X)$, and let $\tau'$ and $\rho'=\rho'(\X)$ denote the threshold and the optimal strategy at another budget $b'>0$. We need to show that
\begin{align}\label{eq:app_recoveredfraction}
  \RF(b)=1-\frac{\E_\mP\{s\min(s,\tau)\}}{\E_\mP(s^2)},
  \quad\mbox{and}\quad
  \frac{\rd}{\rd b}\RF(b)=\frac{\tau^2}{\E_\mP(s^2)}.
\end{align}

We first show the first identity in \eqref{eq:app_recoveredfraction}. By the law of total variance and $s^2=\tr(\M\bH^{-1}\bOmega\bH^{-1})$, we have
\begin{align}\label{eq:app_totalgain}
  \calV_0-\calV_\infty
  =\tr[\M\bH^{-1}\E_\mP\{\bOmega(\X)\}\bH^{-1}]
  =\E_\mP(s^2).
\end{align}
By the definition of $\RF(b)$, we then have
\begin{align*}
  \RF(b)
  =\frac{(\calV_0-\calV_\infty)-(\calV_b-\calV_\infty)}{\calV_0-\calV_\infty}
  =1-\frac{\E_\mP\{s\min(s,\tau)\}}{\E_\mP(s^2)},
\end{align*}
where the second equality follows from \eqref{eq:app_totalgain} and $\calV_b=\calV_\infty+\E_\mP\{s\min(s,\tau)\}$ by \Cref{prop:design}.

We next show the second identity in \eqref{eq:app_recoveredfraction}. By \eqref{eq:V-formula}, we have
\begin{align}\label{eq:app_supportline}
  \calV_{b'}-\calV_b
  &=\E_\mP\left(\frac{s^2}{1+b'\rho'}-\frac{s^2}{1+b\rho^*}\right)\notag\\
  &\ge-\E_\mP\left\{\frac{s^2(b'\rho'-b\rho^*)}{(1+b\rho^*)^2}\right\}\notag\\
  &\ge-\tau^2\,\E_\mP(b'\rho'-b\rho^*)
  =-\tau^2(b'-b),
\end{align}
where the first inequality follows from the convexity of $t\mapsto s^2/(1+t)$ on $[0,\infty)$. To see the second inequality, note that on $\{s>\tau\}$, we have $1+b\rho^*=s/\tau$, so that
\begin{align*}
  \frac{s^2(b'\rho'-b\rho^*)}{(1+b\rho^*)^2}
  = \tau^2(b'\rho'-b\rho^*).
\end{align*}
On $\{s\le\tau\}$, we have $\rho^*=0$ and $s^2\le\tau^2$, which, together with the nonnegativity of $b'\rho'$, yields
\begin{align*}
  \frac{s^2(b'\rho'-b\rho^*)}{(1+b\rho^*)^2}
  = s^2b'\rho'
  \le \tau^2(b'\rho'-b\rho^*).
\end{align*}
The final equality follows from $\E_\mP(\rho')=\E_\mP(\rho^*)=1$.

Interchanging the roles of $b$ and $b'$ in \eqref{eq:app_supportline} gives
\begin{align*}
  \calV_b-\calV_{b'}\ge-{\tau'}^2(b-b').
\end{align*}
Hence, for $b'\ne b$,
\begin{align}\label{eq:app_quotient}
  -\max(\tau^2,{\tau'}^2)
  \le\frac{\calV_{b'}-\calV_b}{b'-b}
  \le-\min(\tau^2,{\tau'}^2).
\end{align}
Moreover, by \eqref{eq:tau}, we have $b=\E_\mP\{\max(0,s/\tau-1)\}$. The right-hand side is continuous and strictly decreasing in $\tau$ on $(0,s_{\max})$, with range $(0,\infty)$, where $s_{\max}$ denotes the essential supremum of $s$. Hence $\tau$ is continuous and strictly decreasing in $b$,
so that $\tau'\to\tau$ as $b'\to b$. Letting $b'\to b$ in \eqref{eq:app_quotient} and using \eqref{eq:app_totalgain} then give
\begin{align*}
  \frac{\rd\calV_b}{\rd b}=-\tau^2,
  \quad\text{and thus}\quad
  \frac{\rd\,\RF(b)}{\rd b}
  =-\frac{1}{\E_\mP(s^2)}\frac{\rd\calV_b}{\rd b}
  =\frac{\tau^2}{\E_\mP(s^2)}.
\end{align*}
This proves \eqref{eq:app_recoveredfraction}.

Next, the strictly increasing and concave of $\RF(b)$ follows from $\tau$ is strictly decreasing in $b$ and it's derivative is $\tau^2/\E_\mP(s^2)>0$.

We now show the two limits. As $b\to0$, we have $\tau\uparrow s_{\max}$, so that $\min(s,\tau)\uparrow s$ almost surely and $\E_\mP\{s\min(s,\tau)\}\to\E_\mP(s^2)$ by the monotone convergence theorem. Hence $\RF(b)\to0$ by \eqref{eq:app_recoveredfraction}. As $b\to\infty$, we have $\tau\to0$, so that $\E_\mP\{s\min(s,\tau)\}\le\tau\,\E_\mP(s)\to0$. Hence $\RF(b)\to1$ by \eqref{eq:app_recoveredfraction}.

Finally, suppose that every pool unit is queried with positive probability, that is, $\rho^*>0$ almost surely. By \eqref{eq:app_recoveredfraction}, we have
\begin{align*}
  \RF(b)
  =1-\frac{\tau\E_\mP(s)}{\E_\mP(s^2)}
  =1-\frac{\{\E_\mP(s)\}^2}{(1+b)\E_\mP(s^2)}
  =1-\frac{1}{(1+b)(1+\cv^2)},
\end{align*}
where the first equality is because $s>\tau$ almost surely by \eqref{eq:waterfill}, and the second is because \eqref{eq:tau} then reduces to $\E_\mP(s)-\tau=b\tau$. This completes the proof.
\end{proof}

\section{Auxiliary lemmas}\label{app:lemmas}
\begin{Lem}\label{lem:blocks}
Suppose that \Cref{as:main}(i)--(iv) hold. Then, we have: (i) $m/n\convp b$; and (ii) both conditionally on $m$ and unconditionally,
\begin{align*}
\sqrt n
\begin{pmatrix}\nabla L_n(\bb_0)\\ \D\end{pmatrix}
\convd N\left\{\0,
\begin{pmatrix}\bSigma&\B_\D\\ \B_\D\trans&\bSigma_\D\end{pmatrix}\right\}.
\end{align*}
\end{Lem}
\begin{proof}
\textbf{Part (i).} Since $r_j$ are independent with $\E(r_j)=\E_\mP\{\lambda(\X)\}=bn/N$, $m$ follows a binomial distribution with
\begin{align*}
\E\left(\frac mn\right)=b,
\quad
\var\left(\frac mn\right)=\frac{b}{n}\left(1-\frac{bn}{N}\right)\to0,
\quad
\pr(m=0)=\left(1-\frac{bn}{N}\right)^N\le\exp(-bn),
\end{align*}
so that $m/n\convp b$ by Chebyshev's inequality.

\medskip\noindent\textbf{Part (ii).} By \eqref{eq:Dphi} and \eqref{eq:Dpsi}, we have
\begin{align}\label{eq:app_blocksexpand}
\begin{aligned}
\sqrt n\,\D_\phi
&=\frac1{\sqrt n}\sum_{i=1}^n\{\bphi(\x_i)-\E_\mP(\bphi)\}
-\sqrt n\left\{\frac1N\sum_{j=1}^{N}\bphi(\x_j)-\E_\mP(\bphi)\right\},\\
\sqrt n\,\D_\psi
&=\frac1{\sqrt n}\sum_{i=1}^n\{\rho(\x_i)\bpsi(\x_i,\wt\y_i)-\E_\mP(\rho\bpsi)\}
-\sqrt{\frac nm}\frac1{\sqrt m}\sum_{j\in\calS}\{\bpsi(\x_j,\wt\y_j)-\E_\mQ(\bpsi)\},
\end{aligned}
\end{align}
where the second identity uses $\E_\mQ(\bpsi)=\E_\mP(\rho\bpsi)$ by $\rd\mQ/\rd\mP=\rho$.

Next, we separate the terms into the average of the labeled sample and the average of the pool since the two datasets are independent.
For the average of the labeled sample, since \Cref{as:main}(ii) shows $\E_\mP\|\bphi\|^2$, $\E_\mP\|\nabla\ell_{\bb_0}\|^2$ and $\E_\mP\|\rho\bpsi\|^2$ are bounded, the multivariate central limit theorem gives
\begin{align}\label{eq:app_blockslabeled}
\frac1{\sqrt n}\sum_{i=1}^n
\begin{pmatrix}\nabla\ell_{\bb_0}(\x_i,y_i)\\ \bphi(\x_i)-\E_\mP(\bphi)\\ \rho(\x_i)\bpsi(\x_i,\wt\y_i)-\E_\mP(\rho\bpsi)\end{pmatrix}
\convd N\left\{\0,
\begin{pmatrix}\bSigma&\B_\phi&\B_\psi\\ \B_\phi\trans&\bSigma_\phi&\bSigma_{\phi\psi}\\ \B_\psi\trans&\bSigma_{\phi\psi}\trans&\var_\mP(\rho\bpsi)\end{pmatrix}\right\},
\end{align}
where $\B_\phi=\cov_\mP(\nabla\ell_{\bb_0},\bphi)$, $\B_\psi=\cov_\mP(\nabla\ell_{\bb_0},\rho\bpsi)$, $\bSigma_\phi=\var_\mP(\bphi)$, $\bSigma_{\phi\psi}=\cov_\mP(\bphi,\rho\bpsi)$, and $\E_\mP(\nabla\ell_{\bb_0})=\0$ by \Cref{as:main}(iii) that the score is zero at the minimizer $\bb_0$.

For the average of the pool, the covariates $\x_j$, $j=1,\ldots,N$, are i.i.d.\ from $\mP_\X$, so that
\begin{align}\label{eq:app_blockspoolphi}
\E\left\|\sqrt n\left\{\frac1N\sum_{j=1}^{N}\bphi(\x_j)-\E_\mP(\bphi)\right\}\right\|^2
=\frac nN\,\E_\mP\|\bphi-\E_\mP(\bphi)\|^2\to0,
\end{align}
where the convergence follows from $n/N\to0$ and $\E_\mP\|\bphi\|^2<\infty$ by \Cref{as:main}(i)--(ii). Conditional on $m$, the pairs $(\x_j,\wt\y_j)$, $j\in\calS$, are i.i.d.\ from $\mQ$ with $\E_\mQ\|\bpsi\|^2=\E_\mP(\rho\|\bpsi\|^2)<\infty$ by \Cref{as:main}(ii), and $m/n\convp b$ by (i). Then, the multivariate central limit theorem gives, conditional on $m$,
\begin{align}\label{eq:app_blockspool}
\sqrt n\,\frac{1}{m}\sum_{j\in \calS}\{\bpsi(\x_j,\wt\y_j)-\E_\mQ(\bpsi)\}
\convd N\left\{\0,b^{-1}\var_\mQ(\bpsi)\right\}.
\end{align}

From \eqref{eq:app_blocksexpand},
\begin{align*}
\sqrt n
\begin{pmatrix}\nabla L_n(\bb_0)\\ \D\end{pmatrix}=
\frac1{\sqrt n} \sum_{i=1}^n
\begin{pmatrix}\nabla\ell_{\bb_0}(\x_i,y_i)\\ \bphi(\x_i)-\E_\mP(\bphi)\\ \rho(\x_i)\bpsi(\x_i,\wt\y_i)-\E_\mP(\rho\bpsi)\end{pmatrix}- \sqrt n
\begin{pmatrix}\0\\ \frac{1}{N}\sum_{j=1}^{N}\{\bphi(\x_j)-\E_\mP(\bphi)\}\\ \frac{1}{m}\sum_{j\in \calS}\{\bpsi(\x_j,\wt\y_j)-\E_\mQ(\bpsi)\}\end{pmatrix}.
\end{align*}
By \eqref{eq:app_blockspoolphi}, the second block of the last term converges to zero in probability, and hence also in conditional probability given $m$. Since the labeled sample is independent of the pool and of $m$, combining \eqref{eq:app_blockslabeled} and \eqref{eq:app_blockspool} yields the conditional limit in (ii), with $\bSigma_\psi=\var_\mP(\rho\bpsi)+b^{-1}\var_\mQ(\bpsi)$ denoting the lower right block of $\bSigma_\D$. Since this limit does not depend on $m$, the same limit holds unconditionally. This completes the proof.
\end{proof}

The next lemma concerns the estimator $\wh\bLambda=\wh\B_\D\wh\bSigma_\D^{-1}$ in \Cref{sec:estimation}.
Let $\h=(\nabla\ell_{\bb_0}\trans,\bphi\trans,\rho\bpsi\trans)\trans$ and $\check\h=(\nabla\ell_{\wh\bb_\nv}\trans,\bphi\trans,\rho\bpsi\trans)\trans$, and let $\h_i$, $\check\h_i$ and $\bpsi_j$ denote their values at $(\x_i,y_i,\wt\y_i)$, $i=1,\ldots,n$, and at $(\x_j,\wt\y_j)$, $j\in\calS$. The estimators are
\begin{align*}
\wh\bSigma_\h
&=\begin{pmatrix}
\wh\bSigma&\wh\B_\phi&\wh\B_\psi\\
\wh\B_\phi\trans&\wh\bSigma_\phi&\wh\bSigma_{\phi\psi}\\
\wh\B_\psi\trans&\wh\bSigma_{\phi\psi}\trans&\wh\C
\end{pmatrix}
=\frac1n\sum_{i=1}^n\check\h_i\check\h_i\trans
-\Big(\frac1n\sum_{i=1}^n\check\h_i\Big)\Big(\frac1n\sum_{i=1}^n\check\h_i\Big)\trans,\\
\wh{\wt\C}
&=\frac1m\sum_{j\in\calS}\bpsi_j\bpsi_j\trans
-\Big(\frac1m\sum_{j\in\calS}\bpsi_j\Big)\Big(\frac1m\sum_{j\in\calS}\bpsi_j\Big)\trans,
\end{align*}
$\wh\bSigma_\psi=\wh\C+(n/m)\wh{\wt\C}$, $\wh\B_\D=(\wh\B_\phi,\wh\B_\psi)$, and $\wh\bSigma_\D$ is the matrix with blocks $\wh\bSigma_\phi$, $\wh\bSigma_{\phi\psi}$ and $\wh\bSigma_\psi$.

\begin{Lem}\label{lem:plugin}
Suppose that \Cref{as:main} holds. Then
$\wh\B_\D\convp\B_\D$, $\wh\bSigma_\D\convp\bSigma_\D$, and
$\wh\bLambda\convp\bLambda$, where
$\bLambda=\B_\D\bSigma_\D^{-1}$.
\end{Lem}

\begin{proof}
By the same consistency argument as in the proof of \Cref{thm:clt} with
$\wh\bLambda\D=\0$, we have $\wh\bb_\nv\convp\bb_0$.
The mean value theorem and \Cref{as:main}(iv) give, with
probability tending to one,
\begin{align*}
\Delta_n:=P_n\|\check\h-\h\|^2
=P_n\|\nabla\ell_{\wh\bb_\nv}-\nabla\ell_{\bb_0}\|^2
\le \|\wh\bb_\nv-\bb_0\|^2P_nC^2=o_p(1),
\end{align*}
where the last step uses $P_nC^2\convp\E_\mP(C^2)<\infty$.
By Cauchy--Schwarz,
\begin{align*}
\|P_n\check\h-P_n\h\|
&\le \Delta_n^{1/2},\\
\|P_n(\check\h\check\h\trans)-P_n(\h\h\trans)\|
&\le 2\Delta_n^{1/2}(P_n\|\h\|^2)^{1/2}+\Delta_n.
\end{align*}
Since $\E_\mP\|\h\|^2<\infty$ by \Cref{as:main}(ii), the law
of large numbers and these bounds yield
\begin{align}\label{eq:app_pluginlabeled}
\wh\bSigma_\h
=P_n(\check\h\check\h\trans)-(P_n\check\h)(P_n\check\h)\trans
\convp\var_\mP(\h).
\end{align}

Conditional on $m$, the selected pool observations are i.i.d.\
from $\mQ$. By \Cref{as:main}(ii),
$\E_\mQ\|\bpsi\|^2=\E_\mP(\rho\|\bpsi\|^2)<\infty$.
Since $m/n\convp b>0$ by \Cref{lem:blocks}(i), we have
$m\to\infty$ in probability. The law of large numbers for
the sample covariance therefore gives
\begin{align}\label{eq:app_pluginpool}
\wh{\wt\C}\convp\var_\mQ(\bpsi).
\end{align}

Combining the lower right block of \eqref{eq:app_pluginlabeled}
with \eqref{eq:app_pluginpool} gives
\begin{align*}
\wh\bSigma_\psi
=\wh\C+\frac{n}{m}\wh{\wt\C}
\convp\var_\mP(\rho\bpsi)+b^{-1}\var_\mQ(\bpsi)
=\bSigma_\psi.
\end{align*}
The remaining blocks of \eqref{eq:app_pluginlabeled} yield
$\wh\B_\D\convp\B_\D$ and, together with the convergence of
$\wh\bSigma_\psi$, $\wh\bSigma_\D\convp\bSigma_\D$.
Since $\bSigma_\D$ is positive definite by \Cref{as:main}(v),
the continuous mapping theorem gives
\begin{align*}
\wh\bLambda=\wh\B_\D\wh\bSigma_\D^{-1}
\convp\B_\D\bSigma_\D^{-1}=\bLambda.
\end{align*}
This completes the proof.
\end{proof}

The following lemma collects standard facts about sums of conditionally independent terms. Part (iv) is the form that we use most often. We apply it to the labeled fold, with $P_L=P_{\calI_k}$ and $\calF=\calF_k$, and to the pool, with $P_L=P_{\calJ_k}$ or $P_L=P_N$ and $\calF=\calT_k$.
\begin{Lem}\label{lem:cond}
Here $\|\cdot\|$ denotes the Euclidean norm for vectors and the Frobenius norm for matrices.  In parts (ii)--(iv), $\calF$ is a $\sigma$-field. In parts (ii) and (iii), $\U_1,\ldots,\U_L$ are random vectors or matrices that are conditionally independent given $\calF$.
\begin{enumerate}
  \item[(i)] Let $R_n\ge0$ be random variables and $\calF_n$ be $\sigma$-fields. If $\E(R_n\mid\calF_n)=O_p(1)$, then $R_n=O_p(1)$. If $\E(R_n\mid\calF_n)=o_p(1)$, then $R_n=o_p(1)$.
  \item[(ii)] If $\E(\|\U_l\|^2\mid\calF)<\infty$ for all $l$, then
  \begin{align*}
    \E\Big\{\Big\|\sum_{l=1}^L\{\U_l-\E(\U_l\mid\calF)\}\Big\|^2\,\Big|\,\calF\Big\}
    \le\sum_{l=1}^L\E(\|\U_l\|^2\mid\calF).
  \end{align*}
  \item[(iii)] Let $\eta\in(0,1]$ and let $a_n\to\infty$ be constants. If
  \begin{align*}
    \sum_{l=1}^L\E(\|\U_l\|^{1+\eta}\mid\calF)=O_p(a_n),
  \end{align*}
  then
  \begin{align*}
    \frac1{a_n}\sum_{l=1}^L\{\U_l-\E(\U_l\mid\calF)\}=o_p(1).
  \end{align*}
  \item[(iv)] Let $f$ be an $\calF$-measurable function with $\|f\|_2<\infty$. Let $P_L$ denote the average over $L$ observations that, given $\calF$, are i.i.d.\ from $P$, or from $P_\X$ if $f$ is a function of $\x$ only. Then
  \begin{align*}
    \E\big\{\|(P_L-P)f\|^2\mid\calF\big\}\le\frac{\|f\|_2^2}{L},
    \quad\text{and hence}\quad
    (P_L-P)f=O_p\bigg(\frac{\|f\|_2}{\sqrt L}\bigg).
  \end{align*}
\end{enumerate}
\end{Lem}
\begin{proof}
\textbf{Part (i).} See Lemma~6.1 of \citet{ChernozhukovChetverikovDemirerDufloEtAl2018DML}.

\medskip\noindent\textbf{Part (ii).} We have
\begin{align*}
  \E\Big\{\Big\|\sum_{l=1}^L\{\U_l-\E(\U_l\mid\calF)\}\Big\|^2\,\Big|\,\calF\Big\}
  &=\sum_{l=1}^L\E\big\{\|\U_l-\E(\U_l\mid\calF)\|^2\mid\calF\big\}\\
  &=\sum_{l=1}^L\big\{\E(\|\U_l\|^2\mid\calF)-\|\E(\U_l\mid\calF)\|^2\big\}
  \le\sum_{l=1}^L\E(\|\U_l\|^2\mid\calF),
\end{align*}
where the first equality holds because $\U_1,\ldots,\U_L$ are conditionally independent given $\calF$.

\medskip\noindent\textbf{Part (iii).} We split $\U_l=\U_l'+\U_l'',$ where $\U_l'=\U_l \ind (\|\U_l\|\leq a_n)$.  Then $\|\U_l'\|^2\le a_n^{1-\eta}\|\U_l\|^{1+\eta}$ and $\|\U_l''\|\le a_n^{-\eta}\|\U_l\|^{1+\eta}$.
By part (ii),
\begin{align*}
  \E\Big\{\Big\|\frac1{a_n}\sum_l\{\U_l'-\E(\U_l'\mid\calF)\}\Big\|^2\,\Big|\,\calF\Big\}
  \le a_n^{-1-\eta}\sum_l\E(\|\U_l\|^{1+\eta}\mid\calF),
\end{align*}
and, by the triangle inequality,
\begin{align*}
  \E\Big\{\Big\|\frac1{a_n}\sum_l\{\U_l''-\E(\U_l''\mid\calF)\}\Big\|\,\Big|\,\calF\Big\}
  \le2a_n^{-1-\eta}\sum_l\E(\|\U_l\|^{1+\eta}\mid\calF).
\end{align*}
Since $\sum_l\E(\|\U_l\|^{1+\eta}\mid\calF)=O_p(a_n)$, both bounds are $O_p(a_n^{-\eta})=o_p(1)$. By part (i), the two sums are $o_p(1)$, and so is their total.

\medskip\noindent\textbf{Part (iv).} Let $\W_1,\ldots,\W_L$ denote the observations and $\U_l=f(\W_l)/L$. Then,
\begin{align*}
  \E\big\{\|(P_L-P)f\|^2\mid\calF\big\}
  =\E\Big\{\Big\|\sum_{l=1}^L\{\U_l-\E(\U_l\mid\calF)\}\Big\|^2\,\Big|\,\calF\Big\}
  \le\sum_{l=1}^L\E(\|\U_l\|^2\mid\calF)
  =\frac{\|f\|_2^2}{L},
\end{align*}
where the first equality uses $\E(\U_l\mid\calF)=Pf/L$, the inequality follows from part (ii), and the last equality uses $\E(\|\U_l\|^2\mid\calF)=\|f\|_2^2/L^2$. Then, part (i) with $R_n=L\,\|(P_L-P)f\|^2/\|f\|_2^2$ gives $(P_L-P)f=O_p(\|f\|_2/\sqrt L)$.
\end{proof}

The next lemma collects the properties used in the proof of \Cref{lem:cf-limits}, in the notation of \Cref{tab:notrobust}. Let $\wh\tau_k$ and $\tau_k^\dagger$ denote the unique solutions in $[0,\infty)$:
\begin{align*}
  P_{\calJ_k}\max(0,\wh s_k-\wh\tau_k)=b\wh\tau_k,
  \quad
  P\max(0,\wh s_k-\tau_k^\dagger)=b\tau_k^\dagger.
\end{align*}
Both solutions exist and are unique, by the argument in the proof of \Cref{prop:design}.

\begin{Lem}\label{lem:nuisance}
Suppose the conditions of \Cref{lem:cf-limits} hold. Then the following statements hold for every fold $k$.
\begin{enumerate}
  \item[(i)] \emph{(Water-filling thresholds)} We have
  \begin{align*}
    |\tau_k^\dagger-\bar\tau|\le b^{-1}\|\wh s_k-\bar s\|_2=o_p(1),
    \quad
    |\wh\tau_k-\tau_k^\dagger|=O_p(N^{-1/2}).
  \end{align*}
  \item[(ii)] \emph{(Inactive cap)} The event
  \begin{align*}
    \calE_n=\bigcap_{k=1}^K\left\{\wh\tau_k\ge\frac{\bar\tau}2,\quad\tau_k^\dagger\ge\frac{\bar\tau}2,\quad\frac{2S}{b\bar\tau}<\frac{N_k}{bn_k}\right\}
  \end{align*}
  has $\pr(\calE_n)\to1$. On $\calE_n$, the level $\wh\tau_k$ is the solution of \eqref{eq:empirical_tau_constraint}, and
  \begin{align*}
    \wh\rho_k=\wh\rho_{k,\wh\tau_k}\le\frac{2S}{b\bar\tau},
    \quad
    \wh\bpsi_k=\wh\bpsi_{k,\wh\tau_k},
    \quad
    P_{\calJ_k}\wh\rho_k=1.
  \end{align*}
  \item[(iii)] \emph{(Envelopes)} For every $t\ge0$,
  \begin{align*}
    \|\wh\bpsi_{k,t}\|\le\|\wh\e_k\|,
    \quad
    \|\wh\rho_{k,t}\wh\bpsi_{k,t}\|\le b^{-1}\|\wh\e_k\|.
  \end{align*}

  Moreover, $P\|\wh\e_k\|^q=O_p(1)$ and $P_{\calJ_k}\E(\|\wh\e_k\|^q\mid\X)=O_p(1)$. The same holds with $q$ replaced by any exponent in $[1,q]$.
  \item[(iv)] \emph{(Convergence of the fitted functions)} Let $t_k$ be either $\wh\tau_k$ or $\tau_k^\dagger$. Then
  \begin{align*}
    &\|\wh\rho_{k,t_k}-\bar\rho\|_2
    +\|\wh\bphi_k-\bar\bphi\|_2
    +\|\wh\bpsi_{k,t_k}-\bar\bpsi\|_2
    +\|\wh\rho_{k,t_k}\wh\bpsi_{k,t_k}-\bar\rho\,\bar\bpsi\|_2=o_p(1),\\
    &P(\wh\rho_{k,t_k}\wh\bpsi_{k,t_k}\wh\bpsi_{k,t_k}\trans)\convp P(\bar\rho\,\bar\bpsi\bar\bpsi\trans).
  \end{align*}
  \item[(v)] \emph{(Lipschitz continuity)} Let $c_\tau=8S/\bar\tau^2$. For all $t,t'\ge\bar\tau/2$,
  \begin{align*}
    &\|\wh\bpsi_{k,t}-\wh\bpsi_{k,t'}\|+b\,\|\wh\rho_{k,t}\wh\bpsi_{k,t}-\wh\rho_{k,t'}\wh\bpsi_{k,t'}\|
    \le c_\tau\,|t-t'|\,\|\wh\e_k\|,\\
    &b\,\big\|\wh\rho_{k,t}\wh\bpsi_{k,t}\wh\bpsi_{k,t}\trans-\wh\rho_{k,t'}\wh\bpsi_{k,t'}\wh\bpsi_{k,t'}\trans\big\|
    \le c_\tau\,|t-t'|\,\|\wh\e_k\|^2.
  \end{align*}
  \item[(vi)] \emph{(Query counts)} We have $m_k/(bn_k)\convp1$ and $m/n\convp b$.
\end{enumerate}
\end{Lem}

\begin{proof}
\textbf{Part (i).}
Let $\zeta_k^\dagger(t)=P\max(0,\wh s_k-t)-bt$ and $\bar\zeta(t)=P\max(0,\bar s-t)-bt$, so that $\zeta_k^\dagger(\tau_k^\dagger)=0$ and $\bar\zeta(\bar\tau)=0$. As in the proof of \Cref{thm:design-consistency}, $|\zeta_k^\dagger(t)-\zeta_k^\dagger(t')|\ge b|t-t'|$, and therefore
\begin{align*}
  b|\tau_k^\dagger-\bar\tau|
  &\le|\zeta_k^\dagger(\tau_k^\dagger)-\zeta_k^\dagger(\bar\tau)|\\
  &=|\bar\zeta(\bar\tau)-\zeta_k^\dagger(\bar\tau)|\\
  &\le P|\wh s_k-\bar s|\le\|\wh s_k-\bar s\|_2,
\end{align*}
where the equality comes from $\zeta_k^\dagger(\tau_k^\dagger)=\bar\zeta(\bar\tau)=0$.
Then, by condition (ii) of \Cref{lem:cf-limits}, we have $|\tau_k^\dagger-\bar\tau|=o_p(1)$.
In the same way, with $\wh\zeta_k(t)=P_{\calJ_k}\max(0,\wh s_k-t)-bt$,
\begin{align*}
  b|\wh\tau_k-\tau_k^\dagger|
  &\le|\wh\zeta_k(\tau_k^\dagger)-\wh\zeta_k(\wh\tau_k)|\\
  &=|\wh\zeta_k(\tau_k^\dagger)-\zeta_k^\dagger(\tau_k^\dagger)|\\
  &=|(P_{\calJ_k}-P)\max(0,\wh s_k-\tau_k^\dagger)|,
\end{align*}
where the first equality comes from $\wh\zeta_k(\wh\tau_k)=\zeta_k^\dagger(\tau_k^\dagger)=0$.
The function $\max(0,\wh s_k-\tau_k^\dagger)$ is $\calT_k$-measurable and, by condition (iii) of \Cref{lem:cf-limits}, bounded by $S$.
Given $\calT_k$, the covariates in $\calJ_k$ are i.i.d.\ from $P_\X$. Since the folds are approximately equal, namely $\lfloor n/K\rfloor\le n_k\le\lfloor n/K\rfloor+1$ and $\lfloor N/K\rfloor\le N_k\le\lfloor N/K\rfloor+1$, we have $n_k/n\to1/K$ and $N_k/N\to1/K$. By \Cref{lem:cond}(iv), the right-hand side is $O_p(N_k^{-1/2})=O_p(N^{-1/2})$. Hence $|\wh\tau_k-\tau_k^\dagger|=O_p(N^{-1/2})$.

\medskip\noindent\textbf{Part (ii).}
By part (i), both $\wh\tau_k$ and $\tau_k^\dagger$ converge to $\bar\tau$ in probability. By this convergence, $\bar\tau>0$, and $N_k/n_k\to\infty$, we have $\pr(\calE_n)\to1$. On $\calE_n$, since $\wh s_k\le S$,
\begin{align*}
  \wh\rho_{k,\wh\tau_k}(\x)\le\frac{S}{b\wh\tau_k}\le\frac{2S}{b\bar\tau}<\frac{N_k}{bn_k}
  \quad\text{for all }\x.
\end{align*}
So on $\calE_n$, the cap in \eqref{eq:empirical_tau_constraint} is not active at the water-filling threshold $\wh\tau_k$.  Let $\Phi_k(t)$ denote the left-hand side of the first equation in \eqref{eq:empirical_tau_constraint} at the threshold $t$, and let $\Phi_k^\circ(t)=b^{-1}P_{\calJ_k}\max(0,\wh s_k/t-1)$ denote it without the cap. Then, on $\calE_n$,
\begin{align*}
  &\Phi_k(\wh\tau_k)=\Phi_k^\circ(\wh\tau_k)=1,\\
  &\Phi_k(t)\le\Phi_k^\circ(t)<1, \quad \text{for } t>\wh\tau_k,\\
  &\Phi_k(t)\ge\Phi_k(t')=\Phi_k^\circ(t')>1, \quad \text{for } t<t'<\wh\tau_k \text{ with } t'>Sn_k/N_k,
\end{align*}
where the strict inequalities hold because $\Phi_k^\circ$ is strictly decreasing wherever it is positive, the inequality $\Phi_k(t)\ge\Phi_k(t')$ because $\Phi_k$ is nonincreasing, and the equality $\Phi_k(t')=\Phi_k^\circ(t')$ because $\wh s_k\le S$, so that the cap is not active at any level $t'>Sn_k/N_k$, where $Sn_k/N_k<\bar\tau/2\le\wh\tau_k$ on $\calE_n$. Hence $\wh\tau_k$ is the unique solution of \eqref{eq:empirical_tau_constraint} on $\calE_n$.
And, because there is no sample at the cap on $\calE_n$, the implemented functions are $\wh\rho_k=\wh\rho_{k,\wh\tau_k}$ and $\wh\bpsi_k=\wh\bpsi_{k,\wh\tau_k}$, and $P_{\calJ_k}\wh\rho_k=1$ by \eqref{eq:empirical_tau_constraint}.

\medskip\noindent\textbf{Part (iii).}
By $\wh\bpsi_{k,t}=\wh\e_k/(1+b\wh\rho_{k,t})$ and $\wh\rho_{k,t}\ge0$, we have
\begin{align*}
  \|\wh\bpsi_{k,t}\|
  =\frac{\|\wh\e_k\|}{1+b\wh\rho_{k,t}}
  \le\|\wh\e_k\|,
  \quad
  \|\wh\rho_{k,t}\wh\bpsi_{k,t}\|
  =\frac{b\wh\rho_{k,t}}{1+b\wh\rho_{k,t}}\cdot\frac{\|\wh\e_k\|}{b}
  \le\frac{\|\wh\e_k\|}{b}.
\end{align*}
Moreover,
\begin{align*}
  \big(P\|\wh\e_k\|^q\big)^{1/q}
  &\le\|\wh{\wt\bmu}_k\|_{L^{q}(\mP)}+\|\wh\bmu_k\|_{L^{q}(\mP)}
  =O_p(1),\\
  \E\big\{P_{\calJ_k}\E(\|\wh\e_k\|^q\mid\X)\mid\calT_k\big\}
  &=P\,\E(\|\wh\e_k\|^q\mid\X)
  =P\|\wh\e_k\|^q,
\end{align*}
where the first line follows from $\wh\e_k=\wh{\wt\bmu}_k-\wh\bmu_k$, Minkowski's inequality and condition (ii) of \Cref{lem:cf-limits}, and the second holds because $\wh\e_k$ is $\calT_k$-measurable and the covariates in $\calJ_k$ are i.i.d.\ from $P_\X$ given $\calT_k$. Then, \Cref{lem:cond}(i) gives $P_{\calJ_k}\E(\|\wh\e_k\|^q\mid\X)=O_p(1)$. Finally, for any $q'\in[1,q]$, Jensen's inequality gives
\begin{align*}
  P\|\wh\e_k\|^{q'}\le\big(P\|\wh\e_k\|^q\big)^{q'/q}=O_p(1),
  \quad
  P_{\calJ_k}\E(\|\wh\e_k\|^{q'}\mid\X)
  \le\big\{P_{\calJ_k}\E(\|\wh\e_k\|^q\mid\X)\big\}^{q'/q}=O_p(1).
\end{align*}

\medskip\noindent\textbf{Part (iv).}
From part (i), both $\wh\tau_k$ and $\tau_k^\dagger$ converge to $\bar\tau$, so $t_k\convp\bar\tau>0$ in both cases.
For $\wh\rho_{k,t_k}$, since the positive part is Lipschitz and $\bar s\le S$, we have
\begin{align*}
b\,\|\wh\rho_{k,t_k}-\bar\rho\|_2
\le\left\|\frac{\wh s_k}{\max(t_k,\bar\tau/2)}-\frac{\bar s}{\bar\tau}\right\|_2
\le\frac{2}{\bar\tau}\|\wh s_k-\bar s\|_2+\frac{2S}{\bar\tau^2}|t_k-\bar\tau|
=o_p(1),
\end{align*}
where the second inequality follows from $\max(t_k,\bar\tau/2)\ge\bar\tau/2$ and $|\max(t_k,\bar\tau/2)-\bar\tau|\le|t_k-\bar\tau|$.
For $\wh\bphi_k$, $\|\wh\bphi_k-\bar\bphi\|_2=\|\wh\bmu_k-\bar\bmu\|_2=o_p(1)$ by condition (ii) of \Cref{lem:cf-limits}. The same condition gives $\|\wh\e_k-\bar\e\|_2=o_p(1)$.

For $\wh\bpsi_{k,t_k}$, we write
\begin{align*}
  \wh\bpsi_{k,t_k}-\bar\bpsi
  &=\frac{\wh\e_k-\bar\e}{1+b\bar\rho}
  +\left(\frac1{1+b\wh\rho_{k,t_k}}-\frac1{1+b\bar\rho}\right)\wh\e_k\\
  &=\frac{\wh\e_k-\bar\e}{1+b\bar\rho}
  +\frac{b(\bar\rho-\wh\rho_{k,t_k})}{(1+b\wh\rho_{k,t_k})(1+b\bar\rho)}\,\wh\e_k.
\end{align*}
Let $g_k=b(\bar\rho-\wh\rho_{k,t_k})/\{(1+b\wh\rho_{k,t_k})(1+b\bar\rho)\}$, so that $|g_k|\le\min(1,b\,|\wh\rho_{k,t_k}-\bar\rho|)$. Then,
\begin{align*}
  \|\wh\bpsi_{k,t_k}-\bar\bpsi\|_2
  &\le\|\wh\e_k-\bar\e\|_2+\|g_k\wh\e_k\|_2\\
  &\le\|\wh\e_k-\bar\e\|_2+\big(P|g_k|^{2q/(q-2)}\big)^{(q-2)/(2q)}\big(P\|\wh\e_k\|^q\big)^{1/q}\\
  &\le\|\wh\e_k-\bar\e\|_2+\big(b\,\|\wh\rho_{k,t_k}-\bar\rho\|_2\big)^{(q-2)/q}\big(P\|\wh\e_k\|^q\big)^{1/q}
  =o_p(1),
\end{align*}
where the second inequality is H\"older's inequality with exponents $q/(q-2)$ and $q/2$, the third uses $|g_k|^{2q/(q-2)}\le g_k^2\le b^2(\wh\rho_{k,t_k}-\bar\rho)^2$ by $|g_k|\le1$ and $2q/(q-2)\ge2$, and the last equality follows from the convergence of $\wh\e_k$ and $\wh\rho_{k,t_k}$ and $P\|\wh\e_k\|^q=O_p(1)$ by part (iii).
For the product $\wh\rho_{k,t_k}\wh\bpsi_{k,t_k}$, we use $b
\wh\rho_{k,t_k}\wh\bpsi_{k,t_k}=\wh\e_k-\wh\bpsi_{k,t_k}$, and
$b \bar\rho\bar\bpsi=\bar\e-\bar\bpsi$, then
\begin{align*}
  b\,\|\wh\rho_{k,t_k}\wh\bpsi_{k,t_k}-\bar\rho\,\bar\bpsi\|_2
  \le\|\wh\e_k-\bar\e\|_2+\|\wh\bpsi_{k,t_k}-\bar\bpsi\|_2=o_p(1).
\end{align*}

For the last claim, the same identities give
\begin{align*}
  b\,P(\wh\rho_{k,t_k}\wh\bpsi_{k,t_k}\wh\bpsi_{k,t_k}\trans)=P\{(\wh\e_k-\wh\bpsi_{k,t_k})\wh\bpsi_{k,t_k}\trans\},
  \quad\mbox{and}\quad
  b\,P(\bar\rho\,\bar\bpsi\bar\bpsi\trans)=P\{(\bar\e-\bar\bpsi)\bar\bpsi\trans\}.
\end{align*}
By the Cauchy--Schwarz inequality,
\begin{align*}
  &\big\|P\{(\wh\e_k-\wh\bpsi_{k,t_k})\wh\bpsi_{k,t_k}\trans\}-P\{(\bar\e-\bar\bpsi)\bar\bpsi\trans\}\big\|\\
  &\quad\le\big(\|\wh\e_k-\bar\e\|_2+\|\wh\bpsi_{k,t_k}-\bar\bpsi\|_2\big)\|\wh\bpsi_{k,t_k}\|_2
  +\|\bar\e-\bar\bpsi\|_2\,\|\wh\bpsi_{k,t_k}-\bar\bpsi\|_2.
\end{align*}
The right-hand side is $o_p(1)$, because $\|\wh\bpsi_{k,t_k}\|_2\le\|\wh\e_k\|_2=O_p(1)$ and $\|\bar\e-\bar\bpsi\|_2\le\|\bar\e\|_2<\infty$.

\medskip\noindent\textbf{Part (v).}
For all $t,t'\ge\bar\tau/2$, we have
\begin{align}
  \|\wh\bpsi_{k,t}-\wh\bpsi_{k,t'}\|
  &=\left|\frac1{1+b\wh\rho_{k,t}}-\frac1{1+b\wh\rho_{k,t'}}\right|\|\wh\e_k\|
  \le b\,|\wh\rho_{k,t}-\wh\rho_{k,t'}|\,\|\wh\e_k\|\notag\\
  &\le\wh s_k\left|\frac1t-\frac1{t'}\right|\|\wh\e_k\|
  =\frac{\wh s_k\,|t-t'|}{t\,t'}\,\|\wh\e_k\|
  \le\frac{4S}{\bar\tau^2}\,|t-t'|\,\|\wh\e_k\|,\label{eq:app_nuisancepsilip}
\end{align}
where the first inequality uses $|1/(1+a)-1/(1+a')|\le|a-a'|$ for $a,a'\ge0$, the second uses $|\max(0,u)-\max(0,v)|\le|u-v|$, and the last uses $\wh s_k\le S$ and $t,t'\ge\bar\tau/2$. Since $b\wh\rho_{k,t}\wh\bpsi_{k,t}=\wh\e_k-\wh\bpsi_{k,t}$, we have
\begin{align*}
  \|\wh\bpsi_{k,t}-\wh\bpsi_{k,t'}\|+b\,\|\wh\rho_{k,t}\wh\bpsi_{k,t}-\wh\rho_{k,t'}\wh\bpsi_{k,t'}\|
  =2\,\|\wh\bpsi_{k,t}-\wh\bpsi_{k,t'}\|
  \le\frac{8S}{\bar\tau^2}\,|t-t'|\,\|\wh\e_k\|
  =c_\tau\,|t-t'|\,\|\wh\e_k\|,
\end{align*}
where the inequality follows from \eqref{eq:app_nuisancepsilip}. Moreover,
\begin{align*}
  b\,\big\|\wh\rho_{k,t}\wh\bpsi_{k,t}\wh\bpsi_{k,t}\trans-\wh\rho_{k,t'}\wh\bpsi_{k,t'}\wh\bpsi_{k,t'}\trans\big\|
  &=\big\|(\wh\e_k-\wh\bpsi_{k,t})\wh\bpsi_{k,t}\trans-(\wh\e_k-\wh\bpsi_{k,t'})\wh\bpsi_{k,t'}\trans\big\|\\
  &=\big\|(\wh\e_k-\wh\bpsi_{k,t})(\wh\bpsi_{k,t}-\wh\bpsi_{k,t'})\trans-(\wh\bpsi_{k,t}-\wh\bpsi_{k,t'})\wh\bpsi_{k,t'}\trans\big\|\\
  &\le\big(\|\wh\e_k-\wh\bpsi_{k,t}\|+\|\wh\bpsi_{k,t'}\|\big)\|\wh\bpsi_{k,t}-\wh\bpsi_{k,t'}\|\\
  &\le2\,\|\wh\e_k\|\cdot\frac{4S}{\bar\tau^2}\,|t-t'|\,\|\wh\e_k\|
  =c_\tau\,|t-t'|\,\|\wh\e_k\|^2,
\end{align*}
where the last inequality uses
\begin{align*}
  \|\wh\e_k-\wh\bpsi_{k,t}\|=b\,\|\wh\rho_{k,t}\wh\bpsi_{k,t}\|\le\|\wh\e_k\|,
  \quad\text{and}\quad
  \|\wh\bpsi_{k,t'}\|\le\|\wh\e_k\|
\end{align*}
by part (iii), and \eqref{eq:app_nuisancepsilip}.

\medskip\noindent\textbf{Part (vi).}
The event $\calE_n$ is $\calG$-measurable and $\pr(\calE_n)\to1$, so we may work on $\calE_n$. Given $\calG$, the indicators $r_j$, $j\in\calJ_k$, are independent Bernoulli variables. By part (ii),
\begin{align*}
  \E(m_k\mid\calG)=\sum_{j\in\calJ_k}\wh\lambda_j=bn_kP_{\calJ_k}\wh\rho_k=bn_k,
  \quad
  \var(m_k\mid\calG)= \sum_{j\in\calJ_k}\wh\lambda_j(1-\wh\lambda_j)\le bn_k.
\end{align*}
Let $R_n=\{m_k/(bn_k)-1\}^2$. Since $\E\{R_n\mid \calG\}\leq 1/(bn_k)=o(1)$, \Cref{lem:cond}(i) gives $m_k/(bn_k)\convp1$. Since $K$ is fixed and $\sum_{k=1}^Kn_k/n=1$,
\begin{align*}
  \frac mn=\sum_{k=1}^K\frac{bn_k}{n}\cdot\frac{m_k}{bn_k}\convp b.
\end{align*}
This completes the proof.
\end{proof}

The next lemma gives the two limits used in the proofs of \Cref{prop:cf-robust} and \Cref{thm:crossfit}.
Let
\begin{align*}
  \check\h_k=(\nabla\ell_{\wh\bb_\nv}\trans,\wh\bphi_k\trans,\wh\rho_k\wh\bpsi_k\trans)\trans
\end{align*}
denote the vector of labeled evaluations in fold $k$. The covariance estimators of \Cref{sec:implementation} are $\wh\bH=P_n\nabla^2\ell_{\wh\bb_\nv}$ and
\begin{align*}
  \wh\bSigma_\h
  &=\begin{pmatrix}
    \wh\bSigma&\wh\B_\phi&\wh\B_\psi\\
    \wh\B_\phi\trans&\wh\bSigma_\phi&\wh\bSigma_{\phi\psi}\\
    \wh\B_\psi\trans&\wh\bSigma_{\phi\psi}\trans&\wh\C
  \end{pmatrix}
  =\sum_{k=1}^Kw_kP_{\calI_k}(\check\h_k\check\h_k\trans)
  -\Big(\sum_{k=1}^Kw_kP_{\calI_k}\check\h_k\Big)^{\otimes2},\\
  \wh{\wt\C}
  &=\sum_{k=1}^K\frac{m_k}{m}Q_k(\wh\bpsi_k\wh\bpsi_k\trans)
  -\Big(\sum_{k=1}^K\frac{m_k}{m}Q_k\wh\bpsi_k\Big)^{\otimes2},
\end{align*}
$\wh\bSigma_\psi=\wh\C+(n/m)\wh{\wt\C}$, $\wh\B_\D=(\wh\B_\phi,\wh\B_\psi)$, and $\wh\bSigma_\D$ is the matrix with blocks $\wh\bSigma_\phi$, $\wh\bSigma_{\phi\psi}$ and $\wh\bSigma_\psi$.

\begin{Lem}\label{lem:cf-limits}
Let $(\bar\bmu,\bar{\wt\bmu},\bar s)$ be fixed functions, and let $(\bar\rho;\bar\bphi,\bar\bpsi)$ be the counterparts of $(\rho^*;\bphi^*,\bpsi^*)$ computed from them, namely $\bar\rho=b^{-1}\max(0,\bar s/\bar\tau-1)$, $\bar\bphi=\bar\bmu$ and $\bar\bpsi=\bar\e/(1+b\bar\rho)$, in the notation of \Cref{tab:notrobust}. Suppose that \Cref{as:main}(i)--(iv) holds and that:
\begin{enumerate}
  \item[(i)] $\E_\mP\|\nabla\ell_{\bb_0}(\X,Y)\|^{2+\delta}<\infty$ for some $\delta>0$;
  \item[(ii)] for each $k$, $\|\wh\bmu_k-\bar\bmu\|_{L^2(\mP)}$, $\|\wh{\wt\bmu}_k-\bar{\wt\bmu}\|_{L^2(\mP)}$ and $\|\wh s_k-\bar s\|_{L^2(\mP_\X)}$ are $o_p(1)$, and $\|\wh\bmu_k\|_{L^{2+\delta}(\mP)}$ and $\|\wh{\wt\bmu}_k\|_{L^{2+\delta}(\mP)}$ are $O_p(1)$;
  \item[(iii)] $\bar s,\wh s_k\le S$ for a fixed $S<\infty$ and $\E_\mP(\bar s^2)>0$;

\end{enumerate}
Then
\begin{align}\label{eq:pf-robust-joint}
  \sqrt n
  \begin{pmatrix}\nabla L_n(\bb_0)\\\D\end{pmatrix}
  \convd N\left\{\0,
  \begin{pmatrix}\bSigma&\bar\B_\D\\
                 \bar\B_\D\trans&\bar\bSigma_\D\end{pmatrix}\right\},
\end{align}
and
\begin{align}\label{eq:pf-robust-cov}
  \wh\bH\convp\bH,
  \quad
  \wh\bSigma\convp\bSigma,
  \quad
  \wh\B_\D\convp\bar\B_\D,
  \quad
  \wh\bSigma_\D\convp\bar\bSigma_\D.
\end{align}
\end{Lem}

\begin{proof}
We work on the event $\calE_n$ of \Cref{lem:nuisance}(ii), which does not affect limits in probability or in distribution because $\pr(\calE_n)\to1$. On $\calE_n$, $\wh\rho_k=\wh\rho_{k,\wh\tau_k}$, $\wh\bpsi_k=\wh\bpsi_{k,\wh\tau_k}$ and $P_{\calJ_k}\wh\rho_k=1$.

We first show \eqref{eq:pf-robust-joint}. For $t>0$, let $\u_{k,t}=\wh\rho_{k,t}\,\E(\wh\bpsi_{k,t}\mid\X)$, and let
\begin{align*}
  \bt_k=P_{\calJ_k}\u_{k,\wh\tau_k},
  \quad
  \wh\h_k=(\nabla\ell_{\bb_0}\trans,\wh\bphi_k\trans,\wh\rho_k\wh\bpsi_k\trans)\trans.
\end{align*}
Recall that
\begin{align*}
  \D=\sum_kw_k(\D_{\phi,k}\trans,\D_{\psi,k}\trans)\trans,
  \quad
  \D_{\phi,k}=P_{\calI_k}\wh\bphi_k-P_N\wh\bphi_k,
  \quad\mbox{and}\quad
  \D_{\psi,k}=P_{\calI_k}(\wh\rho_k\wh\bpsi_k)-Q_k\wh\bpsi_k.
\end{align*}
Adding and subtracting $P\wh\bphi_k$ in $\D_{\phi,k}$ gives
\begin{align}\label{eq:pf-robust-dphi}
  \D_{\phi,k}=(P_{\calI_k}-P)\bar\bphi+(P_{\calI_k}-P)(\wh\bphi_k-\bar\bphi)+(P-P_N)\wh\bphi_k.
\end{align}
From $P\u_{k,\wh\tau_k}=P(\wh\rho_k\wh\bpsi_k)$ and $\bt_k=P_{\calJ_k}\u_{k,\wh\tau_k}$, we have
\begin{align}\label{eq:pf-robust-dpsi}
  \D_{\psi,k}=(P_{\calI_k}-P)(\bar\rho\bar\bpsi)+(P_{\calI_k}-P)(\wh\rho_k\wh\bpsi_k-\bar\rho\bar\bpsi)-(P_{\calJ_k}-P)\u_{k,\wh\tau_k}-(Q_k\wh\bpsi_k-\bt_k).
\end{align}
Using \eqref{eq:pf-robust-dphi}, \eqref{eq:pf-robust-dpsi}, $P\nabla\ell_{\bb_0}=\0$ and $\sum_kw_kP_{\calI_k}=P_n$, we obtain
\begin{align}\label{eq:pf-robust-decomp}
  \sqrt n
  \begin{pmatrix}\nabla L_n(\bb_0)\\\D\end{pmatrix}
  =\U_n-\begin{pmatrix}\0\\\0\\\T_n\end{pmatrix}+\R_n,
\end{align}
where
\begin{align*}
  \U_n&=\sqrt n(P_n-P)\bar\h,
  \quad
  \T_n=\sqrt n\sum_{k=1}^Kw_k(Q_k\wh\bpsi_k-\bt_k),\\
  \R_n&=\sqrt n\sum_{k=1}^Kw_k\left\{(P_{\calI_k}-P)(\wh\h_k-\bar\h)
  -\begin{pmatrix}\0\\(P_N-P)\wh\bphi_k\\(P_{\calJ_k}-P)\u_{k,\wh\tau_k}\end{pmatrix}\right\}.
\end{align*}
The term $\U_n$ depends only on the labeled records. The term $\T_n$ contains the query indicators $r_j$ and the synthetic labels $\wt\y_j$. The remainder $\R_n$ is the cross-fitting error.

From the decomposition \eqref{eq:pf-robust-decomp}, we aim to prove that
\begin{align}\label{eq:pf-robust-R}
  \R_n=o_p(1),
\end{align}
and
\begin{align}\label{eq:pf-robust-U}
  \U_n\convd N\{\0,\var_P(\bar\h)\},
  \quad
  \var_P(\bar\h)=\begin{pmatrix}
  \bSigma&\bar\B_\phi&\bar\B_\psi\\
  \bar\B_\phi\trans&\bar\bSigma_\phi&\bar\bSigma_{\phi\psi}\\
  \bar\B_\psi\trans&\bar\bSigma_{\phi\psi}\trans&\bar\C
  \end{pmatrix},
\end{align}
and conditional on $\calG$, $\T_n\convd N(\0,b^{-1}\bar{\wt\C})$ in probability, that is, for every fixed $\bs\vartheta\in\mR^{d_\psi}$,
\begin{align}\label{eq:pf-robust-T}
  \E\{\exp(\mathrm i\,\bs\vartheta\trans\T_n)\mid\calG\}
  \convp\exp\{-\bs\vartheta\trans\bar{\wt\C}\bs\vartheta/(2b)\}.
\end{align}

From \eqref{eq:pf-robust-R}--\eqref{eq:pf-robust-T}, we can derive \eqref{eq:pf-robust-joint}. Since $\U_n$ is $\calG$-measurable, for all fixed $\bs\vartheta_1\in\mR^{p+d_\phi+d_\psi}$ and $\bs\vartheta_2\in\mR^{d_\psi}$,
\begin{align*}
  \E\exp(\mathrm i\,\bs\vartheta_1\trans\U_n+\mathrm i\,\bs\vartheta_2\trans\T_n)
  &=\E\big[\exp(\mathrm i\,\bs\vartheta_1\trans\U_n)\,\E\{\exp(\mathrm i\,\bs\vartheta_2\trans\T_n)\mid\calG\}\big]\\
  &=\E\{\exp(\mathrm i\,\bs\vartheta_1\trans\U_n)\}\exp\{-\bs\vartheta_2\trans\bar{\wt\C}\bs\vartheta_2/(2b)\}+o(1)\\
  &\to\exp\{-\bs\vartheta_1\trans\var_P(\bar\h)\bs\vartheta_1/2-\bs\vartheta_2\trans\bar{\wt\C}\bs\vartheta_2/(2b)\},
\end{align*}
where the second equality follows from \eqref{eq:pf-robust-T} and the bounded convergence theorem, and the convergence follows from \eqref{eq:pf-robust-U}. By L\'evy's continuity theorem, $(\U_n,\T_n)$ converges in distribution to a pair of independent normal vectors with covariance matrices $\var_P(\bar\h)$ and $b^{-1}\bar{\wt\C}$. Hence
\begin{align*}
  \sqrt n
  \begin{pmatrix}\nabla L_n(\bb_0)\\\D\end{pmatrix}
  &=\U_n-\begin{pmatrix}\0\\\0\\\T_n\end{pmatrix}+o_p(1)
  \convd N\big\{\0,\var_P(\bar\h)+\diag(\0,\0,b^{-1}\bar{\wt\C})\big\}\\
  &=N\left\{\0,
  \begin{pmatrix}\bSigma&\bar\B_\D\\
                 \bar\B_\D\trans&\bar\bSigma_\D\end{pmatrix}\right\},
\end{align*}
where the first equality follows from \eqref{eq:pf-robust-decomp} and \eqref{eq:pf-robust-R}, the convergence follows from the limit of $(\U_n,\T_n)$, the continuous mapping theorem and Slutsky's theorem, and the last equality follows from \eqref{eq:pf-robust-U} and $\bar\bSigma_\psi=\bar\C+b^{-1}\bar{\wt\C}$. Hence \eqref{eq:pf-robust-R}--\eqref{eq:pf-robust-T} imply \eqref{eq:pf-robust-joint}.

We now prove \eqref{eq:pf-robust-R}. Observe that
\begin{align*}
 \|\R_n\|\le\sum_{k=1}^K R_{1k}+R_{2k}+R_{3k},
\end{align*}
where
\begin{align*}
    R_{1k} &= \sqrt n\|(P_{\calI_k}-P)(\wh\h_k-\bar\h)\|\\
    R_{2k} &= \sqrt n\|(P_N-P)\wh\bphi_k\|\\
    R_{3k} &=\sqrt n\|(P_{\calJ_k}-P)\u_{k,\wh\tau_k}\|
\end{align*}
Since $\wh\h_k-\bar\h$ are $\calF_k$-measurable,  and the observations in $\calI_k$ are i.i.d.\ from $P$ given  $\calF_k$, \Cref{lem:cond}(iv) shows that
\begin{align*}
R_{1k}= \sqrt nO_p\bigg(\frac{\|\wh\h_k-\bar\h\|_2}{\sqrt{n_k}}\bigg)=o_p(1),
\end{align*}
where the second equality comes from $n_k/n\to 1/K$ and $\|\wh\h_k-\bar\h\|_2=o_p(1)$ from \Cref{lem:nuisance}(iv).
Since $\wh\bphi_k$ are $\calT_k$-measurable, and the pool covariates are i.i.d.\ from $\mP_\X$ given  $\calT_k$, \Cref{lem:cond}(iv) shows that
\begin{align*}
R_{2k}= \sqrt nO_p\bigg(\frac{\|\wh\bphi_k\|_2}{\sqrt N}\bigg)=o_p(1),
\end{align*}
where the second equality comes from $n/N=o(1)$.

From the triangle inequality, we have
\begin{align*}
R_{3k}= \sqrt n\|(P_{\calJ_k}-P)\u_{k,\wh\tau_k}\|
  &\le\sqrt n\|(P_{\calJ_k}-P)\u_{k,\tau_k^\dagger}\|
  +\sqrt n(P_{\calJ_k}+P)\|\u_{k,\wh\tau_k}-\u_{k,\tau_k^\dagger}\|\notag\\
  &\le\sqrt n\|(P_{\calJ_k}-P)\u_{k,\tau_k^\dagger}\|
  +\frac{c_\tau|\wh\tau_k-\tau_k^\dagger|}{b}\,\sqrt n(P_{\calJ_k}+P)\{\E(\|\wh\e_k\|\mid\X)\} \notag,
\end{align*}
where the second inequality comes from the following statement and \Cref{lem:nuisance}(v).
\begin{align*}
\|\u_{k,t}-\u_{k,t'}\|=\|\wh\rho_{k,t}\,\E(\wh\bpsi_{k,t}\mid\X)-\wh\rho_{k,t'}\,\E(\wh\bpsi_{k,t'}\mid\X)\|\le\E(\|\wh\rho_{k,t}\wh\bpsi_{k,t}-\wh\rho_{k,t'}\wh\bpsi_{k,t'}\|\mid\X).
\end{align*}
Since $\u_{k,\tau_k^\dagger}$ is $\calT_k$-measurable, and the observations in $\calJ_k$ are i.i.d.\ from $P$ given  $\calT_k$, \Cref{lem:cond}(iv) shows that
\begin{align*}
\sqrt n\|(P_{\calJ_k}-P)\u_{k,\tau_k^\dagger}\|=O_p\bigg(\frac{\sqrt n\|\u_{k,\tau_k^\dagger}\|_2}{\sqrt{N_k}}\bigg)=o_p(1),
\end{align*}
where the second equality comes from $n/N=o(1),$ and $\|\u_{k,\tau_k^\dagger}\|_2\le b^{-1}\|\wh\e_k\|_2=O_p(1)$.
And hence,
\begin{align*}
R_{3k}=o_p(1) +O_p\left(\sqrt n\,|\wh\tau_k-\tau^\dagger_k| \right)=o_p(1)+O_p\left(\sqrt{n/N}\right)=o_p(1),
\end{align*}
where the first equality uses $(P_{\calJ_k}+P)\{\E(\|\wh\e_k\|\mid\X)\}=O_p(1)$ by \Cref{lem:nuisance}(iii), the second uses $|\wh\tau_k-\tau^\dagger_k|=O_p(N^{-1/2})$ by \Cref{lem:nuisance}(i), and the last uses $n/N=o(1).$  Combining the bounds on $R_{1k}$, $R_{2k}$ and $R_{3k}$, we obtain \eqref{eq:pf-robust-R}.

We now prove \eqref{eq:pf-robust-U}. The function $\bar\h$ is fixed, and it is square integrable by \Cref{as:main}(ii), condition (ii) and $\|\bar\rho\,\bar\bpsi\|\le b^{-1}\|\bar\e\|$. The multivariate central limit theorem gives $\U_n\convd N\{\0,\var_P(\bar\h)\}$. This proves \eqref{eq:pf-robust-U}.

We now prove \eqref{eq:pf-robust-T}. For $j\in\calJ_k$, let
$\W_j=r_j\{\wh\bpsi_k(\x_j,\wt\y_j)-\bt_k\}$, and define
\begin{align*}
\A_k=\sum_{j\in\calJ_k}\W_j,
\quad
\T_n^\circ=\frac{1}{b\sqrt n}\sum_{k=1}^K\sum_{j\in\calJ_k}\W_j=\frac{1}{b\sqrt n}\sum_{k=1}^K\A_k.
\end{align*}
Since $w_k=n_k/n$ and $Q_k\wh\bpsi_k-\bt_k=\A_k/m_k$, we have
\begin{align*}
\T_n=\T_n^\circ+\R_T,
\quad
\R_T=\frac{1}{b\sqrt n}
\sum_{k=1}^K\left(\frac{bn_k}{m_k}-1\right)\A_k.
\end{align*}
Conditional on $\calG$, the functions $\wh\bpsi_k$ and the
vectors $\bt_k$ are fixed, and the $\W_j$ are independent across
pool units. Within each unit, $r_j\sim\operatorname{Bernoulli}
(\wh\lambda_j)$ is independent of
$\wt\y_j\sim\mP_{\wt\Y\mid\X}(\cdot\mid\x_j)$ conditional on $\calG$.
Thus, $\T_n^\circ$ is the sum of conditionally independent
random vectors. By \Cref{lem:nuisance}(vi), $bn_k/m_k-1=o_p(1)$ for each
$k$. As shown below, $\A_k=O_p(\sqrt n)$ for each $k$.
Since $K$ is fixed, we have $\R_T=o_p(1)$.

We apply the Lindeberg--Feller central limit theorem to the conditional law of $\T_n^\circ$ given $\calG$. To this end, we show that, for each $k$,
\begin{align}
  &\E(\A_k\mid\calG)=\0,\label{eq:pf-robust-mean}\\
  &\frac{\var(\A_k\mid\calG)}{bn_k}\convp\bar{\wt\C},\label{eq:pf-robust-var}
\end{align}
and that the Lyapunov condition
\begin{align}\label{eq:pf-robust-Lyap}
  \frac1{n^{q/2}}\sum_{k=1}^K\sum_{j\in\calJ_k}\E\big\{\|\W_j-\E(\W_j\mid\calG)\|^q\mid\calG\big\}=o_p(1)
\end{align}
holds.

We first show \eqref{eq:pf-robust-mean}.
Since $r_j$ is independent of $\wt\y_j$ given $\calG$, we have
\begin{align*}
  \E(\A_k\mid\calG)
  =\sum_{j\in\calJ_k}\wh\lambda_j\{\E(\wh\bpsi_k\mid\X=\x_j)-\bt_k\}
  =bn_k\big(P_{\calJ_k}\u_{k,\wh\tau_k}-\bt_k\,P_{\calJ_k}\wh\rho_k\big)
  =\0,
\end{align*}
where the second equality uses $\wh\lambda_j=(bn_k/N_k)\wh\rho_k(\x_j)$ and $\u_{k,\wh\tau_k}=\wh\rho_k \E(\wh\bpsi_k\mid\X=\x)$. The last equality uses $\bt_k=P_{\calJ_k}\u_{k,\wh\tau_k}$ and $P_{\calJ_k}\wh\rho_k=1$.  This proves \eqref{eq:pf-robust-mean}.

We next show \eqref{eq:pf-robust-var}.
Because $r_j^2=r_j$ and $r_j$ is independent of $\wt\y_j$ conditional
on $\calG$, we have
\begin{align*}
\E(\W_j\mid\calG)
&=\wh\lambda_j
  \left[\E(\wh\bpsi_k\mid\X=\x_j)-\bt_k\right],\\
\E(\W_j^{\otimes2}\mid\calG)
&=\wh\lambda_j
  \E\{(\wh\bpsi_k-\bt_k)^{\otimes2}\mid\X=\x_j\}.
\end{align*}
By conditional independence across pool units,
\begin{align*}
\var(\A_k\mid\calG)
&=\sum_{j\in\calJ_k}\var(\W_j\mid\calG)\\
&=\sum_{j\in\calJ_k}\left[
  \wh\lambda_j
  \E\{(\wh\bpsi_k-\bt_k)^{\otimes2}\mid\X=\x_j\}
  -\wh\lambda_j^2
  \left\{\E(\wh\bpsi_k\mid\X=\x_j)-\bt_k\right\}^{\otimes2}
  \right].
\end{align*}
Substituting $\wh\lambda_j=(bn_k/N_k)\wh\rho_k(\x_j)$ gives
\begin{align*}
\frac{\var(\A_k\mid\calG)}{bn_k}
&=P_{\calJ_k}\left[
  \wh\rho_k\,\E\{(\wh\bpsi_k-\bt_k)^{\otimes2}\mid\X\}
  \right]-\frac{bn_k}{N_k}
  P_{\calJ_k}\left[
  \wh\rho_k^2\{\E(\wh\bpsi_k\mid\X)-\bt_k\}^{\otimes2}
  \right]\\
&=\V_1-\V_2-\V_3,
\end{align*}
where the last equality follows by expanding the first term and
using $P_{\calJ_k}\{\wh\rho_k\E(\wh\bpsi_k\mid\X)\}=\bt_k$
and $P_{\calJ_k}\wh\rho_k=1$, and
\begin{align*}
  \V_1=P_{\calJ_k}\{\wh\rho_k\,\E(\wh\bpsi_k^{\otimes2}\mid\X)\},
  \quad
  \V_2=\bt_k^{\otimes2},
  \quad
  \V_3=\frac{bn_k}{N_k}P_{\calJ_k}\big[\wh\rho_k^2\{\E(\wh\bpsi_k\mid\X)-\bt_k\}^{\otimes2}\big].
\end{align*}
We first consider $\V_1$. For $t>0$, let
\begin{align*}
\bs\Gamma_{k,t}
=\E(\wh\rho_{k,t}\wh\bpsi_{k,t}\wh\bpsi_{k,t}\trans\mid\X).
\end{align*}
Adding and subtracting the terms evaluated at $\tau_k^\dagger$ gives
\begin{align*}
\V_1
&=P_{\calJ_k}\bs\Gamma_{k,\wh\tau_k}\\
&=P\bs\Gamma_{k,\tau_k^\dagger}
 +P_{\calJ_k}(\bs\Gamma_{k,\wh\tau_k}
                  -\bs\Gamma_{k,\tau_k^\dagger})
 +(P_{\calJ_k}-P)\bs\Gamma_{k,\tau_k^\dagger}.
\end{align*}
By \Cref{lem:nuisance}(i) and (v),
\begin{align*}
\big\|P_{\calJ_k}(\bs\Gamma_{k,\wh\tau_k}
                    -\bs\Gamma_{k,\tau_k^\dagger})\big\|
\le
\frac{c_\tau}{b}|\wh\tau_k-\tau_k^\dagger|\,
P_{\calJ_k}\E(\|\wh\e_k\|^2\mid\X)
=o_p(1).
\end{align*}
The function $\bs\Gamma_{k,\tau_k^\dagger}$ is
$\calT_k$-measurable, and the covariates in $\calJ_k$ are i.i.d.\ from $P_\X$ given $\calT_k$. We take $\delta\le2$ without loss of generality, so that $\eta\le1$. By \Cref{lem:nuisance}(iii) and Jensen's inequality,
\begin{align*}
\|\bs\Gamma_{k,\tau_k^\dagger}\|^{1+\eta}\leq b^{-(1+\eta)}\{\E(\|\wh\e_k\|^2\mid\X)\}^{1+\eta}\leq b^{-(1+\eta)}\,\E(\|\wh\e_k\|^q\mid\X),
\end{align*}
so that $\sum_{j\in\calJ_k}\E\{\|\bs\Gamma_{k,\tau_k^\dagger}(\x_j)\|^{1+\eta}\mid\calT_k\}\le N_k\,b^{-(1+\eta)}P\|\wh\e_k\|^q=O_p(N_k)$. Thus, \Cref{lem:cond}(iii) with $\calF=\calT_k$ and $a_n=N_k$ gives
\begin{align*}
(P_{\calJ_k}-P)\bs\Gamma_{k,\tau_k^\dagger}=o_p(1).
\end{align*}
Finally, by \Cref{lem:nuisance}(iv),
\begin{align*}
P\bs\Gamma_{k,\tau_k^\dagger}
=P(\wh\rho_{k,\tau_k^\dagger}
   \wh\bpsi_{k,\tau_k^\dagger}\wh\bpsi_{k,\tau_k^\dagger}\trans)
\convp P(\bar\rho\,\bar\bpsi\bar\bpsi\trans).
\end{align*}
Combining these bounds yields
$\V_1\convp P(\bar\rho\,\bar\bpsi\bar\bpsi\trans)$.

For $\V_2$, since $P\u_{k,\wh\tau_k}=P(\wh\rho_k\wh\bpsi_k)$,
\begin{align}\label{eq:pf-robust-theta}
    \bt_k
=P_{\calJ_k}\u_{k,\wh\tau_k}
=P(\wh\rho_k\wh\bpsi_k)+(P_{\calJ_k}-P)\u_{k,\wh\tau_k}
\convp P(\bar\rho\,\bar\bpsi)=\bar\bt,
\end{align}
where the convergence follows from $\|(P_{\calJ_k}-P)\u_{k,\wh\tau_k}\|=R_{3k}/\sqrt n=o_p(1)$ and
\Cref{lem:nuisance}(iv). By the continuous mapping theorem,
$\V_2=\bt_k\bt_k\trans\convp\bar\bt\bar\bt\trans$.
For $\V_3$, the empirical average in its definition is $O_p(1)$
by \Cref{lem:nuisance}(ii) and (iii) and $\bt_k=O_p(1)$. Since $n_k/N_k\to0$, we have
$\V_3=o_p(1)$.
Combining the limits of $\V_1$, $\V_2$, and $\V_3$ gives
\begin{align*}
\frac{\var(\A_k\mid\calG)}{bn_k}
=\V_1-\V_2-\V_3
\convp
P(\bar\rho\,\bar\bpsi\bar\bpsi\trans)-\bar\bt\bar\bt\trans
=\bar{\wt\C}.
\end{align*}
This proves \eqref{eq:pf-robust-var}. By \eqref{eq:pf-robust-mean} and \eqref{eq:pf-robust-var}, $\E(\|\A_k\|^2\mid\calG)=\tr\{\var(\A_k\mid\calG)\}=O_p(n_k)$, so that $\A_k=O_p(\sqrt n)$ by \Cref{lem:cond}(i).

We next show \eqref{eq:pf-robust-Lyap}. Let
$q=2+\delta$ with $\delta>0$. By the triangle inequality and
conditional Jensen's inequality,
\begin{align*}
\E\bigl[
  \|\W_j-\E(\W_j\mid\calG)\|^q
  \mid\calG
\bigr]
&\le 2^{q-1}\left\{
  \E(\|\W_j\|^q\mid\calG)
  +\|\E(\W_j\mid\calG)\|^q
  \right\}\\
&\le 2^q\E(\|\W_j\|^q\mid\calG).
\end{align*}
Since $r_j^q=r_j$ and $r_j$ is independent of $\wt\y_j$
conditional on $\calG$,
\begin{align*}
\E(\|\W_j\|^q\mid\calG)
=\wh\lambda_j\,\E(\|\wh\bpsi_k-\bt_k\|^q\mid\X=\x_j),
\quad j\in\calJ_k.
\end{align*}
Substituting $\wh\lambda_j=(bn_k/N_k)\wh\rho_k(\x_j)$ gives
\begin{align*}
&\frac{1}{n^{q/2}}
\sum_{k=1}^K\sum_{j\in\calJ_k}
\E\bigl[
  \|\W_j-\E(\W_j\mid\calG)\|^q
  \mid\calG
\bigr]\\
&\quad\le
\frac{2^qb}{n^{\delta/2}}
\sum_{k=1}^K w_k P_{\calJ_k}
\left\{\wh\rho_k\,\E(\|\wh\bpsi_k-\bt_k\|^q\mid\X)\right\}
=O_p(n^{-\delta/2})=o_p(1),
\end{align*}
where the first equality follows from the moment bounds
in \Cref{lem:nuisance}(ii) and (iii),  $\bt_k=O_p(1)$ and $\sum_{k=1}^K w_k=1$.
This proves \eqref{eq:pf-robust-Lyap}.

Hence, from the Lindeberg--Feller central limit theorem and a subsequence argument, conditional on $\calG$ we have
 $\T_n^\circ \convd N(\0,b^{-1}\bar{\wt\C})$  in probability. Since $\R_T=\T_n-\T_n^\circ=o_p(1)$,  $\T_n \convd N(\0,b^{-1}\bar{\wt\C})$  conditional on $\calG$  in probability.  Thus, \eqref{eq:pf-robust-T} holds. This proves \eqref{eq:pf-robust-joint}.

We next show \eqref{eq:pf-robust-cov}. The function $L_n$ is convex, so Theorem~2.7 of \citet{NeweyMcFadden1994} gives $\wh\bb_\nv\convp\bb_0$, as in the proof of \Cref{thm:clt} with $\wh\bLambda\D=\0$. By \Cref{as:main}(iv), $\nabla^2\ell_\bb$ is continuous in $\bb\in\calN$ and bounded by $C$ with $PC<\infty$ by \Cref{as:main}(iv), so Lemma~4.3 of \citet{NeweyMcFadden1994} gives $\wh\bH\convp\bH$.

Next, we claim $\wh\bSigma_\h\convp\var_P(\bar\h)$. Let $\Delta_n=\sum_{k=1}^K w_k
P_{\calI_k}\|\check\h_k-\bar\h\|^2$. Then
\begin{align*}
\Delta_n
&=P_n\|\nabla\ell_{\wh\bb_\nv}-\nabla\ell_{\bb_0}\|^2
  +\sum_{k=1}^K w_k P_{\calI_k}\|\wh \h_k-\bar\h\|^2\\
&\le \|\wh\bb_\nv-\bb_0\|^2P_nC^2
  +\sum_{k=1}^K w_k P_{\calI_k}\|\wh \h_k-\bar\h\|^2,
\end{align*}
where the inequality follows from the mean value theorem and
\Cref{as:main}(iv). Since $\wh\bb_\nv\convp\bb_0$ and $PC^2<\infty$ by \Cref{as:main}(iv),
the law of large numbers gives $P_nC^2=O_p(1)$, and hence
$\|\wh\bb_\nv-\bb_0\|^2P_nC^2=o_p(1)$.
Since the partition is random and the fits for fold $k$ use only $\calI_{-k}$ by construction, the observations in $\calI_k$ are
independent of the training data in $\calF_k$. Thus
\begin{align*}
\E\{P_{\calI_k}\|\wh \h_k-\bar\h\|^2\mid\calF_k\}
=\|\wh \h_k-\bar\h\|_2^2
=o_p(1),
\end{align*}
where the last equality follows from \Cref{lem:nuisance}(iv).
By \Cref{lem:cond}(i),
$P_{\calI_k}\|\wh \h_k-\bar\h\|^2=o_p(1)$ for each $k$.
Since $K$ is fixed and the weights sum to one, $\Delta_n=o_p(1)$.
By the Cauchy--Schwarz inequality,
\begin{align*}
  \Big\|\sum_{k=1}^Kw_kP_{\calI_k}\check\h_k-P_n\bar\h\Big\|\le\Delta_n^{1/2},
  \quad
  \Big\|\sum_{k=1}^Kw_kP_{\calI_k}(\check\h_k\check\h_k\trans)-P_n(\bar\h\bar\h\trans)\Big\|
  \le2\Delta_n^{1/2}(P_n\|\bar\h\|^2)^{1/2}+\Delta_n.
\end{align*}
The law of large numbers gives $P_n\bar\h\convp P\bar\h$ and $P_n(\bar\h\bar\h\trans)\convp P(\bar\h\bar\h\trans)$, so
\begin{align*}
\wh\bSigma_\h\convp P(\bar\h\bar\h\trans)-(P\bar\h)^{\otimes2}=\var_P(\bar\h).
\end{align*}

For $\wh{\wt\C}$, observe that
\begin{align*}
    \wh{\wt\C}  &=\sum_{k=1}^K\frac{m_k}{m} \frac{1}{m_k} \sum_{j\in \calJ_k}  r_j\wh\bpsi_k(\x_j,\wt\y_j)^{\otimes2}
  -\bar\bt^{\otimes2}+o_p(1),
\end{align*}
 where the equality comes from the definition of $Q_k$ and $Q_k\wh\bpsi_k=\bt_k+\A_k/m_k\convp\bar\bt$ by \eqref{eq:pf-robust-theta} and $\A_k=O_p(\sqrt n)$.
 The terms $r_j\wh\bpsi_k(\x_j,\wt\y_j)^{\otimes2}$, $j\in\calJ_k$, are independent given $\calG$, with
\begin{align*}
  \sum_{j\in\calJ_k}\E\big\{r_j\wh\bpsi_k(\x_j,\wt\y_j)^{\otimes2}\mid\calG\big\}
  &=bn_k\,P_{\calJ_k}\bs\Gamma_{k,\wh\tau_k},\\
  \sum_{j\in\calJ_k}\E\big\{\|r_j\wh\bpsi_k(\x_j,\wt\y_j)^{\otimes2}\|^{1+\eta}\mid\calG\big\}
  &=bn_k\,P_{\calJ_k}\big\{\wh\rho_k\,\E(\|\wh\bpsi_k\|^q\mid\X)\big\}
  =O_p(n_k),
\end{align*}
where the second sum uses $r_j^{1+\eta}=r_j$ and $2(1+\eta)=q$, and the last equality follows from \Cref{lem:nuisance}(ii) and (iii). Hence,
apply \Cref{lem:cond}(iii) with $\calG$ and $a_n=n_k$,
\begin{align*}
\frac{1}{n_k}\sum_{j\in \calJ_k}  r_j\wh\bpsi_k(\x_j,\wt\y_j)^{\otimes2}-b\,P_{\calJ_k}\bs\Gamma_{k,\wh\tau_k}=o_p(1).
\end{align*}
Therefore
\begin{align*}
  Q_k(\wh\bpsi_k\wh\bpsi_k\trans)=\frac{1}{m_k} \sum_{j\in \calJ_k}  r_j\wh\bpsi_k(\x_j,\wt\y_j)^{\otimes2}
  =\frac{bn_k}{m_k}\big\{P_{\calJ_k}\bs\Gamma_{k,\wh\tau_k}+o_p(1)\big\}
  \convp P(\bar\rho\,\bar\bpsi\bar\bpsi\trans),
\end{align*}
where the convergence follows from $\V_1=P_{\calJ_k}\bs\Gamma_{k,\wh\tau_k}\convp P(\bar\rho\,\bar\bpsi\bar\bpsi\trans)$ and $m_k/(bn_k)\convp1$.
Since $K$ is fixed and $\sum_{k=1}^Km_k/m=1$, we have
\begin{align*}
  \wh{\wt\C}\convp P(\bar\rho\,\bar\bpsi\bar\bpsi\trans)-\bar\bt\bar\bt\trans=\bar{\wt\C}.
\end{align*}

Finally,
\begin{align*}
  \wh\bSigma_\psi=\wh\C+\frac nm\,\wh{\wt\C}
  \convp\bar\C+b^{-1}\bar{\wt\C}
  =\bar\bSigma_\psi,
\end{align*}
where the convergence follows from the lower right block of $\wh\bSigma_\h\convp\var_P(\bar\h)$, $\wh{\wt\C}\convp\bar{\wt\C}$, and $n/m\convp b^{-1}$ by \Cref{lem:nuisance}(vi). The remaining blocks of $\wh\bSigma_\h\convp\var_P(\bar\h)$, with $\var_P(\bar\h)$ as in \eqref{eq:pf-robust-U}, give $\wh\bSigma\convp\bSigma$, $\wh\B_\phi\convp\bar\B_\phi$, $\wh\B_\psi\convp\bar\B_\psi$, $\wh\bSigma_\phi\convp\bar\bSigma_\phi$ and $\wh\bSigma_{\phi\psi}\convp\bar\bSigma_{\phi\psi}$, so that $\wh\B_\D\convp\bar\B_\D$ and $\wh\bSigma_\D\convp\bar\bSigma_\D$. This proves \eqref{eq:pf-robust-cov}. This completes the proof.

\end{proof}

\section{Querying a subset of the labeled sample}\label{sec:ext-joint}
In the main text, we assume that every labeled unit is queried. When the budget is small, however, reallocating some of these queries to the pool may improve statistical efficiency. In this section, we relax this assumption by querying each labeled unit independently with probability $\gamma$ and allocating the remaining budget to the pool. We study how the variance criterion varies with $\gamma$ and show that it is optimal to query every labeled unit whenever the total query budget is at least twice the labeled sample size. For smaller budgets, at least half of the total budget should still be allocated to the labeled sample.

Let $r_i\in\{0,1\}$ indicate whether labeled unit $i$ is queried, and let $n_1=\sum_{i=1}^nr_i$ denote the number of queried labeled units. We assume that $r_1,\dots,r_n\overset{\text{i.i.d.}}{\sim}\text{Bernoulli}(\gamma)$ independently of the data for $\gamma\in(0,1]$. We hold the total query budget fixed at $Bn$. Since $\E(n_1)=\gamma n$, the pool query budget per labeled unit is $b=B-\gamma>0$. The setting of the main text corresponds to $\gamma=1$.

Let $\D_\phi$ be as in \eqref{eq:Dphi}, and we redefine $\D_\psi$ in \eqref{eq:Dpsi} as
\begin{align}\label{eq:app_jointdpsi}
\D_\psi
=\frac1{n_1}\sum_{i=1}^n r_i\,\rho(\x_i)\bpsi(\x_i,\wt\y_i)
-\frac1m\sum_{j\in\calS}\bpsi(\x_j,\wt\y_j).
\end{align}
Let $\D=(\D_\phi\trans,\D_\psi\trans)\trans$. The augmented estimator $\wh\bb(\gamma,\rho;\bphi,\bpsi)$, simplified as $\wh\bb$ when no confusion arises, is then given by \eqref{eq:estimator}. Let $\bSigma_{\D,\gamma}$ denote the asymptotic variance of $\sqrt n\D$, namely,
\begin{align*}
  \bSigma_{\D,\gamma}=\begin{pmatrix}\var_\mP(\bphi)&\cov_\mP(\bphi,\rho\bpsi)\\ \cov_\mP(\rho\bpsi,\bphi)&\gamma^{-1}\var_\mP(\rho\bpsi)+b^{-1}\var_\mQ(\bpsi)\end{pmatrix}.
\end{align*}
The following proposition gives the asymptotic distribution of $\wh\bb$ and the smallest asymptotic variance that it can attain.

\begin{Pro}\label{prop:joint-var}
Suppose \Cref{as:main} holds with $b=B-\gamma$, and $\gamma$ and $\rho$ are fixed. Then, we have
\begin{align*}
  \sqrt n(\wh\bb-\bb_0)\convd N\{\0,\V(\gamma,\rho;\bphi,\bpsi)\},
\end{align*}
where
\begin{align*}
  \V(\gamma,\rho;\bphi,\bpsi)=\bH^{-1}\left(\bSigma-\B_\D\bSigma_{\D,\gamma}^{-1}\B_\D\trans\right)\bH^{-1}.
\end{align*}
Moreover, for any pair $(\bphi,\bpsi)$, we have $\V(\gamma,\rho;\bphi,\bpsi)\succeq\V_\opt(\gamma,\rho)$, where
\begin{align*}
  \V_\opt(\gamma,\rho)=\bH^{-1}\left[
  \E_\mP\{\var_\mP(\nabla\ell_{\bb_0}\mid\X,\wt\Y)\}
  +(1-\gamma)\E_\mP\{\bOmega(\X)\}
  +\gamma\,\E_\mP\left\{\frac{\bOmega(\X)}{1+(b/\gamma)\rho(\X)}\right\}
  \right]\bH^{-1}.
\end{align*}
In particular, the bound is attained by the pair of augmentation functions
\begin{align}\label{eq:app_jointopt}
  \bphi^*(\x)=\bmu(\x),
  ~~\mbox{and}~~
  \bpsi^*(\x,\wt\y)=\frac{\wt\bmu(\x,\wt\y)-\bmu(\x)}{1+(b/\gamma)\rho(\x)}.
\end{align}
\end{Pro}

We next consider the joint choice of $\rho$ and $\gamma$ to minimize $\calV(\gamma,\rho)=\tr\{\M\V_\opt(\gamma,\rho)\}$. With $\M$ and $s(\x)$ as in \Cref{sec:optimal-rule} and $\calV_\infty$ as in \Cref{sec:comparison}, \Cref{prop:joint-var} gives
\begin{align*}
\calV(\gamma,\rho)=\calV_\infty+(1-\gamma)\E_\mP\{s(\X)^2\}
+\gamma\,\E_\mP\left[\frac{s(\X)^2}{1+\{(B-\gamma)/\gamma\}\rho(\X)}\right].
\end{align*}
For a fixed $\gamma$, minimizing $\calV(\gamma,\rho)$ over $\rho$ is equivalent to solving \eqref{eq:objective} with $b$ replaced by $(B-\gamma)/\gamma$. Suppose that $0<\E_\mP\{s(\X)^2\}<\infty$. By \Cref{prop:design}, the optimal strategy retains the water-filling form
\begin{align*}
\rho_\gamma^*(\x)=\frac{\gamma}{B-\gamma}\max\left\{0,\frac{s(\x)}{\tau_\gamma}-1\right\},
\end{align*}
where $\tau_\gamma>0$ uniquely solves
\begin{align}\label{eq:app_jointwaterfill}
\E_\mP\left[\max\left\{0,\frac{s(\X)}{\tau_\gamma}-1\right\}\right]=\frac{B-\gamma}{\gamma}.
\end{align}
It therefore remains to minimize over $\gamma$ the criterion
\begin{align}\label{eq:app_jointvalue}
\calV(\gamma)=\calV(\gamma,\rho_\gamma^*)=\calV_\infty
+(1-\gamma)\E_\mP\{s(\X)^2\}
+\gamma\,\E_\mP\big[s(\X)\min\{s(\X),\tau_\gamma\}\big].
\end{align}

We next seek the optimal fraction $\gamma$ that minimizes $\calV(\gamma)$. Let
\begin{align*}
B^*=1+\E_\mP\big[\max\{0,s(\X)/\tau^*-1\}\big],
\end{align*}
where $\tau^*>0$ is the unique solution to
\begin{align*}
\E_\mP\big[\max\{0,s(\X)/\tau^*-1\}^2\big]=1.
\end{align*}
The following proposition characterizes the optimal fraction in terms of $B^*$.

\begin{Pro}\label{prop:joint-fraction}
Let $\Gamma=\{\gamma\in(0,1]:\gamma<B\}$. Then $\calV(\gamma)$ is strictly convex on $\Gamma$ with unique minimizer
\begin{align}\label{eq:app_jointgamma}
\gamma^*=\min\left(1,\frac{B}{B^*}\right).
\end{align}
Moreover, $1<B^*\le2$. Consequently, $\gamma^*=1$ whenever $B\ge2$, and $\gamma^*\ge B/2$ otherwise.
\end{Pro}

\begin{figure}[!htbp]
\centering
\includegraphics[width=.5\linewidth]{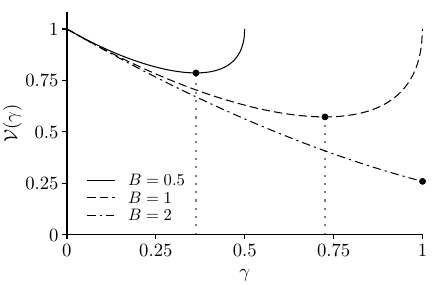}
\caption{The criterion function $\calV(\gamma)$ under different total budgets. The signal $s(\X)$ is lognormally distributed with $\cv=1$, for which $B^*=1.38$. Dots are the minimizers $\gamma^*=\min(1,B/B^*)$.}
\label{fig:joint-allocation}
\end{figure}

\Cref{prop:joint-fraction} characterizes the optimal split of the total query budget between the labeled sample and the pool. When $B\ge B^*$, every labeled unit is queried and the remaining $(B-1)n$ queries go to the pool, as in the main text. When the budget is limited such that $B<B^*$, the optimal strategy queries a fraction $\gamma^*=B/B^*$ of the labeled units, allocating $Bn/B^*$ queries to the labeled sample and the remaining $(1-1/B^*)Bn$ queries to the pool. The threshold $B^*$ depends on the distribution of the signal and tends to be smaller when the signal is more heterogeneous. For example, for a lognormal signal, $B^*$ decreases from $1.66$ to $1.19$ as $\cv$ increases from $0.5$ to $2$. The bound $B^*\le 2$ provides a simple practical guideline regardless of the signal distribution. When the total query budget is at least twice the labeled sample size ($B\ge 2$), every labeled unit should be queried. Otherwise, at least half of the budget should be devoted to the labeled sample. \Cref{fig:joint-allocation} plots $\calV(\gamma)$ under three budgets, illustrating that its minimizer lies in the interior of $\Gamma$ when $B<B^*$ and at $\gamma=1$ when $B\ge B^*$.

\subsection{Proofs of \texorpdfstring{\Cref{prop:joint-var,prop:joint-fraction}}{Propositions \ref{prop:joint-var} and \ref{prop:joint-fraction}}}\label{app:proof-joint}

\begin{proof}[Proof of \Cref{prop:joint-var}]
We first show that
\begin{align}\label{eq:app_jointclt}
\sqrt n
\begin{pmatrix}\nabla L_n(\bb_0)\\ \D\end{pmatrix}
\convd N\left\{\0,
\begin{pmatrix}\bSigma&\B_\D\\ \B_\D\trans&\bSigma_{\D,\gamma}\end{pmatrix}\right\}.
\end{align}
By \eqref{eq:app_jointdpsi}, we have
\begin{align*}
\sqrt n\,\D_\psi
&=\frac{\gamma n}{n_1}\frac1{\sqrt n}\sum_{i=1}^n\frac{r_i}{\gamma}\{\rho(\x_i)\bpsi(\x_i,\wt\y_i)-\E_\mP(\rho\bpsi)\}\\*
&\quad-\sqrt{\frac nm}\frac1{\sqrt m}\sum_{j\in\calS}\{\bpsi(\x_j,\wt\y_j)-\E_\mQ(\bpsi)\},
\end{align*}
where the equality uses $\E_\mQ(\bpsi)=\E_\mP(\rho\bpsi)$ by $\rd\mQ/\rd\mP=\rho$. Since $r_1,\ldots,r_n$ are i.i.d.\ $\text{Bernoulli}(\gamma)$ and independent of the data, we have $n_1/(\gamma n)\convp1$ and
\begin{align*}
&\var\left[\frac{r_i}{\gamma}\{\rho\bpsi-\E_\mP(\rho\bpsi)\}\right]
=\gamma^{-1}\var_\mP(\rho\bpsi),\\
&\cov\left[\nabla\ell_{\bb_0},\frac{r_i}{\gamma}\{\rho\bpsi-\E_\mP(\rho\bpsi)\}\right]
=\cov_\mP(\nabla\ell_{\bb_0},\rho\bpsi),\\
&\cov\left[\bphi,\frac{r_i}{\gamma}\{\rho\bpsi-\E_\mP(\rho\bpsi)\}\right]
=\cov_\mP(\bphi,\rho\bpsi),
\end{align*}
where the functions are evaluated at $(\x_i,y_i,\wt\y_i)$. Thus, \eqref{eq:app_blockslabeled} holds with $\rho(\x_i)\bpsi(\x_i,\wt\y_i)-\E_\mP(\rho\bpsi)$ replaced by $(r_i/\gamma)\{\rho(\x_i)\bpsi(\x_i,\wt\y_i)-\E_\mP(\rho\bpsi)\}$ and $\var_\mP(\rho\bpsi)$ replaced by $\gamma^{-1}\var_\mP(\rho\bpsi)$. The pool is queried as in the main text with $b=B-\gamma$, so that \eqref{eq:app_blockspoolphi} and \eqref{eq:app_blockspool} remain valid. Under \Cref{as:main}(i)--(iv), combining these limits as in the proof of \Cref{lem:blocks} and applying Slutsky's theorem yields \eqref{eq:app_jointclt}.

We next establish the asymptotic normality. With a slight abuse of notation, we now let $\bLambda=\B_\D\bSigma_{\D,\gamma}^{-1}$, where $\bSigma_{\D,\gamma}$ is positive definite because $\bSigma_\D$ is positive definite by \Cref{as:main}(v) and
\begin{align*}
\bSigma_{\D,\gamma}-\bSigma_\D
=\begin{pmatrix}\0&\0\\ \0&(\gamma^{-1}-1)\var_\mP(\rho\bpsi)\end{pmatrix}\succeq\0.
\end{align*}
The estimator $\wh\bLambda=\wh\B_\D\wh\bSigma_\D^{-1}$ in \eqref{eq:estimator} is computed as described before \Cref{lem:plugin}, except that $\wh\B_\psi$, $\wh\bSigma_{\phi\psi}$ and $\wh\C$ are sample covariances over the $n_1$ queried labeled units, and $\wh\bSigma_\psi=(n/n_1)\wh\C+(n/m)\wh{\wt\C}$. Since the queried labeled units are a random subsample of the labeled sample and $n_1/n\convp\gamma$, the law of large numbers and the argument in the proof of \Cref{lem:plugin} give $\wh\bLambda\convp\bLambda$. The proof of \Cref{thm:clt}(i), with \eqref{eq:app_jointclt} in place of \Cref{lem:blocks}(ii), then gives
\begin{align*}
\sqrt n(\wh\bb-\bb_0)
\convd N\bigl\{\0,\bH^{-1}\left(\bSigma-\B_\D\bSigma_{\D,\gamma}^{-1}\B_\D\trans\right)\bH^{-1}\bigr\}
=N\{\0,\V(\gamma,\rho;\bphi,\bpsi)\}.
\end{align*}

We next show that $\V(\gamma,\rho;\bphi,\bpsi)\succeq\V_\opt(\gamma,\rho)$ for any $(\bphi,\bpsi)$, with equality at $(\bphi^*,\bpsi^*)$ in \eqref{eq:app_jointopt}. The argument is that of Parts (ii) and (iii) of the proof of \Cref{thm:clt}, with \eqref{eq:app_jointclt} in place of \Cref{lem:blocks}(ii), $\bSigma_{\D,\gamma}$ in place of $\bSigma_\D$, and $\bxi^*=\G_0-\G_{\phi^*}-b\G_{\psi^*}$ as there. It applies to $(\bphi^*,\bpsi^*)$ because
\begin{align*}
\E_\mP\{(1+\rho)^2\|\bpsi^*\|^2\}\le\max(1,\gamma^2/b^2)\,\E_\mP\|\wt\bmu-\bmu\|^2<\infty.
\end{align*}
The only difference is that, by \eqref{eq:app_jointclt}, the lower right block of \eqref{eq:app_optblocks} becomes
\begin{align*}
\cov(\G_{\psi^*},\G_\psi)=\gamma^{-1}\cov_\mP(\rho\bpsi^*,\rho\bpsi)+b^{-1}\cov_\mQ(\bpsi^*,\bpsi).
\end{align*}
This changes only the computations for \eqref{eq:app_opttargets_psi} and \eqref{eq:app_opttargets_var}. For \eqref{eq:app_opttargets_psi}, we have
\begin{align*}
\cov(\bxi^*,\G_\psi)
&=\cov_\mP(\nabla\ell_{\bb_0},\rho\bpsi)-\cov_\mP(\bmu,\rho\bpsi)
-(b/\gamma)\cov_\mP(\rho\bpsi^*,\rho\bpsi)-\cov_\mQ(\bpsi^*,\bpsi)\\
&=\E_\mP\bigl[\rho\{\wt\bmu-\bmu-(1+b\rho/\gamma)\bpsi^*\}\bpsi\trans\bigr]
=\0,
\end{align*}
where the second from $\wt\bmu(\x,\wt\y)=\E_\mP(\nabla\ell_{\bb_0}\mid\x,\wt\y)$, $\E_\mP(\nabla\ell_{\bb_0})=\E_\mP(\bmu)=\0$, $\E_\mP(\rho\bpsi^*)=\E_\mQ(\bpsi^*)=\0$ and $\rd\mQ/\rd\mP=\rho$, and the last from \eqref{eq:app_jointopt}. For \eqref{eq:app_opttargets_var}, we have
\begin{align*}
\var(\bxi^*)
&=\bSigma-\var_\mP(\bmu)-b\,\E_\mP\{\rho\bpsi^*(\wt\bmu-\bmu)\trans\}\\*
&=\E_\mP\{\var_\mP(\nabla\ell_{\bb_0}\mid\X,\wt\Y)\}+\E_\mP\{\bOmega(\X)\}
-\E_\mP\biggl\{\frac{b\rho(\X)\bOmega(\X)}{1+(b/\gamma)\rho(\X)}\biggr\}\\*
&=\E_\mP\{\var_\mP(\nabla\ell_{\bb_0}\mid\X,\wt\Y)\}+(1-\gamma)\E_\mP\{\bOmega(\X)\}
+\gamma\,\E_\mP\biggl\{\frac{\bOmega(\X)}{1+(b/\gamma)\rho(\X)}\biggr\},
\end{align*}
where the first equality follows as in the proof of \Cref{thm:clt}, the second from the law of total variance, \eqref{eq:app_jointopt} and $\bOmega(\x)=\var_\mP(\wt\bmu\mid\x)$, and the last from
\begin{align*}
\frac{b\rho(\x)}{1+(b/\gamma)\rho(\x)}=\gamma-\frac{\gamma}{1+(b/\gamma)\rho(\x)}.
\end{align*}
Hence \eqref{eq:app_opttargets} holds with $\V_\opt(\rho)$ replaced by $\V_\opt(\gamma,\rho)$. Then, \eqref{eq:app_optdecomp} and Part (iii) of the proof of \Cref{thm:clt}, where $\bSigma_{\D,\gamma}$ is positive definite as shown above, give
\begin{align*}
\V(\gamma,\rho;\bphi,\bpsi)\succeq\V_\opt(\gamma,\rho),
\quad\mbox{and}\quad
\V(\gamma,\rho;\bphi^*,\bpsi^*)=\V_\opt(\gamma,\rho).
\end{align*}
This completes the proof.
\end{proof}

\begin{proof}[Proof of \Cref{prop:joint-fraction}]
Write $s=s(\X)$ and, for $u>0$, define
\begin{align*}
h(u)=1+\E_\mP\{\max(0,s/u-1)\},
\quad
d(u)=u^2-\E_\mP\{\max(0,s-u)^2\}.
\end{align*}
Since $h$ is continuous and strictly decreasing wherever $h(u)>1$,
and $h(\tau_\gamma)=B/\gamma>1$ by
\eqref{eq:app_jointwaterfill}, $\tau_\gamma$ is continuous and
strictly increasing in $\gamma$ on $\Gamma$. Moreover, by dominated
convergence,
\begin{align*}
d'(u)
=2u+2\E_\mP\{\max(0,s-u)\}
=2u h(u)>0.
\end{align*}
Since $d(u)\to-\E_\mP(s^2)<0$ as $u\downarrow0$ and
$d(u)\ge u^2-\E_\mP(s^2)\to\infty$ as $u\to\infty$,
there is a unique $\tau^*>0$ such that $d(\tau^*)=0$, that is, $\E_\mP\{\max(0,s/\tau^*-1)^2\}=1$. Hence $\tau^*$ is well defined, and $B^*=h(\tau^*)$.

We first show that $\calV(\gamma)$ is continuously differentiable and strictly convex on $\Gamma$, with
\begin{align}\label{eq:app_jointderiv}
\frac{\rd}{\rd\gamma}\calV(\gamma)=d(\tau_\gamma)=\tau_\gamma^2-\E_\mP\big[\max\{0,s(\X)-\tau_\gamma\}^2\big].
\end{align}
By \eqref{eq:app_jointvalue},
\begin{align}\label{eq:app_jointdual}
\calV(\gamma)
&=\calV_0-\gamma\,\E_\mP\{s\max(0,s-\tau_\gamma)\}
\notag\\
&=\calV_0-\gamma\tau_\gamma\E_\mP\{\max(0,s-\tau_\gamma)\}
-\gamma\,\E_\mP\{\max(0,s-\tau_\gamma)^2\}
\notag\\
&=\calV_0-B\tau_\gamma^2+\gamma\,d(\tau_\gamma),
\end{align}
where the first equality follows from
$\calV_0=\calV_\infty+\E_\mP(s^2)$ and the last from
$\gamma\,\E_\mP\{\max(0,s-\tau_\gamma)\}
=(B-\gamma)\tau_\gamma$ by \eqref{eq:app_jointwaterfill}.
For any $\gamma,\gamma'\in\Gamma$, \eqref{eq:app_jointdual} gives
\begin{align}\label{eq:app_jointsub}
&\calV(\gamma')-\calV(\gamma)-(\gamma'-\gamma)d(\tau_\gamma)
\notag\\
&\quad
=\gamma'\{d(\tau_{\gamma'})-d(\tau_\gamma)\}
-B(\tau_{\gamma'}^2-\tau_\gamma^2)
\notag\\
&\quad
=2\int_{\tau_\gamma}^{\tau_{\gamma'}}
u\{\gamma'h(u)-B\}\rd u
\notag\\
&\quad
=2\gamma'\int_{\tau_\gamma}^{\tau_{\gamma'}}
u\{h(u)-h(\tau_{\gamma'})\}\rd u
\ge0,
\end{align}
where the second equality follows from $d'(u)=2uh(u)$, the third
from $h(\tau_{\gamma'})=B/\gamma'$, and the inequality from
the monotonicity of $h$. Interchanging $\gamma$ and $\gamma'$ in
\eqref{eq:app_jointsub} yields, for $\gamma<\gamma'$,
\begin{align*}
d(\tau_\gamma)
\le\frac{\calV(\gamma')-\calV(\gamma)}{\gamma'-\gamma}
\le d(\tau_{\gamma'}).
\end{align*}
Since $\gamma\mapsto d(\tau_\gamma)$ is continuous and strictly
increasing on $\Gamma$, taking the limits gives \eqref{eq:app_jointderiv}.
Since this derivative is continuous on $\Gamma$, $\calV$ is continuously
differentiable, and since it is strictly increasing on the
interval $\Gamma$, $\calV$ is strictly convex.

We next show that the unique minimizer of $\calV(\gamma)$ over $\Gamma$ is $\gamma^*$ in \eqref{eq:app_jointgamma}. Since $d(\tau^*)=0$, we have
$\E_\mP\{\max(0,s-\tau^*)^2\}=\tau^{*2}>0$, so that
$\pr_\mP(s>\tau^*)>0$ and $B^*=h(\tau^*)>1$.
Then, \eqref{eq:app_jointderiv} gives
\begin{align*}
\frac{\rd}{\rd\gamma}\calV(\gamma)<0
&\iff \tau_\gamma<\tau^*
\iff h(\tau_\gamma)>h(\tau^*)
\iff \gamma<\frac{B}{B^*},
\end{align*}
where the first two equivalences follow from the strict monotonicity
of $d$ and $h$, respectively, and the last from
$h(\tau_\gamma)=B/\gamma$ and $h(\tau^*)=B^*$.
The same equivalences hold with equality or with all inequalities
reversed. Hence the unique minimizer over $\Gamma$ is
\begin{align*}
\gamma^*=\min\left(1,\frac{B}{B^*}\right),
\end{align*}
which belongs to $\Gamma$ since $B^*>1$.

Finally, we show that $1<B^*\le2$. Since $B^*=h(\tau^*)$ and $d(\tau^*)=0$, we have
\begin{align*}
0<B^*-1
=\frac{\E_\mP\{\max(0,s-\tau^*)\}}{\tau^*}
\le\frac{\left[\E_\mP\{\max(0,s-\tau^*)^2\}\right]^{1/2}}{\tau^*}
=1,
\end{align*}
where the inequality follows from the Cauchy--Schwarz inequality
and the last equality from $d(\tau^*)=0$.
Hence $1<B^*\le2$. Consequently, $\gamma^*=1$ if $B\ge2$, since then $B\ge B^*$, and
$\gamma^*=\min(1,B/B^*)\ge B/2$ if $B<2$.
This completes the proof.
\end{proof}

\end{document}